\let\KernelLabel\label
\documentclass[aps,physrev,reprint,superscriptaddress,
  amsmath,amssymb,floatfix,longbibliography]{revtex4-2}
\let\label\KernelLabel
\makeatletter
\let\ltx@label\label
\makeatother

\usepackage{graphicx}
\usepackage{amsthm}

\usepackage{bm}
\usepackage{physics}
\usepackage[dvipsnames]{xcolor}
\usepackage[caption=false,font=small]{subfig}
\usepackage{hyperref}
\pdftrailerid{}
\begin{document}

\title{Integrability breaking in quantum circuits: a quantum cellular
  automata testbed}

\author{Pratik Patnaik}
\affiliation{Department of Physics, Colorado School of Mines, Golden,
  CO 80401, USA}
\affiliation{Quantum Engineering Program, Colorado School of Mines,
  Golden, CO 80401, USA}

\author{Logan E.~Hillberry}
\affiliation{JILA, NIST and the University of Colorado, Boulder,
  CO 80309, USA}

\author{Toma\v{z} Prosen}
\affiliation{Faculty of Mathematics and Physics, University of
  Ljubljana, Jadranska 19, SI-1000 Ljubljana, Slovenia}
\affiliation{Institute of Mathematics, Physics, and Mechanics,
  Jadranska 19, SI-1000 Ljubljana, Slovenia}

\author{Lincoln D.~Carr}
\affiliation{Department of Physics, Colorado School of Mines, Golden,
  CO 80401, USA}
\affiliation{Quantum Engineering Program, Colorado School of Mines,
  Golden, CO 80401, USA}
\affiliation{Department of Applied Mathematics and Statistics, Colorado
  School of Mines, Golden, CO 80401, USA}
\affiliation{Institute of Science and Technology Austria (ISTA), Am Campus 1, 3400 Klosterneuburg, Austria}


\begin{abstract}
Quantum processors now run integrable circuits, so the fate of their conservation laws under weak integrability breaking can be measured. We study the Goldilocks quantum cellular automata, circuits built from controlled gates on three neighboring qubits that map to free fermions for a family of gates and have run on superconducting hardware. The Goldilocks rule applies a gate to a qubit when exactly one of its two neighbors is in $|1\rangle$. We break integrability by mixing in, with strength $\lambda$, a second update rule, which applies a gate only when both neighbors are in $|0\rangle$, as in the PXP model. On a ring of $N$ qubits, both the unperturbed and the perturbed circuit are invariant under translation by two sites. Effects of first order in $\lambda$ build up over about $1/\lambda$ circuit steps. On this time scale, the terms of the perturbation that are quadratic in the fermion operators rotate some conserved quadratic charges into one another but leave unchanged every current that moves fermions by an even number $d$ of sites. In our numerical calculations on rings of up to 16 qubits, these currents change on this time scale only through terms that break fermion parity. We prove that when $N/\gcd(N,d)$ is a power of an odd prime, the quasimomentum sectors split into groups with disjoint current spectra. Translation symmetry thus separates the current spectrum into islands and forbids transitions between them at any $\lambda$. The islands give quantum processors an exact benchmark on rings too large for classical simulation.
\end{abstract}

\maketitle


\section{Introduction}
\label{sec:intro}

When a weak perturbation breaks the integrability of a quantum many-body system, which of its conservation laws survive, and for how long? For classical systems with few degrees of freedom, Kolmogorov--Arnold--Moser (KAM) theory answers this question, and most of the regular motion persists. For integrable quantum systems of many particles no general answer is known, and a weak perturbation is usually expected to thermalize the system after a time that grows as the perturbation weakens. On a quantum processor some perturbations enter as a gate angle, which can be tuned continuously away from the integrable point. The free-fermion Goldilocks quantum cellular automata (QCA), a family of integrable circuits, have run on a Google superconducting processor with chains of up to $23$ qubits~\cite{jones_small-world_2022}. The closest experiment on integrability breaking ran a nonintegrable deformation of the Floquet XXZ circuit on a Google processor and found bound states of microwave photons that persisted after integrability was broken~\cite{morvan_google_bound_2022}. By exact diagonalization, Surace and Motrunich traced these states to isolated bands that descend from the bound states of the integrable circuit and predicted their slow decay on long chains~\cite{surace_google_xxz_2024}. Once integrability is broken, classical algorithms for fermionic circuits with non-Gaussian gates apply, but their cost grows exponentially with the number of such gates, at a rate that grows with the strength of each~\cite{dias_koenig_2024, reardon-smith_2024}. At a fixed perturbation strength, these algorithms therefore do not reach large rings. Any conservation law that survives exactly then becomes a prediction that a quantum processor can be checked against where classical simulation fails.

In classical mechanics the answer depends on the time scale and on symmetry. For a nearly integrable Hamiltonian system, KAM theory shows that most invariant tori, the surfaces in phase space on which the integrable motion is confined, persist under a weak perturbation~\cite{kolmogorov_1954, arnold_proof_1963, moser_1962}. Nekhoroshev's theorem bounds the drift of the actions over times exponentially long in an inverse power of the perturbation strength $\epsilon$~\cite{nekhoroshev_1977}. Averaging over the fast angles keeps the resonant terms of a perturbation, which change some integrals at first order, on times of order $\epsilon^{-1}$. In the superintegrable Kepler problem, averaging over the orbital motion leaves the action conjugate to the mean anomaly fixed, while the eccentricity and inclination evolve~\cite{arnold_small_1963}. Discrete symmetry and the arithmetic of a lattice restrict resonances further. Symmetric configurations of a nonlinear lattice span invariant manifolds, the bushes of normal modes~\cite{CHECHIN2002208, 1202c890e12f4c25aa0a802393133425}, and in periodic Fermi--Pasta--Ulam--Tsingou chains the exact resonances between normal modes depend on the divisors of the ring size~\cite{BUSTAMANTE2019437}.

In a quantum many-body system, integrability brings an extensive set of local conserved quantities, called charges, each a sum of operator densities on a few neighboring sites. After a quench these charges make the system relax to a generalized Gibbs ensemble rather than a thermal state~\cite{vidmar_generalized_2016, essler_fagotti_2016}. For a Floquet circuit with one-step unitary $\hat U_0$, a charge $\hat Q$ satisfies $[\hat Q,\hat U_0]=0$, so the distribution of its eigenvalues is fixed by the initial state. A perturbation of strength $\lambda$ generally breaks these conservation laws. Where Fermi's golden rule applies, the charges change at rates of order $\lambda^2$, after about $\lambda^{-2}$ steps~\cite{bertini_2015, mallayya_prethermalization_2019, mallayya_prethermalization_2021}. When the unperturbed circuit has degenerate quasienergies, the perturbation can couple degenerate states with different charge eigenvalues, so a charge can change after about $\lambda^{-1}$ steps. Under weak integrability breaking, each charge, corrected by local terms of order $\lambda$, commutes with the perturbed step up to higher orders in $\lambda$~\cite{surace_weak_2023, vanovac_finitesize_2024}. The construction of such perturbations from local generators extends to brickwork circuits. Weak perturbations of the Floquet XXZ circuit remain an open problem~\cite{surace_weak_2023, surace_google_xxz_2024, vanovac_classical_2026}.

Quantum cellular automata are the quantum counterparts of classical cellular automata, lattices of cells that a single local rule updates everywhere in discrete time steps~\cite{farrelly_review_2020, arrighi_overview_2019}. Classical cellular automata show how simple local rules generate complex behavior, and some of them are capable of universal computation~\cite{cook_universality_2004, wolfram_1983}. Quantum cellular automata serve as discretizations of quantum field theories and as a model of quantum computation~\cite{farrelly_review_2020, arrighi_overview_2019}. A brickwork of local gates on a digital quantum processor implements one directly. In many-body physics they include the Floquet PXP automaton~\cite{wilkinson_2020}, a discrete-time version of the constrained model in which many-body scars were found~\cite{turner_2018}. In a Goldilocks QCA, a gate updates a qubit only when its neighborhood is balanced, with exactly one of its two neighbors in $|1\rangle$~\cite{Hillberry_2021}. These rules build networks of mutual information between qubits with the large clustering, short path length and broad distribution of node strength found in small-world networks such as social and biological ones~\cite{Hillberry_2021, jones_small-world_2022}. On the Google processor such networks persisted through more than $1000$ two-qubit gates once the data were postselected on a conservation law~\cite{jones_small-world_2022}. Most Goldilocks rules show signs of nonintegrability, while one family, which includes the rule run on hardware, maps to free fermions~\cite{hillberry_integrability_2024}. The same gates therefore build both integrable and nonintegrable circuits, so integrability can be broken by a controlled amount.

Here we study the free-fermion Goldilocks QCA on a ring of $N$ qubits with periodic boundary conditions. The gates act in a brickwork, first on the even sites and then on the odd sites. Brickwork circuits can also be integrable without free fermions, as in the Trotterized Heisenberg chain of Vanicat et al.~\cite{vanicat_trotterization_2018}. A classical computer simulates free-fermion circuits efficiently~\cite{valiant_2002, terhal_divincenzo_2002, jozsa_miyake_2008}, so the free-fermion limit is a controlled starting point. We break integrability in two ways, both of which keep the three-site gates and translation by two sites. For perturbations, We mix in the rule $T_1$, which fires a gate when both neighbors are in $|0\rangle$ as in the PXP constraint, or we rotate the single-qubit gate off the free-fermion family. Reference~\cite{patnaik_paper2_2026} treats the continuous-time Hamiltonians generated by the same circuits. Paletta and Prosen study the integrability of quantum and stochastic deformations of a related automaton, rule 54~\cite{paletta_prosen_2026}. Rydberg-atom arrays realize related constrained dynamics~\cite{white_dualspecies_2026, datla_facilitated_2026}.

We obtain four results. Throughout, $\lambda$ is the strength of the perturbation, and $\hat\jmath_d$ is the current that moves a fermion by an even number $d$ of sites, which the circuits conserve at $\lambda=0$. First, at the free-fermion point the circuits have a non-Abelian algebra of local conserved charges quadratic in the fermions. The number of such charges on at most $r$ consecutive sites grows as $4r$, twice as fast as in a generic free-fermion circuit with the same two-site unit cell, because each fermion mode has the same quasienergy as the mode whose quasimomentum differs by $\pi$. A search over operators on up to six consecutive sites finds no other local charges. Second, under rule mixing, effects of first order in $\lambda$ build up over about $\lambda^{-1}$ steps. On this time scale, the terms of the perturbation that are quadratic in the fermion operators rotate some of the quadratic charges into one another but leave the currents unchanged. In our numerical calculations, the currents change on this time scale only through terms that break fermion parity, and the rate of this change falls as the ring grows. Third, on every ring whose length is not a power of two, translation by two sites can be read from the spectrum of a current that is no longer conserved. When $N/\gcd(N,d)$ is a power of an odd prime $p$, the eigenvalue of $\hat\jmath_d$ fixes the total quasimomentum, an integer in units of $2\pi/N$, modulo $p$, at least up to a sign. This remainder defines the island index. The index is conserved at every $\lambda$, so the eigenvalues of the current split into groups, the islands, that the perturbed circuit never connects. The islands are not a new conservation law, and unlike Hilbert-space fragmentation they follow from a conventional symmetry~\cite{moudgalya_review_2022}. Fourth, on the N\'eel state $|0101\cdots01\rangle$, reflection symmetry fixes the mean of every current at zero. The current variance grows at first no faster than $t^4$, where $t=\lambda n$ and $n$ counts Floquet steps. We compute how fast the charges change on rings of at most $22$ sites, so on larger rings a measurement on a device would be a new result. The islands are a general feature of translation-invariant qubit models. The proof uses only the spectrum of $\hat\jmath_d$ and translation by two sites, so no circuit or Hamiltonian with this symmetry, integrable or not, can move a state from one island to another. The islands therefore give a quantum processor an analytic benchmark on arbitrarily long rings.

Earlier work found other forms of persistence. Quasi-conserved charges have been constructed in perturbed one-dimensional Bose gases~\cite{brandino_glimmers_2015}. In finite-dimensional systems, each conserved operator splits into a robust part, which stays close to its initial value under a weak perturbation, and a fragile part~\cite{burgarth_kolmogorov-arnold-moser_2021}. Studies of the anisotropic Dicke model found integrable-like level statistics for perturbations small compared with the level spacing~\cite{yu_dicke_kam_2022}. Quantum spin systems on a lattice, driven periodically at a frequency far above the local energy scales, nearly conserve an effective Hamiltonian for a time almost exponential in the frequency~\cite{abanin_rigorous_2017}. A deformed Floquet Ising chain shows slow decay of a defect mode~\cite{yan_duality_defect_2025}. Deformed classical automata keep a few exact nonthermal Floquet eigenstates~\cite{iadecola_vijay_2020}. The islands have a different origin. They follow from an exact symmetry, so they hold at every perturbation strength and for every initial state.

Section~\ref{sec:model} defines the circuits, their two perturbations and their algebra of local charges. Section~\ref{sec:mechanism} derives the island rule and the first-order response of the charges. Section~\ref{sec:diagnostics} compares these predictions with exact numerics, and Sec.~\ref{sec:hardware} turns them into tests for quantum processors. The appendices contain the derivations and the results resolved by momentum sector.

\section{Model and conserved charges}
\label{sec:model}

We study quantum cellular automata that update a ring of qubits with three-site controlled gates. For one family of single-qubit gates they map to free fermions, whose local conserved charges we find in full.

\subsection{Goldilocks QCA}
\label{sec:model:goldilocks}

We consider quantum cellular automata (QCA) on a ring of $N$ qubits with periodic boundary conditions. Each update applies a single-qubit gate $\hat V_j$ to a target qubit $j$, conditioned on the states of its two neighbors $j-1$ and $j+1$~\cite{Hillberry_2021}. The circuit updates all even sites and then all odd sites, so we take $N$ even. On a ring of odd length the sites $N-1$ and $0$ would be neighbors of the same parity.

Each update is a generalized Toffoli gate of CCV form. The standard Toffoli gate flips the target when both controls are in $|1\rangle$. The generalized gate instead applies $\hat V_j$ for the neighbor states selected by an activation rule $c_{\eta\mu}\in\{0,1\}$, where $c_{\eta\mu}=1$ means that $\hat V_j$ acts when the left neighbor is in $|\eta\rangle$ and the right neighbor in $|\mu\rangle$. In operator form,
\begin{equation}
\begin{split}
\hat{u}_j = {}&\sum_{\eta,\mu \in \{0,1\}} c_{\eta\mu}\,
   \hat{P}^{\eta}_{j-1}\,\hat{V}_j\,\hat{P}^{\mu}_{j+1}\\
   &+ \sum_{\eta,\mu \in \{0,1\}} (1 - c_{\eta\mu})\,
   \hat{P}^{\eta}_{j-1}\,\hat{I}_j\,\hat{P}^{\mu}_{j+1},
\end{split}
\label{eq:CCU}
\end{equation}
with $\hat{P}^{0}_j = |0\rangle\langle 0|_j$ and $\hat{P}^{1}_j = |1\rangle\langle 1|_j$ the projectors onto the two states of qubit $j$.

We label a rule $T_R$ by its rule number $R=\sum_{\eta,\mu}c_{\eta\mu}\,2^{2\eta+\mu}$~\cite{Hillberry_2021}. The Goldilocks rule $T_6$ has $c_{01} = c_{10} = 1$ and $c_{00} = c_{11} = 0$, so its gate fires when the two neighbors differ. The projector onto these neighbor states, in which the exclusive OR (XOR) of the two neighbors is $1$, is $\hat{P}^{\rm XOR}_j = \tfrac{1}{2}(\hat{I} - \hat{\sigma}^z_{j-1}\hat{\sigma}^z_{j+1})$. The rule $T_1$ fires its gate only when both neighbors are in $|0\rangle$. This is the constraint of the PXP model of Rydberg-atom chains, in which an atom changes state only when both of its neighbors are in the ground state~\cite{Hillberry_2021, turner_2018}. In continuous time the PXP model is nonintegrable and has scarred eigenstates~\cite{turner_2018, moudgalya_review_2022}. With $\hat V=\hat\sigma^x$, the $T_1$ circuit is the deterministic Floquet PXP automaton, an integrable reversible cellular automaton~\cite{wilkinson_2020}. The rule $T_7$ fires its gate unless both neighbors are in $|1\rangle$, so it combines $T_1$ and $T_6$.

\begin{figure*}[t]
    \centering
    \subfloat[\label{fig:arrangement}]{%
        \includegraphics[width=0.32\textwidth]{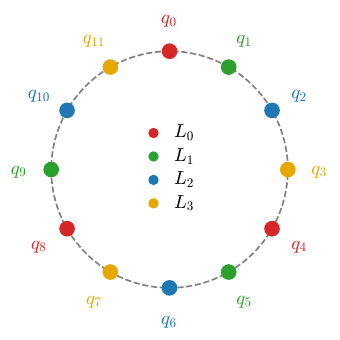}}%
    \hfill
    \subfloat[\label{fig:circuit}]{%
        \includegraphics[width=0.60\textwidth]{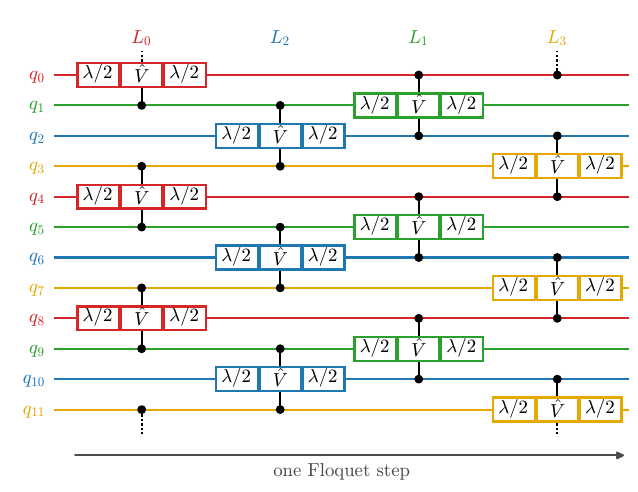}}%
    \par
    \caption{(a) Twelve qubits on a ring, colored by sublattice $L_0$ to $L_3$. (b) One Floquet step of the perturbed circuit of Eqs.~(\ref{eq:Floquet}) and~(\ref{eq:Strang}) for $N=12$. Each group of three boxes is one gate, the single-qubit gate $\hat V$ between two perturbation factors of strength $\lambda/2$, as in the rule-mixing perturbation of Sec.~\ref{sec:model:perturbations}. The dots mark the two neighbors that control each gate. The gate $\hat V$ acts when exactly one of them is in $|1\rangle$, and the perturbation factors act only when both are in $|0\rangle$. Dashed stubs at the top and bottom connect across the periodic boundary, and the layers act from left to right in the order $L_0$, $L_2$, $L_1$, $L_3$.}
    \label{fig:schematic}
\end{figure*}

One Floquet step updates the even sites and then the odd sites,
\begin{align}
\hat{U} &= \hat{U}^{(L_3)}\,\hat{U}^{(L_1)}\,\hat{U}^{(L_2)}\,\hat{U}^{(L_0)}
= \hat{U}^{\text{odd}}\,\hat{U}^{\text{even}},
\label{eq:Floquet-oddeven}\\
\hat{U}^{(L_\ell)} &= \prod_{j \in L_\ell} \hat u_j,
\label{eq:Floquet}
\end{align}
where the sublattice $L_\ell$, for $\ell = 0, 1, 2, 3$, holds the sites $\ell, \ell+4, \ell+8, \ldots$ up to $N-1$. Gates on sites of one parity commute, because each changes only its own target and reads only sites of the other parity. Each half of the step is therefore a single layer, $\hat U^{\rm even}=\hat U^{(L_2)}\hat U^{(L_0)}$ or $\hat U^{\rm odd}=\hat U^{(L_3)}\hat U^{(L_1)}$. Neighboring gates of one layer share a control qubit, so we draw each layer as two sublattices (Fig.~\ref{fig:schematic}).

We parameterize the single-qubit gate as
\begin{equation}
\begin{split}
\hat{V}(\varphi,\upsilon,\beta,\gamma) &= e^{i\varphi}\!
\begin{pmatrix}
   \cos(\upsilon/2) & -e^{i\gamma}\sin(\upsilon/2) \\
   e^{i\beta}\sin(\upsilon/2) & e^{i(\beta+\gamma)}\cos(\upsilon/2)
\end{pmatrix}\\
&= e^{i[\varphi+(\beta+\gamma)/2]}\,\hat R_z(\beta)\,\hat R_y(\upsilon)\,\hat R_z(\gamma),
\end{split}
\label{eq:Vgate}
\end{equation}
with $\hat R_z(\theta)=e^{-i\theta\hat\sigma^z/2}$ and $\hat R_y(\theta)=e^{-i\theta\hat\sigma^y/2}$ the rotations by $\theta$ about the $z$ and $y$ axes. Here $\varphi$ is a phase, and $\upsilon$, $\beta$ and $\gamma$ are the Euler angles of the rotation. The gate is controlled, so $\varphi$ is a relative phase between neighbor states that fire the gate and those that do not, and it cannot be set to zero by convention.

Goldilocks circuits map exactly to free fermions, and their dynamics are integrable, whenever the gate satisfies~\cite{hillberry_integrability_2024}
\begin{equation}
\varphi = 0, \qquad \beta+\gamma\ \text{an integer multiple of}\ \pi.
\label{eq:ff-condition}
\end{equation}
The Jordan--Wigner transformation $\hat a_j=\prod_{j'<j}\hat\sigma^y_{j'}\,(\hat\sigma^z_j+i\hat\sigma^x_j)/2$ turns each qubit into a fermion mode~\cite{hillberry_integrability_2024}. A site is occupied when its qubit points along $-y$, with $\hat n_j=\hat a^\dagger_j\hat a_j=(1-\hat\sigma^y_j)/2$, and the string of $\hat\sigma^y$ on the sites to its left supplies the fermion sign. For a gate that satisfies Eq.~(\ref{eq:ff-condition}), the Floquet step acts in each fermion-parity sector as a linear transformation of the fermion creation and annihilation operators that does not conserve the number of fermions. A uniform rotation of every qubit about the $z$ axis commutes with the control projectors and changes $\beta$ while keeping $\beta+\gamma$ fixed, so it suffices to take $\beta=0$. The Pauli gates and the Hadamard gate $\hat{H} = (\hat{\sigma}^x + \hat{\sigma}^z)/\sqrt{2}$ satisfy Eq.~(\ref{eq:ff-condition}), while the phase gates $\hat{S}$ and $\hat{T}$ violate the condition.

We study the gates
\begin{equation}
\hat V_{\rm free}(\alpha)=\cos\alpha\,\hat\sigma^z+\sin\alpha\,\hat\sigma^x,
\label{eq:Vfree}
\end{equation}
the family $\hat V_{\rm free}(\alpha,0,-)$ of Ref.~\cite{hillberry_integrability_2024}. Every gate of this family squares to the identity. The argument of App.~\ref{app:Weff} about the two momentum channels of the perturbation holds for gates with this property. The analytic results below hold for every gate of this family. The numerical results are case studies at the Hadamard gate, $\alpha=\pi/4$, the midpoint of the family between $\hat\sigma^z$ and $\hat\sigma^x$ and the gate run on a superconducting processor by Jones et al.~\cite{jones_small-world_2022}. We recomputed the rates, plateaus, tower islands and the quantities of the N\'eel state at $\alpha=0.7$ on rings of up to $14$ sites. The zeros, the scalings with $N$ and the island counts agree with those at the Hadamard gate. Only the constants that depend on the gate change. We denote by $\hat U_0$ the Floquet step with rule $T_6$ and a gate of this family. The integer $n$ counts Floquet steps, in units of the Floquet period.

\subsection{Perturbation axes}
\label{sec:model:perturbations}

We break integrability in two ways, each of which keeps the circuit a QCA of three-site gates and keeps the layered form of the Floquet step,
\begin{equation}
\hat{U}(\lambda) =
   \hat{U}^{\rm odd}(\lambda)\,\hat{U}^{\rm even}(\lambda).
\label{eq:Ulambda}
\end{equation}
All our results on the dynamics are for rule mixing, which mixes the rule $T_1$ into $T_6$ with strength $\lambda\in[0,1]$. Gate rotation, by an angle $\delta$, turns the single-qubit gate off the free-fermion manifold, and we use it as the second perturbation axis (Sec.~\ref{sec:diagnostics:islands}). To first order each perturbation acts through a local generator $\hat{W}_{\rm eff}$,
\begin{equation}
\hat{U}(\lambda) = \big(\hat{I} - i\lambda \hat{W}_{\rm eff}
   + \mathcal{O}(\lambda^2)\big)\hat{U}_0,
\label{eq:Weff}
\end{equation}
with $\lambda$ replaced by $\delta$ for gate rotation. Appendix~\ref{app:Weff} gives $\hat{W}_{\rm eff}$ for both perturbations and the exact factorization of $\hat U(\lambda)$ for rule mixing.

\paragraph{Rule mixing.}
Each gate of $T_6$ is placed between two perturbation factors of strength $\lambda/2$,
\begin{equation}
\begin{aligned}
\hat u_j(\lambda)
&=
e^{-i\lambda\hat g_j^{\rm rule}/2}
\,\hat u_j\,
e^{-i\lambda\hat g_j^{\rm rule}/2},\\
\hat g_j^{\rm rule}&=\frac{\pi}{2}\,\hat P^{00}_j\,(\hat I_j-\hat V_j),
\end{aligned}
\label{eq:local-strang}
\end{equation}
where $\hat P^{00}_j=|00\rangle\langle 00|_{j-1,j+1}$ projects onto both neighbors in $|0\rangle$. The gates we study square to the identity, so $\hat V_j=e^{-i\pi(\hat I_j-\hat V_j)/2}$ and $\frac{\pi}{2}(\hat I_j-\hat V_j)$ is the generator of $\hat V_j$. The operator $e^{-i\lambda\hat g_j^{\rm rule}}$ is therefore the $T_1$ gate raised to the power $\lambda$. The factors act only where both neighbors are in $|0\rangle$ and $\hat V_j$ acts only where they differ, so $\hat u_j(\lambda)$ is a single controlled gate. This gate applies $\hat V_j$ when the neighbors differ, $\hat V_j^{\lambda}=e^{-i\lambda\pi(\hat I-\hat V_j)/2}$ when both are in $|0\rangle$, and the identity when both are in $|1\rangle$. At $\lambda=1$ this gate fires $\hat V_j$ unless both neighbors are in $|1\rangle$, which is the rule $T_7$. All factors on one sublattice commute, so the perturbed layer has the same form,
\begin{equation}
\begin{aligned}
\hat U^{(L_\ell)}(\lambda)
&=\prod_{j\in L_\ell}\hat u_j(\lambda)\\
&=\hat U_{\rm pert}^{(L_\ell)}(\lambda/2)\,
  \hat U^{(L_\ell)}\,
  \hat U_{\rm pert}^{(L_\ell)}(\lambda/2),
\end{aligned}
\label{eq:Strang}
\end{equation}
with
\begin{equation}
\hat U_{\rm pert}^{(L_\ell)}(\lambda/2)
=
\exp\Big(
-i\frac{\lambda}{2}
\sum_{j\in L_\ell}\hat g_j^{\rm rule}
\Big),
\label{eq:rule-pert-layer}
\end{equation}
and the Floquet step composes the perturbed layers in the order of Eq.~(\ref{eq:Floquet-oddeven}).

\paragraph{Gate rotation.}
Gate rotation keeps the rule $T_6$ and replaces the gate by $\hat V e^{-i\delta\hat P^1}$. By Eq.~(\ref{eq:Vgate}) this shifts $\gamma$ to $\gamma-\delta$, so $\beta+\gamma$ leaves the multiples of $\pi$ that Eq.~(\ref{eq:ff-condition}) requires. The generator of the rotation,
\begin{equation}
\hat g^{\rm gate}_j=\hat P^{\rm XOR}_j\otimes\hat P^1_j,
\label{eq:gate-deform}
\end{equation}
acts only where $T_6$ fires, and adds a phase $-\delta$ to a target in $|1\rangle$ before the gate acts. The XOR control never fires on the N\'eel state $|0101\cdots01\rangle$, so that state is stationary along this axis. We therefore study the N\'eel state under rule mixing only (Sec.~\ref{sec:perturbation:moments}). A gate leaves the free-fermion manifold through two independent angles, the phase $\varphi$ and the sum $\beta+\gamma$, so we perturb the gate along both angles (Sec.~\ref{sec:diagnostics:islands}).

\subsection{Symmetries}
\label{sec:model:symmetries}

Both perturbations keep two symmetries of the circuit, translation by two sites and reflection about a site. Translation defines the momentum sectors and, in Sec.~\ref{sec:mechanism}, the island index. A shift of two sites maps the even layer and the odd layer each onto itself, and a shift of one site exchanges them. The brickwork therefore has a two-site unit cell, like a crystal with two atoms per cell. Any circuit with the same structure commutes with the translation $\hat\tau^2$ by two sites but not with the translation $\hat\tau$ that moves every qubit by one site. As a result, quasimomentum is conserved only modulo $\pi$, and $\hat U_0$ couples each fermion mode $k$ to the mode $k+\pi$.

$\hat U_0$ also commutes with the fermion parity $\hat{\mathcal P}=\prod_j\hat\sigma^y_j$, so $\hat U_0$ creates and destroys fermions only in pairs. Only whole layers commute with $\hat{\mathcal P}$. A single gate obeys $\hat{\mathcal P}\hat u_j\hat{\mathcal P}=\hat u_j\hat\sigma^z_{j-1}\hat\sigma^z_{j+1}$, and the factors $\hat\sigma^z$ cancel in pairs within the even layer and within the odd layer, but not within one sublattice $L_\ell$. Both perturbations break this parity. The factors of rule mixing in Eq.~(\ref{eq:local-strang}) act on the target only when both neighbors are in $|0\rangle$. This conditional operation does not conserve fermion parity, so it couples the two parity sectors. The fermion modes are $\hat{a}_k=N^{-1/2}\sum_j e^{-ikj}\hat a_j$. The Jordan--Wigner string makes the fermion boundary condition depend on the parity, so $k$ is an integer multiple of $2\pi/N$ for odd fermion parity and a half-integer multiple for even parity. 

The base and perturbed circuits preserve translation by two sites, $[\hat U(\lambda),\hat\tau^2]=0$. The eigenvalues of $\hat\tau^2$ are $e^{-4\pi i m/N}$, with $m=0,\ldots,N/2-1$, and remain conserved at every perturbation strength $\lambda$. We refer to the subspace associated with a fixed $m$ as a momentum sector, with $m=0$ denoting the zero-momentum sector. The perturbed circuit also commutes with the half-step operator $\hat U_{1/2}=\hat U^{\rm odd}(\lambda)\hat\tau$, which satisfies $\hat U_{1/2}^2=\hat U(\lambda)\hat\tau^2$. Numerical results that depend on the momentum sector are labeled by $m$; otherwise, they refer to the full Hilbert space.

The circuit and both perturbations also preserve site-centered reflection symmetry, generated by $\hat{\mathcal R}$, which maps site $j$ to $-j$ modulo $N$. On an even-length ring, the reflection axis passes through two diametrically opposite sites, preserving the even and odd sublattices while exchanging the left and right neighbors of each target. Since the activation rules are invariant under this exchange, $[\hat{\mathcal R},\hat U(\lambda)]=0$. The fermionic currents are odd under reflection, $\hat{\mathcal R}\hat\jmath_d\hat{\mathcal R}^\dagger=-\hat\jmath_d$. Consequently, their expectation values vanish throughout the evolution of a reflection-symmetric initial state, including the N\'eel state $|0101\cdots01\rangle$ (Sec.~\ref{sec:perturbation:moments}).

\subsection{Local charges}
\label{sec:model:charges}
\label{sec:model:tower}

We define a local charge of range $r$ as a sum of Pauli-string densities over translations by two lattice sites, with each density supported on at most $r$ consecutive qubits. Integrable systems differ in how many independent local charges they have on at most $r$ sites (Table~\ref{tab:superint}). In an interacting chain solved by the Bethe ansatz the transfer matrix yields a new charge for each added site, so the count grows as $r$~\cite{grabowski_mathieu_1995}. In a generic free-fermion chain, such as the transverse-field Ising chain, it grows as $2r$~\cite{fagotti_essler_2013}. A generic free-fermion circuit with a two-site unit cell has four quasienergy bands with distinct eigenphases at each cell quasimomentum, so its count also grows as $2r$. In the integrable Goldilocks circuits, which have the same two-site cell, it grows as $4r$.

\begin{table}[t]
\caption{\label{tab:superint}Scaling of the number of local charges with the number $r$ of sites they act on, up to constant offsets (App.~\ref{app:charges}). Charges are counted as sums invariant under translation by the unit cell of the second column. Interacting integrable chains are those solved by the Bethe ansatz. The free-fermion circuit is a generic one with a two-site cell.}
\begin{ruledtabular}
\begin{tabular}{llcl}
Model & Cell & Charges & Origin\\
\hline
Interacting integrable & 1 site & $r$ & one per added site\\
Free-fermion chain & 1 site & $2r$ & even and odd in $k$\\
Kicked Ising chain & 1 site & $2r$ & $k,-k$ pairs nonlocal\\
Free-fermion circuit & 2 sites & $2r$ & four distinct bands\\
Goldilocks circuits & 2 sites & $4r$ & $k,k+\pi$ pairs local\\
\end{tabular}
\end{ruledtabular}
\end{table}

The free-fermion Floquet operator conserves the occupations of its quasiparticle modes. In one Floquet step, a quasiparticle in mode $k$ acquires the phase factor $e^{-i\varepsilon(k)}$, where $\varepsilon(k)$ is its single-particle quasienergy, defined modulo $2\pi$. Although individual mode occupations are nonlocal, suitable Fourier combinations generate local quadratic conserved charges. In particular, the cosine and sine harmonics give rise to two families of charges with increasing spatial range, corresponding to distinct combinations of fermion bilinears. Additional quadratic conservation laws arise when the single-particle quasienergy spectrum is degenerate. If two modes $k$ and $k'$ have equal quasienergy modulo $2\pi$, operators transferring a quasiparticle between them also commute with the Floquet evolution. Whether these additional conserved operators can be assembled into local charges depends on the momentum structure of the degeneracy. In the kicked Ising chain, the relevant degeneracy relates $k$ and $-k$. The corresponding bilinears transfer momentum $2k$, which varies throughout the Brillouin zone, and therefore do not generate additional local, translation-periodic charge families. In the Goldilocks QCA, by contrast, the degeneracy relates modes separated by the fixed momentum $\pi$. Such bilinears are invariant under translation by two sites, since $e^{2i\pi}=1$, and suitable finite Fourier combinations yield additional local conserved charges. Fagotti identified the same mechanism in free-fermion Hamiltonians whose single-particle energies are equal at $k$ and $k+\pi$, where the extra local conservation laws form a non-Abelian algebra, characteristic of superintegrability~\cite{fagotti2014conservation}.

The Floquet step $\hat U_0$ couples $\hat a_k$ only to $\hat a_{k+\pi}$, $\hat a^\dagger_{-k}$ and $\hat a^\dagger_{-k-\pi}$, and the quasiparticles come in degenerate pairs with quasienergy $\varepsilon(k)$. For the gates of Eq.~(\ref{eq:Vfree}),
\begin{equation}
\cos\varepsilon(k)=-\cos^2\alpha-\sin^2\alpha\,\cos 2k .
\label{eq:dispersion}
\end{equation}

The algebra of local quadratic charges follows from the degeneracies of the single-particle Floquet operator. In the Majorana representation, the two-site unit cell contains four Majorana components. The single-particle map does not mix the Majorana components of the two sublattices (App.~\ref{app:charges}). The circuit therefore acts as two decoupled Majorana chains with the same dispersion, so every quasienergy is doubly degenerate. At generic cell quasimomentum $K=2k$, the quasimomentum of the two-site unit cell, the Floquet evolution of the four components is a $4\times4$ matrix $F(K)$ with eigenphases $\pm\varepsilon(k)$, each twofold degenerate. A quadratic operator with anti-Hermitian Bloch matrix $M(K)$ is conserved if and only if
\begin{equation}
    [M(K),F(K)]=0
    \qquad\text{for every }K.
    \label{eq:quadratic-conservation}
\end{equation}
Since the two quasienergy doublets have distinct eigenphases at generic $K$, a conserved quadratic operator acts independently within each doublet. The resulting algebra is $\mathfrak{u}(2)\oplus\mathfrak{u}(2)$: each doublet supports an identity generator and three generators of $\mathfrak{su}(2)$. The two identity generators span the center of the quadratic conserved-charge algebra, while the remaining six generators form two mutually commuting $\mathfrak{su}(2)$ algebras. The local conservation laws therefore need not commute with one another, placing the integrable Goldilocks circuits in the class of systems with non-Abelian integrability~\cite{fagotti2014conservation,hillberry_integrability_2024}. A maximal commuting family can be constructed from the two central generators and one generator from each doublet, yielding $N$ independent commuting quadratic charges on a finite ring of $N$ sites.

We obtain all local quadratic charges from eight generating families, or \emph{towers}. Table~\ref{tab:towers} lists their lowest-range generators as Pauli strings, where $[\cdot]$ denotes a sum over all lattice sites and $[[\cdot]]$ a sum over the even sublattice. Each tower is generated by a map $S$ that multiplies the Bloch matrix of a conserved charge by $2\cos K$:
\begin{equation}
    M_Q(K)\xrightarrow{\;S\;}
    M_{S(Q)}(K)=2\cos K\,M_Q(K).
    \label{eq:tower-map-main}
\end{equation}
Because $2\cos K=e^{iK}+e^{-iK}$, this operation shifts the relative positions of fermionic operators by one two-site unit cell in either direction, increasing the maximum spatial support by two sites. As a scalar multiplication, it preserves the commutation relation in Eq.~\eqref{eq:quadratic-conservation}. Repeated application of $S$ to the eight generators produces a complete basis of local quadratic charges (App.~\ref{app:charges}). Their number with support on at most $r$ consecutive sites is $4r-5$ for $2\leq r\leq N/2$. On finite rings, the space of quadratic charges invariant under two-site translation has dimension $2N$ in the even fermion-parity sector and $2N+2$ in the odd sector, including finite-size contributions from special momenta.

To test whether additional nonquadratic conservation laws occur at short ranges, we searched the full space of two-site-translation-invariant Pauli-string operators supported on up to six consecutive sites. At $\alpha=\pi/4$, $0.7$, and $1.2$, the numerical null spaces contain only the quadratic charges identified above, with the six-site search performed on $N=12$ and an additional check at the Hadamard point on $N=14$ (App.~\ref{app:charges}). These calculations establish completeness through six-site support for the tested finite systems; they do not exclude nonquadratic conserved charges of larger support.

\begin{table*}[t]
\caption{
\label{tab:towers}
Generators of the eight towers of local quadratic conserved
charges, with $t_\alpha=\tan\alpha$ (App.~\ref{app:charges}).
Here $[\cdot]$ denotes a sum over all lattice sites, while
$[[\cdot]]$ denotes a sum over even starting sites.
The column generated charges gives a convenient higher-range charge
generated by the map $S$ of Eq.~(\ref{eq:S-map}), possibly
after adding or subtracting lower-range conserved charges.
Each application of $S$ extends the maximum support by two
sites while potentially producing shorter-range terms.
The exact relations are given in Eq.~(\ref{eq:tower-relations}).
The final column identifies the generators belonging to
a maximal commuting family. The even-current tower and the quasienergy tower lie in the center of the algebra of conserved quadratic charges,
so their members commute with every charge
in that algebra.
}
\begin{ruledtabular}
\begin{tabular}{llll}
Generator & Pauli representation & generated charges & Commuting family \\
\hline
$\hat Q_1$
& $[\sigma_z\sigma_z]$
& $\hat Q_5$
& No \\[4pt]

$\hat Q_2$
& $t_\alpha[\sigma_x\sigma_x]+[\sigma_x\sigma_z]+[\sigma_z\sigma_x]$
& $\hat Q_6$
& No \\[4pt]

$\hat Q_9$
& $t_\alpha[[\sigma_x\sigma_x]]-t_\alpha[[\sigma_z\sigma_z]]
   +[[\sigma_x\sigma_z]]+[[\sigma_z\sigma_x]]$
& $\hat Q_{13}$
& No \\[4pt]

$\hat\jmath_2=\hat Q_3$
& $[\sigma_x\sigma_y\sigma_z]-[\sigma_z\sigma_y\sigma_x]$
& $\hat\jmath_4=\hat Q_8$
& Central \\[4pt]

$\hat Q_4$
& $[\sigma_y]+[\sigma_z\sigma_y\sigma_z]
   +t_\alpha[\sigma_x\sigma_y\sigma_z]$
& $\hat Q_7$
& Yes \\[4pt]

$\hat Q_{10}$
& $[[\sigma_x\sigma_y\sigma_z]]
   -[[\sigma_z\sigma_y\sigma_x]]$
& $\hat Q_{15}$
& Yes \\[4pt]

$\hat Q_{11}$
& $[[\sigma_y]]+[[\sigma_z\sigma_y\sigma_z]]
   +[[\sigma_x\sigma_y\sigma_z]]$
& $\hat Q_{14}$
& Yes \\[4pt]

$\hat Q_{12}$
& $[[\sigma_x\sigma_x]]
   +[[\sigma_z\sigma_y\sigma_y\sigma_z]]$
& $S(\hat Q_{12})-\hat Q_1$
& No
\end{tabular}
\end{ruledtabular}
\end{table*}

The map $S$ does not necessarily produce the next charge in the chosen basis directly. For example, $S\hat Q_1=\hat Q_5$, whereas $\hat Q_6=S\hat Q_2+\hat Q_2-t_\alpha(\hat Q_5+\hat Q_1)$. The additional terms remove lower-range contributions from the generated operator. These linear combinations remain conserved because each constituent commutes with the unperturbed Floquet operator.

Four charges used in the perturbative analysis and numerical
diagnostics are
\begin{subequations}
\label{eq:Qa}
\begin{align}
\hat Q_1
&= [\hat\sigma^z\hat\sigma^z],
\\
\hat Q_3=\hat\jmath_2
&= [\hat\sigma^x\hat\sigma^y\hat\sigma^z]
 - [\hat\sigma^z\hat\sigma^y\hat\sigma^x],
\\
\hat Q_5
&= [\hat\sigma^x\hat\sigma^x]
 + [\hat\sigma^z\hat\sigma^y
    \hat\sigma^y\hat\sigma^z],
\\
\hat Q_8=\hat\jmath_4
&= [\hat\sigma^x\hat\sigma^y\hat\sigma^y
    \hat\sigma^y\hat\sigma^z]
 - [\hat\sigma^z\hat\sigma^y\hat\sigma^y
    \hat\sigma^y\hat\sigma^x].
\end{align}
\end{subequations}
The charges $\hat Q_3$ and $\hat Q_8$ are the first two
even-range fermionic currents, while $\hat Q_1$ and
$\hat Q_5$ belong to the density-like charge families.

Several charges can be constructed by restricting
the sum of local densities to one sublattice.
We write $\hat q_{3,j}$ for the local Pauli-string density of $\hat Q_3$
anchored at site $j$, and likewise for the other charges, with the densities chosen as
in Table~\ref{tab:towers} and App.~\ref{app:charges}.
The seven sublattice-restricted charges are
\begin{equation}
\begin{aligned}
\hat Q_9
&=\sum_{j\ {\rm even}}
  \big(\hat q_{2,j}-t_\alpha\hat q_{1,j}\big),
\\
\hat Q_{10},\ldots,\hat Q_{15}
&=\sum_{j\ {\rm even}}\hat q_{3,j},\ \ldots,\ \sum_{j\ {\rm even}}\hat q_{8,j}.
\end{aligned}
\label{eq:Qnew}
\end{equation}
Thus, these charges are invariant under translation
by two sites but need not be invariant under translation
by one site. Together with the other local charges,
they constitute the fifteen independent conserved
charges with support on at most five consecutive sites.
Reference~\cite{hillberry_integrability_2024}
identified thirteen of them, $\hat Q_1$ through
$\hat Q_{13}$, whose labels we retain.

The two central directions of the conserved quadratic
algebra generate the even-current and quasienergy
towers through suitable momentum-dependent weights.
Their explicit construction is given in
App.~\ref{app:charges:towers}.

\subsection{Currents and the N\'eel state}
\label{sec:model:currents}

The island rule of Sec.~\ref{sec:mechanism} concerns the currents
\begin{equation}
\begin{split}
\hat\jmath_d \equiv \sum_j \big(
   &\hat{\sigma}^x_j\,
   (\hat{\sigma}^y)^{d-1}_{j+1,\ldots,j+d-1}\, \hat{\sigma}^z_{j+d} \\
   - &\hat{\sigma}^z_j\, (\hat{\sigma}^y)^{d-1}_{j+1,\ldots,j+d-1}\,
   \hat{\sigma}^x_{j+d}\big),
\end{split}
\label{eq:jd-spin}
\end{equation}
with $\hat Q_3=\hat\jmath_2$ and $\hat Q_8=\hat\jmath_4$. In the fermion language a current moves fermions over $d$ sites, its range, with no pairing terms,
\begin{equation}
\hat\jmath_d = -2i \sum_j \big( \hat{a}^\dagger_{j+d}\, \hat{a}_j
   - \hat{a}^\dagger_j\, \hat{a}_{j+d} \big),
\label{eq:jd-fermion}
\end{equation}
and in each fermion-parity sector it is diagonal in the mode occupations,
\begin{equation}
\hat\jmath_d = -4 \sum_k \sin(kd)\, \hat{n}_k,
\qquad \hat{n}_k = \hat{a}^\dagger_k \hat{a}_k,
\label{eq:jd-momentum}
\end{equation}
with $k$ on the integer or half-integer momentum grid of that sector (Sec.~\ref{sec:model:symmetries}).

Only the even-range currents are conserved by the integrable Floquet circuit. For even $d$, the momentum-space weights satisfy $\sin[(k+\pi)d]=\sin(kd)$, so the two folded momentum modes enter $\hat\jmath_d$ with equal coefficients. Including the particle-hole components, the corresponding quadratic Bloch matrix is proportional to the identity at each reduced quasimomentum and therefore commutes with the single-particle Floquet evolution. The even currents consequently belong to the center of the conserved quadratic-charge algebra. For odd $d$, the weights have opposite signs at $k$ and $k+\pi$, and the corresponding operator is not generally invariant under the Floquet evolution. Each even current is purely imaginary in the computational basis, so every real state, including every computational basis state, has zero mean current.

The density-like charges form the tower of $\hat Q_1$, which continues as
\begin{equation}
[\hat\sigma^x(\hat\sigma^y)^{2s-2}\hat\sigma^x]+[\hat\sigma^z(\hat\sigma^y)^{2s}\hat\sigma^z],\qquad s=1,2,\ldots,
\label{eq:Q1-tower}
\end{equation}
with $\hat Q_5$ as its member $s=1$. Unlike the currents, they are real and even under reflection. $\hat Q_1$ counts domain walls and is conserved by every Goldilocks QCA, so it can be used for postselective error mitigation~\cite{hillberry_integrability_2024}.

The N\'eel state $|\Psi_{\rm N\acute{e}el}\rangle=|0101\ldots01\rangle$, the initial state of Secs.~\ref{sec:perturbation:moments} and~\ref{sec:diagnostics:variance}, is a joint eigenstate of the tower of $\hat Q_1$, the even currents and the quasienergy tower. Every bond is a domain wall, so $\hat Q_1$ takes its extremal value $-N$. The two strings of Eq.~(\ref{eq:jd-spin}) cancel pairwise on the N\'eel state, so every current annihilates it. For the four charges used below,
\begin{gather}
\hat{Q}_1\, |\Psi_{\rm N\acute{e}el}\rangle = -N\,|\Psi_{\rm N\acute{e}el}\rangle,\\
\hat Q_5\, |\Psi_{\rm N\acute{e}el}\rangle = \hat\jmath_2\, |\Psi_{\rm N\acute{e}el}\rangle = \hat\jmath_4\, |\Psi_{\rm N\acute{e}el}\rangle = 0.
\end{gather}
The N\'eel state is not an eigenstate of the maximal commuting set of Table~\ref{tab:towers}, which does not contain $\hat Q_1$.

\section{Charges under perturbation}
\label{sec:mechanism}

Two mechanisms determine the fate of the integrable charges under rule mixing. First, the perturbation breaks current conservation but preserves translation by two sites. For certain ring lengths $N$ and current ranges $d$, the eigenvalue of $\hat\jmath_d$ fixes the total quasimomentum, counted in units of $2\pi/N$, modulo an odd prime, at least up to a sign. This remainder defines the \emph{island index}. The index is a function of the two-site translation, so it is conserved at every perturbation strength $\lambda$. Current eigenvalues with one value of the index form an \emph{island}. Within an island the perturbation can change the current, but it cannot move weight from one island to another. We show the islands in the transition matrix in Sec.~\ref{sec:mechanism:islands} and derive the number-theoretic condition for the index in Sec.~\ref{sec:mechanism:decomp}.

The second mechanism concerns the rate at which the charges change. The unperturbed Floquet operator has degenerate quasienergies, allowing the perturbation to couple distinct eigenstates with the same quasienergy. Such couplings produce resonant contributions that accumulate at first order in $\lambda$ over successive Floquet steps. We identify the resonant part of the perturbation and determine which charges exhibit this first-order secular dynamics.

\subsection{Islands}
\label{sec:mechanism:islands}

\begin{figure*}[t]
\centering
\includegraphics[width=\textwidth]{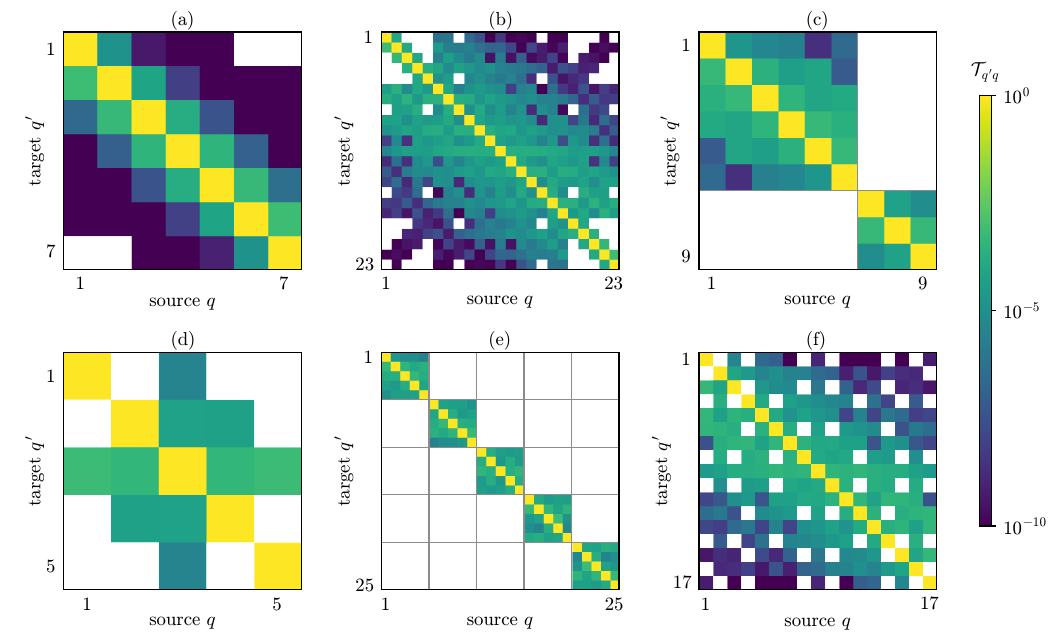}
\caption{Charge transition matrix $\mathcal T_{q'q}$ under rule mixing at $\lambda=10^{-2}$. Rows and columns are the distinct eigenvalues of the charge, grouped by island and ordered by value; grey lines separate islands, and white entries vanish. (a)--(c) $\hat Q_1$, $\hat\jmath_2$ and $\hat\jmath_4$ at $N=12$. (d)--(f) $\hat\jmath_4$ at $N=8$, $10$ and $16$. Islands form only for $\hat\jmath_4$ at $N=12$ and $10$, where $N'=3$ and $5$. Panel (f) is estimated by Lanczos projection averaged over $24$ random vectors.}
\label{fig:transition-matrix}
\end{figure*}
We test the islands with a transition matrix between the eigenspaces of a charge. Let $\hat{Q}=\sum_q q\,\hat{\Pi}_q$, where $\hat{\Pi}_q$ projects onto the eigenspace of eigenvalue $q$ and $d_q={\rm Tr}(\hat{\Pi}_q)$. We define the single-step charge transition matrix
\begin{equation}
\mathcal T_{q' q}(\lambda) \;=\; \frac{\big\| \hat{\Pi}_{q'}\, \hat{U}(\lambda)\,
   \hat{\Pi}_q \big\|_F^2}{d_q},
\label{eq:transition-matrix}
\end{equation}
with $\|\cdot\|_F$ the Frobenius norm. $\mathcal T_{q'q}$ is the probability, averaged over Haar-random states in eigenspace $q$, of finding the state in eigenspace $q'$ after one Floquet step. The matrix is the identity at $\lambda=0$, and at small $\lambda$ its off-diagonal elements are of order $\lambda^2$ (App.~\ref{app:variance-derivation}).

Two eigenvalues belong to the same island when a chain of nonzero elements of the transition matrix joins them. With the eigenvalues ordered by island, the transition matrix is block diagonal, and its elements between islands vanish,
\begin{equation}
\mathcal T_{q' q} \;=\; 0 \quad \text{for $q$ and $q'$ in different islands}.
\label{eq:island-decoupling}
\end{equation}
For example, at $N=12$ the nine eigenvalues of the current $\hat\jmath_4$ form two islands, of three and six eigenvalues [Fig.~\ref{fig:transition-matrix}(c)].

\subsection{Island rule}
\label{sec:mechanism:decomp}

The ring length $N$ and the current range $d$ alone decide whether $\hat\jmath_d$ forms islands. With $N'=N/\gcd(d,N)$ and $d'=d/\gcd(d,N)$, the current $\hat\jmath_d$ forms islands if
\begin{equation}
N' = p^{b},\qquad p\ \text{an odd prime},\quad b\ge 1,
\label{eq:island-rule}
\end{equation}
and it splits into at least $p$ islands when $d'$ is even and at least $(p+1)/2$ when $d'$ is odd. Every transition matrix we computed has exactly these numbers under perturbations that break fermion parity. On $N=12$, the smallest ring on which some even currents form islands and others do not, the current $\hat\jmath_4$, with $N'=3$ and $d'=1$, forms two islands, $\hat\jmath_8$, with $N'=3$ and $d'=2$, forms three, and $\hat\jmath_2$ and $\hat\jmath_6$, with $N'=6$ and $2$, form none.

The rule follows from two properties of the currents and one of the perturbation. In each fermion-parity sector a current is diagonal in the mode occupations, Eq.~(\ref{eq:jd-momentum}), so its eigenvalue on a Fock state is the sum of the single-mode values $-4\sin(kd)$ over the occupied modes. The two parity sectors have different momentum grids (Sec.~\ref{sec:model:symmetries}). The perturbation keeps two-site translation, so it conserves the quasimomentum modulo $\pi$, but it breaks fermion parity and moves weight between the two grids.

On the integer grid the single-mode value depends on the mode $k=2\pi\nu_k/N$, with integer $\nu_k$, only through $\nu_k d$ modulo $N$, so the modes fall into $N'$ classes,
\begin{equation}
\sin(kd) \;=\; \sin\!\big(2\pi \rho_k/N'\big),
\qquad \rho_k \equiv \nu_k\, d' \!\!\pmod{N'},
\label{eq:value-classes}
\end{equation}
and each class number $\rho_k$ occurs $\gcd(d,N)$ times around the ring. For odd $N'$ the half-integer grid carries the same $N'$ values. A half-integer mode takes the value of the class with the same quasimomentum modulo $N'$ when $d'$ is even, and of the class with the opposite quasimomentum when $d'$ is odd (App.~\ref{app:islandproof}). When $N'=p^b$, the class numbers of the occupied modes define the island index
\begin{equation}
\Phi_d \;=\; \Big(\sum_k n_k\, \rho_k\Big)\bmod p,
\label{eq:checksum}
\end{equation}
where $n_k\in\{0,1\}$ is the occupation number of mode $k$. On the integer momentum grid, where $k=2\pi\nu_k/N$, the island index is
\[
\Phi_d \equiv d'\sum_k n_k\nu_k
\pmod p.
\]
Thus $\Phi_d$ is proportional, modulo $p$, to the total many-body quasimomentum quantum number $\nu_{\rm tot}=\sum_k n_k\nu_k$. On the half-integer grid, the corresponding relation acquires a sign reversal when $d'$ is odd (App.~\ref{app:isl-grids}).

The prime-power condition ensures that the current eigenvalue determines $\nu_{\rm tot}$ modulo $p$, at least up to a sign. Specifically, when $N'=p^b$ with $p$ an odd prime, any two Fock states with the same eigenvalue $q$ of $\hat\jmath_d$ have the same value of $\Phi_d$ modulo $p$ on the integer momentum grid. This follows from the integer relations among the single-mode weights $\sin(2\pi\rho/N')$, as proved in App.~\ref{app:islandproof}. The half-integer grid carries the same single-mode current values, but its corresponding momentum residue changes sign when $d'$ is odd. Thus, for even $d'$ the current eigenvalue fixes $\Phi_d$, whereas for odd $d'$ it fixes the pair $\{\Phi_d,-\Phi_d\}$.

These labels are conserved because they correspond to eigenvalues of $\hat\tau^h$, or its symmetric combination $(\hat\tau^h+\hat\tau^{-h})/2$ for odd $d'$, where $h=d'N/p$ is even. Both operators are functions of the exact two-site translation symmetry and therefore commute with $\hat U(\lambda)$ at every perturbation strength. The argument uses no property of the circuit other than this symmetry, so the same islands appear under any evolution, circuit or Hamiltonian, that commutes with $\hat\tau^2$. Consequently, current eigenspaces carrying different labels cannot be connected by the perturbed evolution: their transition-matrix elements in Eq.~\eqref{eq:transition-matrix} vanish identically. The arithmetic condition therefore partitions the current spectrum into at least $p$ islands for even $d'$ and at least $(p+1)/2$ for odd $d'$.

At $N=12$ the index of $\hat\jmath_4$ follows from an operator identity,
\begin{equation}
\cos\!\left(\frac{\pi\, \hat\jmath_4}{3\sqrt{3}}\right)
\;=\;
\frac{1}{2}\big(\hat{\tau}^{\,4} + \hat{\tau}^{\,-4}\big)
\qquad (N = 12),
\label{eq:j4-identity}
\end{equation}
with $\hat{\tau}$ the one-site translation of Sec.~\ref{sec:model:symmetries} and the normalization of Eq.~(\ref{eq:jd-momentum}). The right-hand side is a function of $\hat{\tau}^{2}$, an exact symmetry of the perturbed circuit. Its eigenvalue $1$ marks the island $\Phi_4=0$, of dimension $1376$, and its eigenvalue $-1/2$ marks the folded island $\Phi_4=\pm1$, of dimension $2720$. Since $\hat\tau^2$ has eigenvalue $e^{-4\pi i m/N}$, the island $\Phi_4=0$ is the pair of momentum sectors $m=0$ and $m=3$. The other four sectors form the folded island. For $\hat\jmath_8$ the eigenvalue of $\hat\tau^8$ marks three islands, of dimensions $1376$, $1360$ and $1360$. In general the eigenvalue of $\hat\tau^{\,h}$, with $h=d'N/p$ an even integer, fixes the island index of every current that satisfies the rule, up to its sign for odd $d'$ (App.~\ref{app:islandproof}).

The islands are therefore translation symmetry seen in the spectrum of a charge that the perturbation no longer conserves. Their projectors are sums of powers of $\hat\tau$, so the perturbation creates no conserved operator beyond translation, a symmetry the circuit had before the perturbation. Hilbert-space fragmentation, in contrast, rests on conserved operators that are not functions of any conventional symmetry~\cite{moudgalya_review_2022}. Because $[\hat{U}(\lambda),\hat{\tau}^{2}]=0$ at every $\lambda$ along both axes, $\hat{\Pi}_{q'}\hat{U}(\lambda)\hat{\Pi}_q=0$ whenever $q$ and $q'$ carry different island indices, at every order in $\lambda$ and at every Floquet step. The perturbation can move weight inside an island but never between islands.

When $N'$ fails the rule, no index of this form exists. If $N'$ has two different prime factors, states of equal eigenvalue carry different values of $\sum_k n_k \rho_k$ modulo each of them, and if $N'$ is a power of two, states of equal eigenvalue carry different eigenvalues of $\hat\tau^{\,d'N/2}$ (App.~\ref{app:isl-grids}). For even $N'$ the nonzero single-mode values of the two grids are also disjoint. Every transition matrix we have computed for such currents under a perturbation that breaks fermion parity forms a single connected component (Table~\ref{tab:island-counts}). When $N$ is a power of two every $N'$ is a power of two, and no current has an island index. On every other ring, $\hat\jmath_{N/p}$ satisfies the rule for each odd prime factor $p$ of $N$, because $N/\gcd(N,N/p)=p$. A perturbation that conserves fermion parity has no fold, gives $p$ islands for every $d'$, and adds fermion parity as a second exact index (Sec.~\ref{sec:diagnostics:islands}).

\subsection{Change at first and second order}
\label{sec:perturbation:Weff}
\label{sec:mechanism:selection}

Transitions between islands vanish at every order in $\lambda$. To find how fast the allowed transitions change a charge, we expand the perturbed evolution to second order in $\lambda$.
The perturbation changes the conserved charges through
resonant and nonresonant contributions. After $n$ Floquet
steps, the Heisenberg-evolved charge
$\hat Q_a(n;\lambda)=
\hat U(\lambda)^{-n}\hat Q_a\hat U(\lambda)^n$
is governed at first order by the accumulated generator
\begin{equation}
\hat{\mathcal W}_n=\sum_{s=1}^{n}\hat W(s),
\qquad
\hat W(s)=
(\hat U_0^\dagger)^s\hat W_{\rm eff}\hat U_0^s.
\label{eq:accumulated-main}
\end{equation}
Writing the perturbed Floquet step as
\begin{equation}
\hat U(\lambda)=
\exp\left[
-i\lambda\hat W_{\rm eff}
-i\lambda^2\hat V_{\rm eff}
+\mathcal O(\lambda^3)
\right]\hat U_0,
\end{equation}
with $\hat W_{\rm eff}$ and $\hat V_{\rm eff}$
Hermitian, the second-order accumulated generator is
\begin{equation}
\begin{aligned}
\hat Z_n
&=\sum_{s=1}^{n}\hat V(s)
-\frac{i}{2}\sum_{s>t}
[\hat W(s),\hat W(t)],\\
\hat V(s)
&=(\hat U_0^\dagger)^s
\hat V_{\rm eff}\hat U_0^s.
\end{aligned}
\label{eq:Zn-definition}
\end{equation}
The charge deformation at fixed $n$ is therefore
\begin{align}
\hat Q_a(n;\lambda)
&=\hat Q_a+i\lambda[\hat{\mathcal W}_n,\hat Q_a]
\nonumber\\
&\quad-\frac{\lambda^2}{2}
[\hat{\mathcal W}_n,[\hat{\mathcal W}_n,\hat Q_a]]
+i\lambda^2[\hat Z_n,\hat Q_a]
\nonumber\\
&\quad+\mathcal O(\lambda^3).
\label{eq:charge-deformation}
\end{align}
On an eigenstate $\hat Q_a\ket{q}=q\ket{q}$,
$\bra{q}[\hat A,\hat Q_a]\ket{q}=0$ for any
operator $\hat A$. Thus the leading possible change
in the expectation value is of order $\lambda^2$
and is determined by the double commutator in
Eq.~\eqref{eq:charge-deformation}.

\paragraph{Resonant part.}
\label{sec:mechanism:momentum}

Let $\hat P_\varepsilon$ project onto the eigenspace
of $\hat U_0$ with quasienergy $\varepsilon$, that is, with eigenvalue $e^{-i\varepsilon}$.
We decompose the effective generator as
\begin{equation}
\hat W_{\rm eff}=\hat W_{\rm res}+\hat W_{\rm nr},
\qquad
\hat W_{\rm res}
=\sum_\varepsilon
\hat P_\varepsilon\hat W_{\rm eff}\hat P_\varepsilon.
\label{eq:resonant-projection}
\end{equation}
Since $[\hat W_{\rm res},\hat U_0]=0$, its
contributions to Eq.~\eqref{eq:accumulated-main}
add coherently. The nonresonant matrix elements
accumulate with phases
$e^{is(\varepsilon_a-\varepsilon_b)}$, giving
\begin{equation}
\hat{\mathcal W}_n=n\hat W_{\rm res}+\hat R_n,
\label{eq:W_linear}
\end{equation}
where $\hat R_n$ remains bounded in $n$ at fixed
system size. To first order,
\begin{equation}
\hat Q(n;\lambda)-\hat Q
=
i\lambda n[\hat W_{\rm res},\hat Q]
+i\lambda[\hat R_n,\hat Q]
+\mathcal O(\lambda^2).
\label{eq:first-order-secular-charge}
\end{equation}
The secular response is therefore determined by
$[\hat W_{\rm res},\hat Q]$, whereas
$[\hat R_n,\hat Q]$ gives bounded first-order
corrections.

In the limit $\lambda\to0$ with $t=\lambda n$
fixed, taken at fixed $N$, the charge evolves under the resonant
generator,
\begin{equation}
\hat Q(n;\lambda)
\longrightarrow
e^{it\hat W_{\rm res}}\hat Q
e^{-it\hat W_{\rm res}}.
\label{eq:secular-limit}
\end{equation}
A charge has nontrivial secular dynamics on the
scale $n\sim|\lambda|^{-1}$ if
$[\hat W_{\rm res},\hat Q]\neq0$. If this
commutator vanishes, its first-order secular
dynamics is absent, although bounded corrections
and higher-order secular contributions may remain.
The bound on $\hat R_n$ contains the inverse gaps between distinct quasienergies, which close as $N$ grows. The limits $\lambda\to0$ and $N\to\infty$ therefore need not commute. Equation~\eqref{eq:secular-limit} holds on a finite ring.

\paragraph{Momentum channels.}

Since $[\hat W_{\rm eff},\hat\tau^2]=0$,
its decomposition under one-site translation
contains only the channels $\kappa=0$ and
$\kappa=N/2$:
\begin{equation}
\hat W_\kappa=
\frac{1}{N}\sum_{r=0}^{N-1}
e^{-2\pi i\kappa r/N}
\hat\tau^r\hat W_{\rm eff}\hat\tau^{-r}.
\end{equation}
In particular,
\begin{equation}
\begin{aligned}
\hat W_{\kappa=0}
&=\frac12\left(
\hat W_{\rm eff}
+\hat\tau\hat W_{\rm eff}\hat\tau^\dagger
\right),\\
\hat W_{\kappa=N/2}
&=\frac12\left(
\hat W_{\rm eff}
-\hat\tau\hat W_{\rm eff}\hat\tau^\dagger
\right).
\end{aligned}
\end{equation}
For both perturbation axes, App.~\ref{app:Weff}
establishes
\begin{equation}
\left(
\hat\tau\hat W_{\rm eff}\hat\tau^\dagger
\right)_{\rm res}
=
\hat W_{\rm res},
\end{equation}
using the involutory structure of the unperturbed
layers and the local perturbation generators.
Consequently,
\begin{equation}
(\hat W_{\kappa=N/2})_{\rm res}=0,
\qquad
\hat W_{\rm res}
=(\hat W_{\kappa=0})_{\rm res}.
\label{eq:resonant-momentum-selection}
\end{equation}
Only the translation-invariant component of the
effective generator contributes to first-order
secular dynamics.

\paragraph{Momentum sectors and islands.}
\label{sec:mechanism:generic}

Let $\mathcal H_m$ denote the momentum sector
\begin{equation}
\hat\tau^2|_{\mathcal H_m}
=e^{-4\pi i m/N}\hat I_{\mathcal H_m},
\qquad
m=0,\ldots,N/2-1.
\end{equation}
Within each sector, $\hat U_0$ and $\hat Q$
admit a common eigenbasis. In this basis,
\begin{equation}
\langle a|[\hat W_{\rm res},\hat Q]|b\rangle
=
(q_b-q_a)
\delta_{\varepsilon_a,\varepsilon_b}
\langle a|\hat W_{\rm eff}|b\rangle,
\label{eq:resonant-charge-matrix}
\end{equation}
where quasienergy equality is understood modulo
$2\pi$.

We quantify the resonant contribution to the
first-order charge deformation by
\begin{equation}
\mathcal R_{Q,m}
=
\frac{
\|[\hat W_{\rm res},\hat Q]\|_{F,m}
}{
\|[\hat W_{\rm eff},\hat Q]\|_{F,m}
},
\label{eq:first-order-ratio}
\end{equation}
where $\|\cdot\|_{F,m}$ denotes the Frobenius
norm restricted to $\mathcal H_m$. For a nonzero
denominator, $0\leq\mathcal R_{Q,m}\leq1$,
since the resonant projection is an orthogonal
projection in the Hilbert--Schmidt inner product.
A vanishing denominator implies the absence of
the entire first-order deformation in that sector.

For a current with an island index, let $\chi(\hat\jmath_d)$ be a function of the current that takes one value on each island. Then
the exact conservation of this index implies
\begin{equation}
[\hat W_{\rm eff},\chi(\hat\jmath_d)]
=
[\hat W_{\rm res},\chi(\hat\jmath_d)]
=0.
\label{eq:resonant-island}
\end{equation}
A resonant transition between different current
eigenvalues $q_a$ and $q_b$ is therefore permitted
only when
\begin{equation}
m_a=m_b,\qquad
\varepsilon_a=\varepsilon_b,\qquad
\chi(q_a)=\chi(q_b).
\end{equation}
The last condition is already implied by momentum conservation.

The island structure restricts the accessible
current eigenvalues at every order in $\lambda$,
but does not require $\hat W_{\rm res}$ to commute
with the current within an island. Conversely,
a resonant commutator can vanish even when no
island index exists. The sector-resolved results
of App.~\ref{app:sectors} exhibit both possibilities.

\paragraph{Contributions of the perturbation.}

We decompose the effective generator into its
quadratic, parity-odd and remaining parity-even
parts,
\begin{equation}
\hat W_{\rm eff}
=
\hat W_{\rm free}+\hat W_{\rm odd}+\hat W_{\rm int},
\label{eq:perturbation-decomposition}
\end{equation}
where $\hat W_{\rm free}$ is the Hilbert--Schmidt
projection onto the two-site-periodic Majorana
bilinears, and
\begin{equation}
\begin{aligned}
\hat W_{\rm odd}
&=\frac12\left(
\hat W_{\rm eff}
-\hat{\mathcal P}\hat W_{\rm eff}\hat{\mathcal P}
\right),\\
\hat W_{\rm int}
&=\hat W_{\rm eff}-\hat W_{\rm free}-\hat W_{\rm odd}.
\end{aligned}
\end{equation}
Apart from an irrelevant scalar contribution,
$\hat W_{\rm int}$ contains the nonquadratic
parity-even terms.

Within each fermion-parity sector, the currents
have the form
\begin{equation}
\hat\jmath_d=\sum_k f_d(k)\hat n_k,
\qquad
f_d(k)=-4\sin(kd).
\end{equation}
For even $d$,
\begin{equation}
f_d(k+\pi)=f_d(k),
\qquad
f_d(-k)=-f_d(k).
\end{equation}
Two-site translation permits number-conserving
bilinears only for $k'=k\pmod\pi$, and pairing
bilinears only for $k'=-k\pmod\pi$. Since
\begin{align}
[\hat\jmath_d,\hat a_k^\dagger\hat a_{k'}]
&=
[f_d(k)-f_d(k')]
\hat a_k^\dagger\hat a_{k'},\\
[\hat\jmath_d,\hat a_k^\dagger\hat a_{k'}^\dagger]
&=
[f_d(k)+f_d(k')]
\hat a_k^\dagger\hat a_{k'}^\dagger,
\end{align}
both commutators vanish for the respective
momentum constraints. Hence
\begin{equation}
[\hat\jmath_d,\hat W_{\rm free}]
=
[\hat\jmath_d,\hat W_{\rm free,res}]
=0,
\qquad d\ {\rm even}.
\label{eq:quadratic-current-protection}
\end{equation}
The quadratic part of the perturbation therefore
cannot contribute to first-order current dynamics,
although it can change the noncentral quadratic
charges.

We measure the secular change of a charge by the rate
\begin{equation}
\Gamma_Q=\frac{\|[\hat W_{\rm res},\hat Q]\|_F}{\|\hat Q\|_F},
\label{eq:resonant-part-rate}
\end{equation}
and by the rates $\Gamma_Q^{\rm free}$, $\Gamma_Q^{\rm odd}$ and $\Gamma_Q^{\rm int}$ obtained by replacing $\hat W_{\rm res}$ with the resonant part of $\hat W_{\rm free}$, $\hat W_{\rm odd}$ or $\hat W_{\rm int}$. Each rate gives the relative initial change of the charge under the corresponding secular generator. The Frobenius norms are taken
over the full Hilbert space.

Since the even currents preserve fermion parity,
their commutators with $\hat W_{\rm int,res}$
and $\hat W_{\rm odd,res}$ are respectively
parity-even and parity-odd, and are therefore
orthogonal in the Hilbert--Schmidt inner product.
Together with Eq.~\eqref{eq:quadratic-current-protection},
this gives
\begin{equation}
\begin{aligned}
\frac{\|[\hat W_{\rm res},\hat\jmath_d]\|_F^2}
{\|\hat\jmath_d\|_F^2}
={}&
\left(\Gamma_{\jmath_d}^{\rm int}\right)^2
+
\left(\Gamma_{\jmath_d}^{\rm odd}\right)^2.
\end{aligned}
\label{eq:current-resonant-components}
\end{equation}
The same decomposition holds within each momentum
sector.

Under rule mixing, the quadratic resonant part
has nonzero commutators with $\hat Q_1$ and
$\hat Q_5$, while the interacting parity-even
part contributes to $\hat Q_5$. The latter
has vanishing commutators with the currents.
We find these zeros numerically at three gates,
$\alpha=\pi/4$, $0.7$ and $1.2$, on the rings
computed (App.~\ref{app:Eparts}).
The first-order secular current dynamics in
these calculations therefore comes entirely
from the parity-odd component
(Table~\ref{tab:parts}).

The resonant free-fermion part $\hat W_{\rm free,res}$ is a bilinear that commutes with $\hat U_0$ (App.~\ref{app:Eparts}). Its exponential $e^{it\hat W_{\rm free,res}}$ is therefore a Gaussian unitary that commutes with $\hat U_0$ and maps conserved quadratic charges to conserved quadratic charges. At first order in $\lambda$ this part rotates $\hat Q_1$ and $\hat Q_5$ among the conserved quadratic charges. Under this part alone the infinite-time plateau of $\hat Q_1$ is $1-\frac12\sin^2\alpha$ on every ring computed, $3/4$ for the Hadamard gate (Sec.~\ref{sec:diagnostics:autocorr}).

\paragraph{Weak integrability breaking.}

Surace and Motrunich characterize weak
integrability-breaking perturbations through
the existence of perturbatively corrected
local charges~\cite{surace_weak_2023}.
For the Floquet circuit, the corresponding
first-order condition is
\begin{equation}
\hat U(\lambda)^\dagger
(\hat Q+\lambda\hat Q')
\hat U(\lambda)
=
\hat Q+\lambda\hat Q'
+\mathcal O(\lambda^2).
\end{equation}
Expanding in $\lambda$ gives
\begin{equation}
\hat U_0\hat Q'\hat U_0^\dagger-\hat Q'
=
i[\hat W_{\rm eff},\hat Q].
\label{eq:weak-charge-condition}
\end{equation}
Projecting onto the quasienergy eigenspaces
of $\hat U_0$ eliminates the left-hand side,
so a first-order correction requires
\begin{equation}
[\hat W_{\rm res},\hat Q]=0.
\label{eq:weak-resonant-condition}
\end{equation}
For unequal quasienergies, the matrix elements
of the correction are
\begin{equation}
\langle a|\hat Q'|b\rangle
=
\frac{
i(q_b-q_a)\langle a|\hat W_{\rm eff}|b\rangle
}{
e^{-i(\varepsilon_a-\varepsilon_b)}-1
}.
\end{equation}
Thus Eq.~\eqref{eq:weak-resonant-condition}
is sufficient for the existence of a correction
on a finite ring, but does not ensure its
locality or boundedness with increasing system
size.

When such a correction exists, its change after
$n$ steps is $\mathcal O(n\lambda^2)$, giving
the operator-norm estimate
\begin{equation}
\|\hat Q(n;\lambda)-\hat Q\|
=
\mathcal O(|\lambda|)
+\mathcal O(n\lambda^2).
\label{eq:charge-drift-bound}
\end{equation}
At fixed system size, order-one changes are
therefore excluded for $n\ll|\lambda|^{-2}$.
Whether they occur at longer times depends
on the higher-order secular terms.

Rule mixing violates
Eq.~\eqref{eq:weak-resonant-condition}
for $\hat Q_1$, $\hat Q_5$ and the currents
in the sectors documented in
App.~\ref{app:sectors}. The corresponding
first-order corrections cannot be constructed,
even without imposing locality.
The condition fails for these particular charges. A combination of conserved charges that commutes with $\hat W_{\rm res}$ satisfies Eq.~\eqref{eq:weak-resonant-condition}, so it has a first-order correction on a finite ring.

\paragraph{Connection to secular perturbation theory.}

The resonant generator is the discrete-time
average of the perturbation over the unperturbed
dynamics,
\begin{equation}
\hat W_{\rm res}
=
\lim_{n\to\infty}\frac1n
\sum_{s=1}^{n}
(\hat U_0^\dagger)^s
\hat W_{\rm eff}\hat U_0^s.
\end{equation}
Its quadratic component acts within the
degenerate single-particle quasienergy
doublets. The noncentral quadratic charges
can evolve under this averaged generator,
whereas the even currents commute with it.

A related distinction occurs in classical
secular perturbation theory for the Kepler
problem. Averaging over the fast mean anomaly,
away from mean-motion resonances, leaves its
conjugate action, proportional to the square
root of the semi-major axis, unchanged under
the averaged Hamiltonian, while the eccentricity
and inclination can evolve. In the Goldilocks
circuit, the corresponding separation between
the quadratic charges follows from the center
of the two-site-periodic quadratic charge
algebra. It does not extend to arbitrary
nonquadratic perturbations.

\subsection{N\'eel state}
\label{sec:perturbation:moments}

The rates of Sec.~\ref{sec:mechanism:selection} are averages over the whole Hilbert space. A quantum processor starts from a product state, so we now follow the charges from the N\'eel state.
The even currents respond to rule mixing differently from the
density-like charges on the N\'eel state. Their expectation values
remain zero by reflection symmetry, while their variances have no
contribution at order $\lambda^2$, unlike those of $\hat Q_1$
and $\hat Q_5$.

We take $|\Psi_{\rm N\acute eel}\rangle=|0101\cdots01\rangle$.
Every site has two equal neighbors, so the $T_6$ rule is never
satisfied and $\hat U_0|\Psi_{\rm N\acute eel}\rangle
=|\Psi_{\rm N\acute eel}\rangle$.
The gate-rotation perturbation also leaves this state unchanged
(Sec.~\ref{sec:model:perturbations}).
We therefore consider homogeneous $T_1$--$T_6$ rule mixing,
with the same perturbation strength at every site.

\paragraph{First moment (expectation value).}
The reflection $\hat{\mathcal R}$ of Sec.~\ref{sec:model:symmetries}
leaves the N\'eel state invariant and commutes with
$\hat U(\lambda)$. Since
$\hat{\mathcal R}\hat\jmath_d\hat{\mathcal R}^\dagger=-\hat\jmath_d$,
we have
\begin{equation}
\langle\psi_n|\hat\jmath_d|\psi_n\rangle=0,
\qquad
|\psi_n\rangle
=\hat U(\lambda)^n|\Psi_{\rm N\acute eel}\rangle,
\label{eq:neel-current-mean}
\end{equation}
for every $n$ and $\lambda$. Reflection makes the current
eigenvalue distribution symmetric about zero, so all odd
moments vanish. The same holds for the even-sublattice currents
$\hat\jmath_2^{({\rm e})}=\hat Q_{10}$ and
$\hat\jmath_4^{({\rm e})}=\hat Q_{15}$.

The N\'eel state minimizes $\hat Q_1$, so its expectation
value cannot fall below its initial value, $-N$. The
eigenvalue zero of $\hat Q_5$ is not extremal and imposes
no such constraint. Furthermore,
$\hat U(\lambda)^*=\hat U(-\lambda)$ and the N\'eel state
is real in the computational basis. The expectation values
of real charges are therefore even functions of $\lambda$,
those of purely imaginary charges are odd, and their
variances are even.

\paragraph{Second central moment (variance).}
Since every even current annihilates the N\'eel state,
the moment expansion of App.~\ref{app:variance-derivation}
gives
\begin{equation}
\operatorname{Var}_{\psi_n}(\hat\jmath_d)
=
\lambda^2
\left\|
\hat\jmath_d\hat{\mathcal W}_n
|\Psi_{\rm N\acute eel}\rangle
\right\|^2
+\mathcal O(\lambda^4).
\label{eq:neel-current-variance-leading}
\end{equation}
On the N\'eel state, $T_1$ acts only on the odd
sublattice, and the effective generator of
Eq.~\eqref{eq:Weff-explicit} gives
\begin{equation}
\hat W_{\rm eff}|\Psi_{\rm N\acute eel}\rangle
=
A|\Psi_{\rm N\acute eel}\rangle
+B\sum_{j\ {\rm odd}}
\hat\sigma_j^x|\Psi_{\rm N\acute eel}\rangle,
\label{eq:neel-first-order-state}
\end{equation}
where $A=\frac{\pi N}{4}(1+\cos\alpha)$ and
$B=-\frac{\pi}{2}\sin\alpha$, or $A=\frac{\pi N}{4}(1+1/\sqrt2)$ and $B=-\frac{\pi}{2\sqrt2}$ for the Hadamard gate.

Each spin flip removes two adjacent domain walls.
For even $d$, the current-induced processes starting
from flips at $j$ and $j+d$ that reach the same
configuration have opposite amplitudes and cancel
(App.~\ref{sec:tiers}). Thus
$\hat\jmath_d\hat W_{\rm eff}
|\Psi_{\rm N\acute eel}\rangle=0$.
Since $[\hat U_0,\hat\jmath_d]=0$ and the N\'eel
state is stationary under $\hat U_0$,
\begin{equation}
\hat\jmath_d\hat{\mathcal W}_n|\Psi_{\rm N\acute eel}\rangle
=
\sum_{s=1}^n(\hat U_0^\dagger)^s
\hat\jmath_d\hat W_{\rm eff}|\Psi_{\rm N\acute eel}\rangle
=0.
\label{eq:neel-current-cancellation}
\end{equation}
Consequently, at fixed $n$,
\begin{equation}
\operatorname{Var}_{\psi_n}(\hat\jmath_d)
=\mathcal O(\lambda^4),
\qquad d\ {\rm even}.
\label{eq:neel-current-fourth-order}
\end{equation}
The same spin flips change $\hat Q_1$ by four, giving
$\Delta\operatorname{Var}(\hat Q_1)
=4\,\Delta\langle\hat Q_1\rangle+\mathcal O(\lambda^4)$.

\paragraph{Secular growth.}
Although the first-order current-changing amplitude
vanishes, two applications of the perturbation separated
by unperturbed evolution can produce a nonzero amplitude.
Their resonant contributions accumulate over
$n(n-1)/2$ pairs of steps, giving
(App.~\ref{sec:tiers})
\begin{equation}
\begin{aligned}
\operatorname{Var}_{\psi_n}(\hat\jmath_d)
={}&
\frac{\lambda^4n^4}{4}
\left\|
[\hat\jmath_d,\hat W_{\rm res}]
\hat W_{\rm res}|\Psi_{\rm N\acute eel}\rangle
\right\|^2\\
&+\mathcal O(\lambda^4n^3)
+\mathcal O(\lambda^6).
\end{aligned}
\label{eq:neel-resonant-growth}
\end{equation}
Here the expansion in $\lambda$ is taken at fixed $n$,
and the secular growth is considered for
$1\ll n\ll1/\lambda$.
In the secular variable $t=\lambda n$ the leading term is $(t^4/4)\|[\hat\jmath_d,\hat W_{\rm res}]\hat W_{\rm res}|\Psi_{\rm N\acute eel}\rangle\|^2$. This term is the onset of the secular evolution of Eq.~\eqref{eq:secular-limit} on the time scale $n\sim|\lambda|^{-1}$. Equation~\eqref{eq:neel-current-fourth-order} holds at fixed $n$.

The N\'eel state lies in the quasienergy-zero eigenspace
of the $m=0$ momentum sector. Numerical diagonalization
at $\alpha=\pi/4$, $0.7$ and $1.2$ shows that every even current vanishes on this eigenspace
at $N=10$, as do $\hat\jmath_4$ and $\hat\jmath_8$
at $N=12$. For these currents, the $n^4$ coefficient
in Eq.~\eqref{eq:neel-resonant-growth} vanishes and the
fourth-order variance grows at most as $\lambda^4n^2$.
In contrast, $\hat\jmath_2$ and $\hat\jmath_6$ at $N=12$
exhibit $\lambda^4n^4$ growth
(Sec.~\ref{sec:diagnostics:variance}).

\paragraph{Dependence on the perturbation.}
For site-dependent rule mixing, the uniform spin-flip
amplitude $B$ in Eq.~\eqref{eq:neel-first-order-state}
is replaced by $w_j$. The pairwise cancellation then
requires $w_j=w_{j+d}$ (App.~\ref{sec:tiers}).
Nonuniform mixing can therefore restore a variance
of order $\lambda^2$.

The cancellation also holds for two-site-periodic
perturbations supported on two consecutive sites, but
not generally for those supported on three. For the
random three-site perturbations of App.~\ref{app:sectors},
the first-order secular contribution is
\begin{equation}
\lambda^2n^2
\left\|
\hat\jmath_d\hat W_{\rm res}
|\Psi_{\rm N\acute eel}\rangle
\right\|^2.
\label{eq:neel-generic}
\end{equation}
At $N=12$ this coefficient is nonzero for
$\hat\jmath_2$ and $\hat\jmath_6$, but vanishes for
$\hat\jmath_4$ and $\hat\jmath_8$ because both currents
vanish throughout the degenerate quasienergy block
containing the N\'eel state. This restriction is
independent of the particular $\hat\tau^2$-preserving
perturbation and does not follow from the island
criterion alone.

\section{Charge dynamics}
\label{sec:diagnostics}

We compare the predictions of Sec.~\ref{sec:mechanism} with exact numerics on rings of up to $24$ sites. We use $N=12$ for most momentum-resolved calculations, since its six momentum sectors contain about $700$ states each and can be diagonalized in full.

\subsection{Islands across rings and perturbations}
\label{sec:diagnostics:islands}

The islands appear as disconnected blocks of the
charge transition matrix $\mathcal T_{q'q}$ defined in
Eq.~\eqref{eq:transition-matrix}. The matrix characterizes
transitions between charge eigenspaces under $\hat U(\lambda)$,
independently of the choice of an initial state. We compute
it for $\hat Q_1$ and the even currents on rings up to
$N=18$, for $10^{-5}\leq\lambda\leq10^{-2}$
(Fig.~\ref{fig:transition-matrix}). At $N=12$, the transition matrices of $\hat Q_1$ and $\hat\jmath_2$ each form a single connected component,
whereas that of $\hat\jmath_4$ separates into two islands,
$\Phi_4=0$ and $\Phi_4=\pm1$, as predicted by the island
rule. Within the islands of $\hat\jmath_4$, the
off-diagonal elements scale as $\lambda^2$, except for
the transitions between $+8\sqrt{3}$ and $-4\sqrt{3}$,
and between $-8\sqrt{3}$ and $+4\sqrt{3}$, which scale
as $\lambda^4$. These pairs are nevertheless connected
by transitions of order $\lambda^2$ through intermediate
current eigenvalues. Between distinct islands,
$\mathcal T_{q'q}=0$ exactly. For $\hat\jmath_4$ and $\hat\jmath_8$ at $N=12$, we
also compute the transition matrices at many values
of $\lambda$ between $10^{-3}$ and $1$. The elements
connecting distinct islands remain zero to numerical
precision throughout this range, in agreement with
the exact island rule.

The island rule predicts the block structure of the
transition matrices in Fig.~\ref{fig:transition-matrix}.
We can also determine the symmetry-imposed separation
of charge eigenspaces without constructing these matrices.
For each charge eigenvalue $q$, let
\begin{equation}
\mathcal M(q)=
\{m:\operatorname{Tr}(\hat P_m\hat\Pi_q)>0\},
\label{eq:momentum-support}
\end{equation}
where $\hat P_m$ projects onto the momentum sector
$\mathcal H_m$. Since $[\hat U(\lambda),\hat P_m]=0$,
\begin{equation}
\mathcal M(q')\cap\mathcal M(q)=\varnothing
\quad\Longrightarrow\quad
\mathcal T_{q'q}(\lambda)=0.
\end{equation}
The connected components of the graph defined by
$\mathcal M(q')\cap\mathcal M(q)\neq\varnothing$
give a lower bound on the number of islands.
For the quadratic charges, $\mathcal M(q)$ follows
from the free-fermion spectrum, allowing us to extend
the calculation to $N=24$ (App.~\ref{app:tower-islands}).
The resulting island counts agree with those obtained
from the transition matrices wherever both have been
computed.

Among the eight charge towers, only the even-current
tower forms islands according to the divisibility rule.
The tower of $\hat Q_4$ also forms islands through
algebraic relations among its single-mode weights
(App.~\ref{app:tower-islands}).
No islands are found for the remaining towers on
the rings examined.

The island structure also depends on whether the perturbation
preserves fermion parity. Rule mixing and shifts of the gate
angle $\gamma$ break fermion parity, whereas changes in the
gate phase $\varphi$ satisfy
\begin{equation}
[\hat U(\varphi),\hat{\mathcal P}]=0.
\end{equation}
In the latter case, transitions between the two fermionic
momentum grids are forbidden and the identification
$\Phi_d\leftrightarrow-\Phi_d$ no longer occurs.
For $N'=p^b$, with $p$ an odd prime, the number of
symmetry-imposed blocks is therefore $p$, irrespective
of the parity of $d'$.

Fermion-parity conservation can also produce islands
when $N'$ is not an odd prime power. For $N$ divisible
by four, the current $\hat\jmath_{N/2}$ vanishes in the
odd-parity sector, while in the even-parity sector
\begin{equation}
\exp\left(i\frac{\pi}{8}\hat\jmath_{N/2}\right)
=\hat\tau^{N/2}.
\end{equation}
Since $\hat\tau^{N/2}$ is a power of $\hat\tau^2$,
the even-parity current eigenvalues separate into two
disconnected sets. The odd-parity sector contributes
only to the set containing $q=0$.

The transition matrices for both gate perturbations
confirm these predictions
(Table~\ref{tab:gate-islands}).
Both perturbations conserve $\hat Q_1$ exactly,
since the $T_6$ update preserves the number of
domain walls.

\subsection{Lifetimes of the charges}
\label{sec:diagnostics:variance}

We examine the dynamics of the charges through their moments
on the N\'eel state and their autocorrelations at infinite
temperature. Reflection symmetry fixes the expectation values
of the currents on the N\'eel state to zero
(Sec.~\ref{sec:perturbation:moments}), so the variance is
their lowest moment that can change. We define
\begin{align}
\Delta\langle\hat Q_a\rangle(n)
&\equiv
\langle\psi_n|\hat Q_a|\psi_n\rangle
-\langle\psi_0|\hat Q_a|\psi_0\rangle,
\label{eq:dQ-def}\\
\Delta\mathrm{Var}(\hat Q_a)(n)
&\equiv
\mathrm{Var}(\hat Q_a)(n)
-\mathrm{Var}(\hat Q_a)(0),
\label{eq:dVar-def}
\end{align}
where $\mathrm{Var}(\hat Q_a)(n)
=\langle\hat Q_a^2\rangle_n-\langle\hat Q_a\rangle_n^2$.
We evolve the N\'eel state for $300$ Floquet steps on
every even ring from $N=10$ to $22$, and extend the
evolution to $8000$ steps at $\lambda=10^{-5}$ to
examine the secular growth within the perturbative
regime.

\begin{figure}[t]
\centering
\includegraphics[width=\columnwidth]{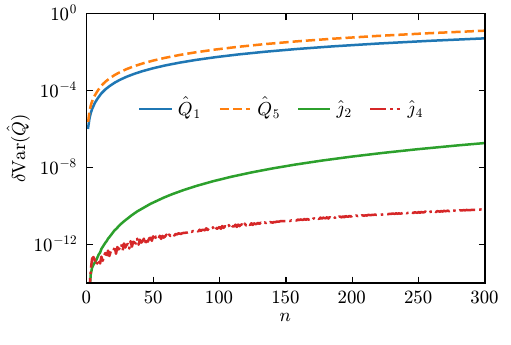}
\caption{Change in variance of the charges $\hat Q_1$,
$\hat Q_5$, $\hat\jmath_2$ and $\hat\jmath_4$ on the
N\'eel state as a function of the number of Floquet
steps $n$, under rule mixing at $N=12$ and
$\lambda=10^{-4}$. The current variances remain several
orders of magnitude below those of the density-like
charges over the time interval shown.}
\label{fig:variance-neel}
\end{figure}

The perturbative orders derived in
Sec.~\ref{sec:perturbation:moments} give
\begin{equation}
\Delta\mathrm{Var}(\hat Q_a)\sim
\begin{cases}
\lambda^2, & \hat Q_a\in\{\hat Q_1,\hat Q_5\},\\
\lambda^4, & \hat Q_a=\hat\jmath_d,\quad d\ {\rm even},
\end{cases}
\end{equation}
at fixed $n$. Both scalings are reproduced numerically
over $10^{-6}\leq\lambda\leq10^{-4}$.
At $\lambda=10^{-4}$ and $n=300$, the variances of
$\hat\jmath_2$ and $\hat\jmath_4$ are at least five
orders of magnitude smaller than those of the density-like
charges on every ring examined
(Fig.~\ref{fig:variance-neel}, Table~\ref{tab:neel-var}).

Although both currents exhibit fourth-order scaling in
$\lambda$, their variances can differ by three orders
of magnitude at the same $n$ and $\lambda$.
The two variances are comparable on rings with $N\equiv2\pmod4$ and differ by two to three orders of magnitude on rings with $N\equiv0\pmod4$ (Table~\ref{tab:neel-var}). To understand this difference, we examine
the secular growth of the fourth-order contribution.

\begin{table}[t]
\centering
\caption{Change in the variance of the density-like charge
$\hat Q_1$ and the currents $\hat\jmath_2$ and $\hat\jmath_4$
on the N\'eel state, with site $0$ in $|0\rangle$, after $n=300$ Floquet steps under rule mixing at $\lambda=10^{-4}$.}
\label{tab:neel-var}
{\renewcommand{\arraystretch}{1.15}\begin{tabular}{c@{\hspace{10pt}}c@{\hspace{10pt}}c@{\hspace{10pt}}c}
\hline\hline
$N$ & $\Delta\mathrm{Var}(\hat Q_1)$ & $\Delta\mathrm{Var}(\hat\jmath_2)$ & $\Delta\mathrm{Var}(\hat\jmath_4)$ \\
\hline
$10$ & $4.6\times10^{-2}$ & $1.1\times10^{-10}$ & $5.6\times10^{-11}$ \\
$12$ & $5.3\times10^{-2}$ & $1.9\times10^{-7}$ & $6.8\times10^{-11}$ \\
$14$ & $6.0\times10^{-2}$ & $2.9\times10^{-10}$ & $1.5\times10^{-10}$ \\
$16$ & $6.8\times10^{-2}$ & $1.4\times10^{-7}$ & $2.2\times10^{-10}$ \\
$18$ & $7.5\times10^{-2}$ & $9.1\times10^{-10}$ & $4.1\times10^{-10}$ \\
$20$ & $8.2\times10^{-2}$ & $1.1\times10^{-7}$ & $5.1\times10^{-10}$ \\
$22$ & $9.0\times10^{-2}$ & $1.4\times10^{-9}$ & $5.6\times10^{-10}$ \\
\hline\hline
\end{tabular}}
\end{table}

The different growth laws of the current variances follow
from the second-order amplitude derived in
Sec.~\ref{sec:perturbation:moments}. Defining
\begin{equation}
\mathcal A_d =
[\hat\jmath_d,\hat W_{\rm res}]
\hat W_{\rm res}|\Psi_{\rm N\acute eel}\rangle,
\end{equation}
Eq.~\eqref{eq:neel-resonant-growth} gives
\begin{equation}
\lim_{\lambda\to0}
\frac{\operatorname{Var}_{\psi_n}(\hat\jmath_d)}
{\lambda^4}
=
\begin{cases}
\displaystyle
\frac{n^4}{4}\|\mathcal A_d\|^2+\mathcal O(n^3),
& \mathcal A_d\neq0,\\
\mathcal O(n^2), & \mathcal A_d=0.
\end{cases}
\label{eq:current-variance-time-scaling}
\end{equation}
A vanishing first-order ratio in the zero-momentum sector
implies $\mathcal A_d=0$, although the converse need not
hold. Both growth laws are observed in the numerical
simulation up to $n=8000$ at $\lambda=10^{-5}$, with the
$n^4$ contribution becoming dominant at later steps
when its coefficient is small.

The same alternation appears in the secular evolution itself (Table~\ref{tab:secular}). Starting from the N\'eel state, we evolve with $e^{-it\hat W_{\rm res}}$ in its degenerate block of $\hat U_0$, with $t=\lambda n$. The amplitude $\|\mathcal A_2\|$ vanishes on the rings with $N\equiv2\pmod4$, where the saturated variance of $\hat\jmath_2$ is zero or small. Where $\mathcal A_d=0$ the variance can still grow at higher order in $t$. At $N=14$ the variances of $\hat\jmath_2$, $\hat\jmath_4$ and $\hat\jmath_6$ grow as $t^6$, and at $N=16$ that of $\hat\jmath_4$ does. Two of us computed these values with independently written codes. We have not identified the mechanism of the alternation with $N$ modulo $4$.

\begin{table}[t]
\caption{\label{tab:secular}Secular quantities under rule mixing on rings of $N$ sites. The amplitude $\|\mathcal A_2\|$ and the infinite-time average of $\mathrm{Var}(\hat\jmath_2)$ are for the N\'eel state evolved with $e^{-it\hat W_{\rm res}}$ inside its degenerate block of $\hat U_0$. The plateau $\mathcal L(0^+)$ of $\hat Q_1$ is taken over the full Hilbert space (Sec.~\ref{sec:diagnostics:autocorr}). Entries shown as $0$ are below $10^{-11}$.}
\begin{ruledtabular}
\begin{tabular}{cccc}
$N$ & $\|\mathcal A_2\|$ & $\overline{\mathrm{Var}}(\hat\jmath_2)$ & $\mathcal L(0^+)$ of $\hat Q_1$\\
\hline
8 & 1.16 & 0.086 & 0.694\\
10 & 0 & 0 & 0.702\\
12 & 0.96 & 0.092 & 0.708\\
14 & 0 & 0.0021 & 0.714\\
16 & 0.83 & 0.043 & 0.719\\
\end{tabular}
\end{ruledtabular}
\end{table}

The growth of the variance and the existence of islands
are governed by different conditions. For a current
with an exact island index, and $\chi$ as in Sec.~\ref{sec:mechanism:selection}, the
initial eigenvalue $\hat\jmath_d|\Psi_{\rm N\acute eel}\rangle=0$
restricts the variance to
\begin{equation}
\operatorname{Var}_{\psi_n}(\hat\jmath_d)
=
\sum_{q:\,\chi(q)=\chi(0)}
q^2\langle\psi_n|\hat\Pi_q|\psi_n\rangle,
\label{eq:island-restricted-variance}
\end{equation}
for every $n$ and $\lambda$. The island rule restricts
the support of the current distribution, whereas
Eq.~\eqref{eq:current-variance-time-scaling} describes
the growth of its second moment. A current can therefore
develop large fluctuations within its initial island
without violating the exact conservation of its island
index.

The infinite-temperature autocorrelator quantifies the
deformation of a charge without selecting a particular
initial state. Within a momentum sector $\mathcal H_m$
of $\hat\tau^2$, we define
\begin{equation}
\begin{split}
C_a(n;\lambda)
={}&\frac{1}{\dim\mathcal H_m}
\operatorname{Tr}_{\mathcal H_m}
\left[
\hat Q_a\hat U(\lambda)^{-n}
\hat Q_a\hat U(\lambda)^n
\right]\\
&-\langle\hat Q_a\rangle_\infty^2,
\end{split}
\label{eq:autocorr-def}
\end{equation}
where $\langle\cdot\rangle_\infty$ denotes the average
over $\mathcal H_m$. At $n=0$, the autocorrelator is
the variance of $\hat Q_a$ at infinite temperature.
By unitarity,
\begin{equation}
1-\frac{C_a(n;\lambda)}{C_a(0)}
=
\frac{
\|\hat Q_a(n;\lambda)-\hat Q_a\|_{F,m}^2
}{
2\|\delta\hat Q_a\|_{F,m}^2
},
\label{eq:autocorr-deformation}
\end{equation}
where
$\delta\hat Q_a=\hat Q_a-\langle\hat Q_a\rangle_\infty\hat I$.
Thus $C_a(n;\lambda)=C_a(0)$ for a conserved charge.

Using the first-order deformation of
Eq.~\eqref{eq:charge-deformation}, we obtain
\begin{equation}
1-\frac{C_a(n;\lambda)}{C_a(0)}
=
\frac{\lambda^2}{2}
\frac{\|[\hat{\mathcal W}_n,\hat Q_a]\|_{F,m}^2}
{\|\delta\hat Q_a\|_{F,m}^2}
+\mathcal O(\lambda^3)
\end{equation}
at fixed $n$. Since $\hat{\mathcal W}_n=n\hat W_{\rm res}+\hat R_n$
and the resonant and nonresonant commutators are
Hilbert--Schmidt orthogonal, the coefficient of
$\lambda^2$ is
\begin{equation}
\frac{n^2}{2}\Gamma_{a,m}^2
+
\frac{\|[\hat R_n,\hat Q_a]\|_{F,m}^2}
{2\|\delta\hat Q_a\|_{F,m}^2},
\label{eq:autocorr-secular}
\end{equation}
where $\Gamma_{a,m}$ is the rate $\Gamma_Q$ of Eq.~\eqref{eq:resonant-part-rate} for $\hat Q_a$, with both norms taken in $\mathcal H_m$ and the charge centered there.
The second term of Eq.~\eqref{eq:autocorr-secular}
remains bounded in $n$ at fixed system size.
For $\Gamma_{a,m}\neq0$, the leading secular
contribution depends on $\lambda n$, whereas for
$\Gamma_{a,m}=0$, an appreciable decay requires
higher-order contributions.

We evaluate the autocorrelator from the spectral
decomposition of the perturbed Floquet operator.
Writing $\hat U(\lambda)|\mu\rangle
=e^{-i\theta_\mu}|\mu\rangle$ within $\mathcal H_m$,
\begin{equation}
C_a(n;\lambda)=
\frac{1}{\dim\mathcal H_m}
\sum_{\mu,\nu}
|\langle\mu|\delta\hat Q_a|\nu\rangle|^2
\cos[n(\theta_\mu-\theta_\nu)].
\label{eq:autocorr-spectral}
\end{equation}
This expression allows us to evaluate the autocorrelator
at arbitrary $n$ without evolving the circuit step by step.

To compare the decay times of the charges, we define
\begin{equation}
n_a^*(\lambda)=
\min\left\{
n:\frac{C_a(n;\lambda)}{C_a(0)}<0.9
\right\}.
\label{eq:onset-definition}
\end{equation}
For a power-law dependence $n_a^*\propto\lambda^{-\alpha_a}$,
the exponent is estimated from
\begin{equation}
\alpha_a=
-\frac{\Delta\ln n_a^*}{\Delta\ln\lambda}.
\label{eq:onset-exponent}
\end{equation}

The onset times in Table~\ref{tab:onset} distinguish
first-order from second-order secular dynamics.
In the zero-momentum sector, the density-like charges
and $\hat\jmath_6$ exhibit $n^*\propto\lambda^{-1}$
at small $\lambda$. For $\hat\jmath_4$, whose resonant
commutator vanishes in this sector, we instead find
$n^*\propto\lambda^{-2}$. This onset holds in the sectors where the first-order ratio of $\hat\jmath_4$ vanishes, such as $m=0$ at $N=10$ and 12 (Table~\ref{tab:ratios}). Over the full Hilbert space $\hat\jmath_4$ changes at first order, with rate $0.23$ at $N=12$ (Table~\ref{tab:parts}). The current $\hat\jmath_2$
exhibits a crossover between the two scalings,
approaching $\lambda^{-1}$ as $\lambda$ decreases.
These results are consistent with the perturbative
selection rules of Sec.~\ref{sec:mechanism:selection}.
For $\hat Q_1$ the threshold of Eq.~\eqref{eq:onset-definition} is first crossed during the rotation among quadratic charges of Sec.~\ref{sec:mechanism:selection}, so $n^*$ measures the rotation time, not a decay time.

The autocorrelators also depend strongly on the
momentum sector. In the sector $m=1$, the first-order
secular contribution to the current autocorrelators
vanishes numerically, and none of the computed
autocorrelators for the currents falls below $0.9$
for $n\leq10^{12}$ and $\lambda\leq3\times10^{-3}$.
The absence of an onset within this interval motivates
the examination of their infinite-time averages in
Sec.~\ref{sec:diagnostics:autocorr}.

\begin{table}[t]
\centering
\caption{Onset steps $n^*(\lambda)$ defined by
Eq.~\eqref{eq:onset-definition} and the effective
exponents $\alpha_{12}$ and $\alpha_{23}$ calculated
from Eq.~\eqref{eq:onset-exponent} between successive
perturbation strengths. Rule mixing, $N=12$, in the zero-momentum sector.}
\label{tab:onset}
\begin{tabular}{lrrrrr}
\hline\hline
& \multicolumn{3}{c}{$n^*(\lambda)$}
& \multicolumn{2}{c}{Exponent}\\
Charge & $10^{-2}$ & $10^{-3}$ & $10^{-4}$
& $\alpha_{12}$ & $\alpha_{23}$\\
\hline
$\hat Q_1$
& $30$ & $299$ & $2\,991$ & $1.00$ & $1.00$\\
$\hat\jmath_2$
& $374$ & $17\,550$ & $184\,268$ & $1.67$ & $1.02$\\
$\hat\jmath_4$
& $255$ & $37\,623$ & $3\,765\,134$ & $2.17$ & $2.00$\\
$\hat\jmath_6$
& $111$ & $1\,309$ & $13\,133$ & $1.07$ & $1.00$\\
\hline\hline
\end{tabular}
\end{table}

\begin{figure}[t]
\centering
\includegraphics[width=\columnwidth]{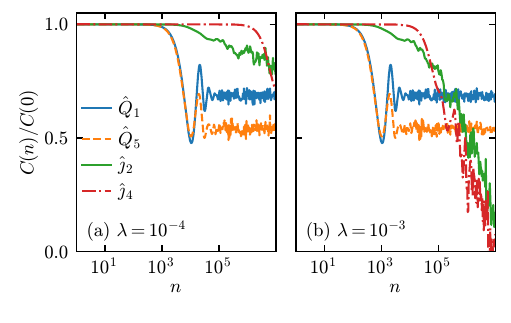}
\caption{Normalized infinite-temperature autocorrelators
$C_a(n;\lambda)/C_a(0)$ under rule mixing in the
zero-momentum sector at $N=12$, for
(a) $\lambda=10^{-4}$ and
(b) $\lambda=10^{-3}$.
The autocorrelators of the density-like charges decay
before those of the currents.
The island index is constant throughout this momentum
sector.}
\label{fig:autocorrelator}
\end{figure}

\subsection{Long-time memory}
\label{sec:diagnostics:autocorr}

The infinite-time average of a charge under the perturbed
dynamics is its projection onto the quasienergy eigenspaces
of $\hat U(\lambda)$. For the centered charge $\delta\hat Q_a$ of Eq.~\eqref{eq:autocorr-deformation},
we have
\begin{equation}
\begin{aligned}
\overline{\delta\hat Q_a}
&=\lim_{T\to\infty}\frac{1}{T}
\sum_{n=0}^{T-1}
\hat U(\lambda)^{-n}\delta\hat Q_a\hat U(\lambda)^n\\
&=\sum_\theta
\hat P_\theta(\lambda)\delta\hat Q_a\hat P_\theta(\lambda),
\end{aligned}
\label{eq:time-averaged-charge}
\end{equation}
where $\hat P_\theta(\lambda)$ projects onto the eigenspace
of $\hat U(\lambda)$ with eigenvalue $e^{-i\theta}$.
The normalized infinite-time autocorrelation is therefore
\begin{equation}
\mathcal L_{a,m}(\lambda)
\equiv
\frac{\overline C_a(\lambda)}{C_a(0)}
=
\frac{\|\overline{\delta\hat Q_a}\|_{F,m}^2}
{\|\delta\hat Q_a\|_{F,m}^2},
\label{eq:autocorr-plateau}
\end{equation}
which measures the fraction of the squared Hilbert--Schmidt
norm of the centered charge that is conserved by
$\hat U(\lambda)$.

\paragraph{Reflection symmetry.}
Since
$\hat{\mathcal R}\hat\tau^2\hat{\mathcal R}^\dagger=\hat\tau^{-2}$,
reflection maps $\mathcal H_m$ onto $\mathcal H_{-m}$.
In sectors invariant under reflection,
$2m=0\pmod{N/2}$, we resolve each quasienergy
eigenspace into its reflection eigenspaces,
$\hat P_\theta=\hat P_{\theta,+}+\hat P_{\theta,-}$.
The currents are odd under reflection, so
\begin{equation}
\hat P_{\theta,\pm}\hat\jmath_d\hat P_{\theta,\pm}=0.
\end{equation}
Their infinite-time averages are consequently
\begin{equation}
\begin{aligned}
\overline{\hat\jmath_d}
=\sum_\theta\big(
&\hat P_{\theta,+}\hat\jmath_d\hat P_{\theta,-}\\
+&\hat P_{\theta,-}\hat\jmath_d\hat P_{\theta,+}
\big).
\end{aligned}
\label{eq:reflection-current-average}
\end{equation}
Only matrix elements between degenerate states of
opposite reflection parity contribute to the current
plateaus. In sectors exchanged by reflection,
$C_{d,m}(n;\lambda)=C_{d,-m}(n;\lambda)$, but the
individual infinite-time averages need not vanish.

The sector-resolved plateaus in Table~\ref{tab:plateaus}
exhibit this distinction. At weak perturbation strengths,
the current plateaus are close to zero in the zero-momentum
sector and remain substantially larger in the other sectors.
The reflection-invariant sector $m=N/4$, when present,
can retain a nonzero plateau through its quasienergy
degeneracies. In contrast, the plateaus of the reflection-even
density-like charges depend only weakly on the momentum
sector in the calculations considered here.

\paragraph{Dependence on perturbation strength.}
At fixed $N$, degenerate perturbation theory determines
how the quasienergy eigenspaces of $\hat U_0$ split as
$\lambda\to0$. The resulting infinite-time autocorrelation
need not approach unity:
\begin{equation}
\mathcal L_{a,m}(0)=1,
\qquad
\mathcal L_{a,m}(0^+)
\equiv
\lim_{\lambda\to0^+}\mathcal L_{a,m}(\lambda)
\leq1.
\label{eq:plateau-weak-limit}
\end{equation}
The difference arises from the resolution of the
unperturbed degeneracies at nonzero $\lambda$.
Over the full Hilbert space, $\mathcal L(0^+)$ of $\hat Q_1$ rises from $0.694$ at $N=8$ to $0.719$ at $N=16$ (Table~\ref{tab:secular}). Under the free-fermion part of $\hat W_{\rm res}$ alone it equals $1-\frac12\sin^2\alpha$, which is $3/4$ for the Hadamard gate. We computed it on the rings from $N=8$ to 16 at the Hadamard gate and on the rings $N=8$ and 10 at $\alpha=0.3$, $0.7$ and $1.2$. The rest of the resonant generator lowers the plateau, by an amount that shrinks with $N$.

To examine the departure from the weak-perturbation
plateau, we compute $\mathcal L_{a,m}(\lambda)$ for
$\hat Q_1$ and $\hat\jmath_4$ in the $m=1$ sector,
over $0.01\leq\lambda\leq0.6$ and even rings from
$N=8$ to $14$. We characterize the crossover by
the perturbation strength $\lambda_p$ satisfying
\begin{equation}
\mathcal L_{a,m}(\lambda_p)
=
p\,\mathcal L_{a,m}(0^+).
\label{eq:plateau-crossover}
\end{equation}
In particular, $\lambda_{1/2}$ locates the crossover,
while
\begin{equation}
\Delta_{\log\lambda}
=
\log_{10}\left(
\frac{\lambda_{1/4}}{\lambda_{3/4}}
\right)
\label{eq:crossover-width}
\end{equation}
measures its width.

For $\hat\jmath_4$, the crossover shifts toward smaller
$\lambda$ with increasing $N$, while
$\Delta_{\log\lambda}$ remains between approximately
$0.5$ and $0.67$ over the rings examined.
The decrease in $\lambda_{1/2}$ is consistent with
the decreasing quasienergy spacings of larger rings,
but the crossover does not sharpen appreciably over
the accessible sizes.

The $\lambda^{-2}$ onset times of Sec.~\ref{sec:diagnostics:variance} are consistent with second-order secular dynamics on finite rings. On the rings we reach, the parity-odd rates fall by a quarter to a third for every two added sites. The interacting even rate of $\hat Q_5$ falls as $N^{-1/2}$ (App.~\ref{app:Eparts}), and the quasienergy spacings shrink as well. We therefore conjecture that when $N\to\infty$ is taken before $\lambda\to0$, the currents change on times of order $\lambda^{-2}$ set by the near-resonant continuum. The rotation among quadratic charges of Sec.~\ref{sec:mechanism:selection} would then remain the only first-order effect. Our ring sizes do not test this limit.


\section{Tests on quantum hardware}
\label{sec:hardware}

The island rule holds exactly on every ring, so a quantum processor can be checked against it on rings far beyond the reach of classical simulation (Sec.~\ref{sec:hardware:postselection}). The rates and onset times of Secs.~\ref{sec:mechanism:selection} and~\ref{sec:diagnostics:variance} come from numerics on rings of at most $22$ sites, so on longer rings a device would measure them for the first time.

\subsection{Classical reach and circuit cost}
\label{sec:hardware:cost}

A classical computer can diagonalize a full symmetry sector, which the plateaus and resonant blocks need, up to about $N=22$. It can evolve a state vector up to about $N=44$ to $48$. Because every gate of Eq.~(\ref{eq:Vfree}) is a symmetric matrix, symmetrizing the Floquet operator between its layers makes this a real symmetric eigenproblem of dimension about $2^{N+1}/N$. In double precision, which the level spacings at these sizes require, the matrix alone occupies $88$~GB at $N=20$ and $16$~TB at $N=24$. Evolving a state vector in single precision, restricted to the sector of $\hat\tau^2$ and reflection that contains the initial state, takes $15$~GB at $N=36$ and $47$~TB at $N=48$, and matrix-product methods reach larger rings only at early times. If the crossover of Sec.~\ref{sec:diagnostics:autocorr} keeps shifting with $N$ as it does up to $N=14$, which we have not tested on larger rings, strengths between $0.03$ and $0.3$ would lie in the golden-rule regime on rings of forty or more sites, where the charges change within tens to hundreds of steps and perturbation theory about the free-fermion circuit no longer applies. A quantum computer could then test whether the densities still change at first order and the currents at second order, and where the crossover lies as $N$ grows. It can answer both from the decay of $\hat Q_1$, $\hat Q_5$, $\hat\jmath_2$ and $\hat\jmath_4$ on rings from $N\approx40$, where a classical computer can still check the result, to rings beyond $N=48$, beyond exact state-vector simulation. Thirty steps, the short end of that range, take $1500$ three-qubit gates at $N=50$, just beyond classical reach. A run then accumulates about one error at an error rate of $10^{-3}$ per three-qubit gate, so these experiments need error rates at or below that level.

\subsection{Present-day devices}
\label{sec:hardware:present}

A present-day quantum processor can see that the densities change faster than the currents. Each term of a charge is a Pauli string, so an experimenter obtains the infinite-temperature autocorrelator of Sec.~\ref{sec:diagnostics:autocorr} from product states prepared in the eigenbasis of each string, evolved for $n$ steps and measured after single-qubit rotations. Averaged over the whole Hilbert space of twelve qubits at $\lambda=0.1$, strong enough for every charge to change within the ten steps a present-day device can run, $\hat Q_1$ and $\hat Q_5$ keep $39\%$ and $46\%$ of their initial autocorrelation at $n=10$, and $\hat\jmath_4$ and $\hat\jmath_2$ keep $63\%$ and $77\%$. With twelve gates per step and one percent error per three-qubit gate, a run accumulates about one error, and global depolarizing noise multiplies all four values by the same factor of about $0.3$ and leaves their ratios unchanged. At this strength all four onsets lie between two and four steps, so the device sees how much each charge has changed, not the first-order structure of Sec.~\ref{sec:mechanism:selection}. On chains of up to $23$ qubits, Jones et al.\ extended the coherent dynamics of a Goldilocks circuit from about ten to about fifteen cycles by postselection on the domain-wall count~\cite{jones_small-world_2022}, but rule mixing changes $\hat Q_1$ itself, so this postselection does not apply here. Along gate rotation $\hat Q_1$ stays exact and postselection applies. It detects only errors that change the number of domain walls, and it works only for observables read from the same computational-basis measurement as $\hat Q_1$, which excludes the terms of $\hat Q_5$ and of the currents. The symmetry check of Sec.~\ref{sec:hardware:postselection} survives both perturbations, because both preserve translation by two sites. It needs an initial state with a definite island index, such as the N\'eel state, and a generic product state has none.

To separate a charge that changes fast from one that changes slowly, a device needs about ten times lower error. Averaged over the whole Hilbert space of twelve qubits at $\lambda=0.02$, where both onsets fall within a hundred steps, the onsets of $\hat Q_1$ and $\hat\jmath_4$ lie at $15$ and $69$ steps, and at $n=50$, between the two, the charges keep $50\%$ and $92\%$ of their autocorrelation. Fifty steps take $600$ three-qubit gates, so global depolarizing noise multiplies these values by $2.4\times10^{-3}$ at one percent error per gate and by $0.55$ at $10^{-3}$. Over the full Hilbert space the first-order rates of $\hat Q_1$ and $\hat\jmath_4$ are $1.46$ and $0.23$ at $N=12$ (Table~\ref{tab:parts}). A device with an error of $10^{-3}$ per three-qubit gate can therefore resolve this difference. In the zero-momentum sector at $N=12$, where the first-order ratio of $\hat\jmath_4$ vanishes, the two onsets move apart as $\lambda^{-1}$ and $\lambda^{-2}$ at smaller $\lambda$ (Table~\ref{tab:onset}). The required circuit depth grows with the later onset.

\subsection{Postselection on the island index}
\label{sec:hardware:postselection}

On a ring that satisfies the island rule, a state prepared inside one island stays there at every $\lambda$ and every $n$, however large the ring. The current values and the dimension of each island follow in closed form from Eqs.~(\ref{eq:island-rule})--(\ref{eq:checksum}) and Eq.~(\ref{eq:island-dims}). The prediction follows from two-site translation symmetry alone. On a device, weight found outside the island signals noise and gate or control errors that break two-site translation. Errors that preserve it, such as a uniform miscalibration of the gate angle, stay inside the island and go unseen. The rule is therefore an analytic benchmark for symmetry-breaking errors at sizes no classical simulation reaches.

The island rule gives an exact acceptance rule for a current measurement, although the current itself is not conserved. Write
$\hat\jmath_d=\sum_q q\hat\Pi_q$, and let $\mathcal I$ be an island of
eigenvalues with projector
\begin{equation}
  \hat P_{\mathcal I}=\sum_{q\in\mathcal I}\hat\Pi_q
    =f_{\mathcal I}(\hat\tau^2).
  \label{eq:hardware-island-projector}
\end{equation}
If the initial density operator has support only in this island,
$\hat P_{\mathcal I}\rho_0\hat P_{\mathcal I}=\rho_0$, the ideal circuit
satisfies
\begin{equation}
  \sum_{q\notin\mathcal I}
  \operatorname{Tr}\!\left[
  \hat\Pi_q\hat U(\lambda)^n\rho_0\hat U(\lambda)^{-n}
  \right]=0
  \label{eq:hardware-forbidden-current}
\end{equation}
for every $n$ and $\lambda$. Thus a measured current eigenvalue outside
$\mathcal I$ is inconsistent with ideal translation-preserving evolution.
For a noisy final state $\rho_n$, the experimentally accessible leakage
probability is
\begin{equation}
  L_{\mathcal I}(n)=
  1-\operatorname{Tr}(\hat P_{\mathcal I}\rho_n)
  =\sum_{q\notin\mathcal I}\operatorname{Tr}(\hat\Pi_q\rho_n).
  \label{eq:hardware-leakage}
\end{equation}
Discarding the runs whose current eigenvalue lies outside the initially
occupied island is therefore postselection on a symmetry.
The operator identity in Eq.~\eqref{eq:hardware-island-projector}
is the source of this criterion; the conservation of $\langle\hat\jmath_d\rangle$
or $\operatorname{Var}(\hat\jmath_d)$ is neither required nor generally true.
The current need not be measured to apply the criterion. The same projector
is a function of the translation, and a device can read it directly
(App.~\ref{app:index-circuit}).

For example, at $N=12$ the $\hat\jmath_4$ island containing the
N\'eel state has eigenvalues $\{0,\pm6\sqrt{3}\}$ and projector
\begin{equation}
  \hat P_{0}=
  \frac{\hat I+\hat\tau^4+\hat\tau^8}{3}.
  \label{eq:hardware-N12-island}
\end{equation}
An ideal circuit starting from the N\'eel state can return only these
three current values. As one illustration of error sensitivity, apply a
single bit flip $\hat\sigma_j^x$ to the initial N\'eel state. The resulting
state is orthogonal to its translations by four and eight sites, and hence
\begin{equation}
  \langle\Psi_{\rm N\acute eel}|\hat\sigma_j^x
     \hat P_0\hat\sigma_j^x|\Psi_{\rm N\acute eel}\rangle
  =\frac13.
  \label{eq:hardware-bitflip-accept}
\end{equation}
Ideal evolution afterward preserves this island weight, so the island
check rejects the defect with probability $2/3$. A check of the full
quasimomentum would reject it with probability $5/6$, because the state is
orthogonal to its translations by $2,4,\ldots,10$ sites.
These values apply to the specified error and initial state; errors
occurring during the evolution can have different rejection probabilities.
The protocol detects only the portion of noise that transfers probability
out of the prepared island. An imperfect readout can itself produce forbidden outcomes. Because the island projectors are functions of the same
translation symmetry, different currents do not necessarily supply
independent error checks. Island postselection is a case of symmetry verification~\cite{PhysRevA.98.062339, PhysRevLett.122.180501}: the index is the total quasimomentum modulo $p$, and the same check applies to any circuit with this translation symmetry. It needs an initial state with a definite index, such as the N\'eel state. After a run from the N\'eel state the check cannot be made on bit strings measured in the computational basis, because translation symmetry forbids none of them. The equal superposition of any bit string and its translates has zero quasimomentum, as the N\'eel state does. An error-free run therefore returns strings that are not translation invariant, and rejecting them discards correct data: on twelve qubits at $\lambda=0.1$, only $29\%$ of the error-free shots would survive after ten steps.

The index must be read in a basis in which the translation is diagonal. Measuring the current does this at a high cost. A fermionic Fourier transform, on the momentum grid set by the fermion parity, gives every mode occupation, and with them $\hat\jmath_d$ and the full quasimomentum, but it takes up to $N(N-1)/2$ two-qubit rotations~\cite{kivlichan_2018}, $66$ on twelve qubits. A run that measures $\hat\jmath_d$ in this way can be postselected on the full quasimomentum at no extra cost. For small $p$ the index alone needs fewer gates. Translation by $N/p$ sites permutes the qubits in $N/p$ separate cycles of $p$ qubits, so its eigenvalue is a product of one factor per cycle. Circuits that act on all the cycles in parallel read these factors, as in virtual distillation~\cite{PhysRevX.11.041036}, and at fixed $p$ their depth does not grow with $N$ if the device couples qubits $N/p$ sites apart. For $p=3$ four CNOT gates per cycle suffice, sixteen on twelve qubits (App.~\ref{app:index-circuit}). Every measured bit string then has a definite index, and strings with the wrong index are discarded.

On rings with $N>2p$ this check is cheaper than a check of the full quasimomentum, and it is weaker. The index is the quasimomentum modulo $p$, so an error that changes $\nu_{\rm tot}$ by a multiple of $p$ goes unseen. The full quasimomentum needs one circuit that acts jointly on all $N/2$ even sites and one on all $N/2$ odd sites, because translation by two sites permutes each set in a single cycle. Appendix~\ref{app:index-circuit} compares the two checks. The Fourier transform and the index circuit both end the run. To postselect a different observable, the index can be read by phase estimation with a controlled translation by $N/p$ sites, which leaves the register available for a second measurement. Discarding runs removes only the errors that change the index. How much this lowers the error of a given observable has to be measured.

\section{Conclusion}
\label{sec:conclusion}

For a family of gates, the Goldilocks quantum cellular automata are integrable circuits that present quantum processors can run. A classical computer follows them exactly through their mapping to free fermions. They therefore give a quantum many-body setting for the question that Kolmogorov--Arnold--Moser (KAM) theory settles for classical systems, which conservation laws survive a weak break of integrability. Under a perturbation of strength $\lambda$ that preserves translation by two sites, the islands of the current spectrum hold exactly at every $\lambda$. The conserved charges themselves change, at different rates.

The exact structure comes from translation by two sites, which both perturbations keep. On a ring of $N$ sites, take the current $\hat\jmath_d$, which carries fermions over $d$ sites. When $N/\gcd(N,d)$ is a power of an odd prime, each eigenvalue of $\hat\jmath_d$ fixes the total quasimomentum, counted in units of $2\pi/N$, modulo that prime, at least up to a sign. The possible outcomes of a current measurement then form islands. However large $\lambda$ is, the perturbed circuit never takes a state from one island to another.

At first order in $\lambda$, the quadratic part of the perturbation rotates many of the conserved quadratic charges among themselves, so these change after about $\lambda^{-1}$ steps. The currents of even range are not rotated. On this time scale they respond only to the terms of the perturbation that break fermion parity, and on the rings we computed this response weakens as the ring grows. We conjecture that on long rings the currents change only after about $\lambda^{-2}$ steps, the time scale of Fermi's golden rule.

The island rule is analytic, so it predicts which current values a run can return on a ring of any length. A run that starts in one island and ends in another has suffered an error that breaks translation symmetry. The island rule therefore serves as a benchmark. The symmetry check behind it, on the total quasimomentum modulo the prime, can also discard faulty runs, and it does not require a measurement of the current. On twelve qubits, a device with error rates near $10^{-3}$ per three-qubit gate could also tell a charge that changes fast from one that changes slowly. On rings longer than $22$ sites, such rates would be new measurements.

In KAM theory the invariant tori that persist are those whose frequency ratios are poorly approximated by rationals, a condition from number theory. By analogy, a condition from number theory, on the prime factors of the ring length, decides here which rings carry islands. The island argument uses only translation symmetry, so it carries over to the continuous-time Hamiltonians of Ref.~\cite{patnaik_paper2_2026} and to any other perturbation of these circuits with the same symmetry. 

The rotated charges raise the question closest to KAM theory, whether they can be corrected order by order in $\lambda$ into local charges that stay nearly conserved on long rings. Simulations and experiments on longer rings can test the conjecture that the currents change only after about $\lambda^{-2}$ steps. Deformations of interacting integrable automata such as rule 54 ~\cite{buca_rule_2021} and its quantum deformations ~\cite{paletta_prosen_2026} are the next case beyond free fermions.

The broader question is whether complexity persists when integrability breaks. The Goldilocks rules take their name from a balance condition, modeled on classical systems in which complexity arises from trade-offs in a local neighborhood~\cite{Hillberry_2021}. Even the free-fermion rule run on hardware builds small-world networks of mutual information~\cite{jones_small-world_2022}. Thermalization at long times is expected to wash out such networks. Yet the islands constrain the dynamics at every $\lambda$, and on long rings the currents may change only slowly. Some of the network structure may therefore persist well after integrability is broken. Complexity could even peak at an intermediate strength of the perturbation, where the circuit no longer maps to free fermions but its charges still change slowly. Network measures followed as $\lambda$ grows, on classical computers for small rings and on quantum processors beyond them, could locate such a window. What is the relation between integrability, near integrability and complexity?

\begin{acknowledgments}
We thank Sarang Gopalakrishnan for discussions. This material is based upon work supported by the National Science Foundation under Grant No.~PHY-2515059. TP is supported by 
the European
Research Council (ERC) through the Advanced Grant
QUEST (Grant Agreement No.~101096208), and the
Slovenian Research and Innovation Agency (ARIS)
through Research Programme P1-0402.

\end{acknowledgments}

\section*{AI-use statement}
Claude (Anthropic) and Gemini (Google) were used as drafting and verification aids under author direction; all numerical and analytical results and text were reviewed and approved by the authors.

\appendix

\section{Effective generator of the perturbed circuit}
\label{app:Weff}

We derive the first-order generator $\hat{W}_{\rm eff}$ for the
layered circuit of Eq.~(\ref{eq:Ulambda}) and give the local generators
$\hat A_\ell$ for both perturbation axes.

For rule mixing each sublattice layer takes the symmetric form of Eq.~(\ref{eq:Strang}). Writing
$\hat{U}^{(L_\ell)}_{\rm pert}(\lambda/2) = \hat{I} + (\lambda/2)\,\hat A_\ell
+ \mathcal{O}(\lambda^2)$ with $\hat A_\ell$ anti-Hermitian,
\begin{equation}
\hat{U}^{(L_\ell)}(\lambda) = \hat{U}^{(L_\ell)}
   + \tfrac{\lambda}{2}\big(\hat A_\ell\hat{U}^{(L_\ell)}
   + \hat{U}^{(L_\ell)}\hat A_\ell\big) + \mathcal{O}(\lambda^2).
\label{eq:strang-firstorder}
\end{equation}
Expanding the four-layer product
$\hat{U}(\lambda) = \hat{U}^{(L_3)}(\lambda)\hat{U}^{(L_1)}(\lambda)
\hat{U}^{(L_2)}(\lambda)\hat{U}^{(L_0)}(\lambda)$ to first order and moving
$\hat{U}_0$ to the right gives $\hat U(\lambda)=(\hat I+\lambda\hat G)\hat U_0+\mathcal O(\lambda^2)$ and the Hermitian effective generator $\hat{W}_{\rm
eff} = i\hat{G}$, with
\begin{equation}
\hat{G} = \hat A_o + \hat{U}_0^o\,\hat A_e\,\hat{U}_0^{o\,\dagger},
\label{eq:Weff-explicit}
\end{equation}
where $\hat A_o = \hat A_1 + \hat A_3$ and $\hat A_e =
\hat A_0 + \hat A_2$ are the odd- and even-sublattice
contributions and $\hat{U}_0^o = \hat U^{(L_3)}\hat U^{(L_1)}$ is the odd layer of $\hat U_0$. Each $\hat A_\ell$ commutes with both layers of its own parity, so the two perturbation factors of each symmetric split combine into one. All
$\hat A_\ell$ are anti-Hermitian, so $\hat{G}$ is anti-Hermitian and
$\hat{W}_{\rm eff}$ is Hermitian.
For rule mixing the same commutation gives the Floquet step exactly,
\begin{equation}
\hat U(\lambda)=e^{\lambda\hat A_o}\,e^{\lambda\hat U_0^o\hat A_e\hat U_0^o}\,\hat U_0,
\label{eq:exact-factorization}
\end{equation}
because the odd layer squares to the identity. The Baker--Campbell--Hausdorff formula then gives the second-order generator of Sec.~\ref{sec:mechanism:selection} in closed form, $\hat V_{\rm eff}=\frac{i}{2}[\hat A_o,\hat U_0^o\hat A_e\hat U_0^o]$.

The local generators for the two axes, from (\ref{eq:gate-deform}) and
(\ref{eq:local-strang}) summed over the sites of sublattice $L_\ell$, are
\begin{align}
\hat A_\ell^{\rm gate} &= \sum_{j \in L_\ell} \hat{P}^{\rm XOR}_j
   \otimes (-i\,\hat P^1_j), \label{eq:Kgate}\\
\hat A_\ell^{\rm rule} &= -\frac{i\pi}{2} \sum_{j \in L_\ell}
   \hat{P}^{00}_j \otimes (\hat I_j-\hat V_j), \label{eq:Krule}
\end{align}
with $\lambda\equiv\delta$ at the parameterization $\hat{V}(\varphi=0,
\upsilon=2\alpha, \beta=0, \gamma=\pi-\delta)$ of
Sec.~\ref{sec:model:perturbations}. Equation~(\ref{eq:Weff-explicit}) holds for rule mixing. 
For the gate axis the factor $e^{-i\delta\hat P^{1}}$ acts before the gate instead of on both sides. To first order the layers along both axes are $\hat U^{\mathrm{odd}}(\lambda)=\hat U_0^{o}(\hat I+\lambda\hat A_o)+\mathcal{O}(\lambda^2)$
and $\hat U^{\mathrm{even}}(\lambda)=\hat U_0^{e}(\hat I+\lambda\hat A_e)+\mathcal{O}(\lambda^2)$,
where $\hat U_0^{e}=\hat U^{(L_2)}\hat U^{(L_0)}$ is the even layer of $\hat U_0=\hat U_0^{o}\hat U_0^{e}$, so that
\begin{equation}
\hat G=\hat U_0^{o}\hat A_o\hat U_0^{o\dagger}+\hat U_0\hat A_e\hat U_0^{\dagger}.
\label{eq:Gboth}
\end{equation}
For rule mixing each $\hat A_\ell$ commutes with the layers of its own
parity, and Eq.~\eqref{eq:Gboth} reduces to Eq.~\eqref{eq:Weff-explicit}.

\paragraph*{The channel $\kappa=N/2$ has no resonant part.}
Let $\hat P_\varepsilon$ project onto the eigenspace of $\hat U_0$ with quasienergy $\varepsilon$, that is, with eigenvalue $e^{-i\varepsilon}$, and write
$\hat X_{\mathrm{res}}=\sum_\varepsilon\hat P_\varepsilon\hat X\hat P_\varepsilon$
for the part of an operator $\hat X$ inside the degenerate blocks of
$\hat U_0$, so that $\hat W_{\mathrm{res}}=(\hat W_{\mathrm{eff}})_{\mathrm{res}}$.
Every gate of $\hat U_0$ squares to the identity, because
$\hat V_{\mathrm{free}}(\alpha)^2=\hat I$, and the gates of one layer commute,
so $(\hat U_0^{o})^2=(\hat U_0^{e})^2=\hat I$. Then
$\hat U_0^{e}=\hat U_0^{\dagger}\hat U_0^{o}=\hat U_0^{o}\hat U_0$, so
$\hat U_0^{e}\hat X\hat U_0^{e}=\hat U_0^{\dagger}(\hat U_0^{o}\hat X\hat U_0^{o})\hat U_0$
for every operator $\hat X$. Because
$\hat P_\varepsilon\hat U_0^{\dagger}\hat Y\hat U_0\hat P_\varepsilon
=\hat P_\varepsilon\hat Y\hat P_\varepsilon$ for any $\hat Y$, conjugation by
either layer has the same resonant part,
\begin{equation}
\bigl(\hat U_0^{e}\hat X\hat U_0^{e}\bigr)_{\mathrm{res}}
=\bigl(\hat U_0^{o}\hat X\hat U_0^{o}\bigr)_{\mathrm{res}},
\label{eq:layerres}
\end{equation}
and $D(\hat X)\equiv(\hat U_0^{o}\hat X\hat U_0^{o}-\hat X)_{\mathrm{res}}$
vanishes whenever $\hat X$ is a sum of operators that each commute with one of
the two layers.

The one-site translation exchanges the two layers and the two sublattice
generators, $\hat\tau\hat U_0^{o}\hat\tau^{\dagger}=\hat U_0^{e}$ and
$\hat\tau\hat A_o\hat\tau^{\dagger}=\hat A_e$. It therefore maps $\hat U_0$ to
$\hat U_0^{e}\hat U_0^{o}=\hat U_0^{\dagger}$ and $\hat W_{\mathrm{eff}}=i\hat G$
to
$\hat\tau\hat W_{\mathrm{eff}}\hat\tau^{\dagger}
=i(\hat U_0^{e}\hat A_e\hat U_0^{e}+\hat U_0^{\dagger}\hat A_o\hat U_0)$.
Taking resonant parts with Eq.~\eqref{eq:layerres} gives
\begin{equation}
\begin{aligned}
\hat W_{\mathrm{res}}&=i(\hat A_o+\hat A_e)_{\mathrm{res}}+i\,D(\hat A_o),\\
(\hat\tau\hat W_{\mathrm{eff}}\hat\tau^{\dagger})_{\mathrm{res}}
&=i(\hat A_o+\hat A_e)_{\mathrm{res}}+i\,D(\hat A_e),
\end{aligned}
\label{eq:resparts}
\end{equation}
so the channel
$\hat W_{\kappa=N/2}=(\hat W_{\mathrm{eff}}-\hat\tau\hat W_{\mathrm{eff}}\hat\tau^{\dagger})/2$
has resonant part $(i/2)[D(\hat A_o)-D(\hat A_e)]$.

For rule mixing $D(\hat A_o)=D(\hat A_e)=0$, because each $\hat A_\ell$
commutes with the layers of its own parity. For gate rotation, with
$\hat P^{1}_j=(\hat I_j-\hat\sigma^{z}_j)/2$ and
$\hat P^{11}_j=|11\rangle\langle 11|_{j-1,j+1}$, each term of
Eq.~\eqref{eq:Kgate} splits as
\begin{equation}
\hat P^{\mathrm{XOR}}_j\otimes\hat P^{1}_j
=\tfrac12\bigl[\hat P^{\mathrm{XOR}}_j+(\hat P^{00}_j+\hat P^{11}_j)\otimes\hat\sigma^{z}_j\bigr]
-\tfrac12\,\hat\sigma^{z}_j .
\label{eq:gatesplit}
\end{equation}
The bracket is diagonal and commutes with every gate of the layer that
contains site $j$: the gate on site $j$ is block diagonal in the control
configurations and equals the identity on $\hat P^{00}_j$ and
$\hat P^{11}_j$, and the other gates of that layer change only their own
targets, which the bracket does not touch. The last term, summed over one
sublattice, commutes with the other layer, which reads that sublattice only
through its controls. Hence $D(\hat A_o)=D(\hat A_e)=0$ along this axis as
well.

Along both axes, therefore, the channel $\kappa=N/2$ has no weight inside the
degenerate blocks of $\hat U_0$, on every ring and, because $\hat P_\varepsilon$
commutes with $\hat\tau^{2}$, in every momentum sector.
Equation~\eqref{eq:resparts} also gives
$\hat W_{\mathrm{res}}=\bigl(\sum_j\hat g_j\bigr)_{\mathrm{res}}$, with
$\hat g_j$ from Eq.~\eqref{eq:gate-deform} or Eq.~\eqref{eq:local-strang}: at first
order the resonant dynamics depends only on the local perturbations summed
over all sites. The proof uses that the layers of $\hat U_0$ square to the
identity and that $\hat\tau$ exchanges them, but not the free-fermion
solution. Appendix~\ref{app:sectors} checks it numerically. The gates $\hat V_{\rm free}(\alpha,\beta,+)$ of App.~\ref{app:charges} do not square to the identity. For these gates at $\alpha=\pi/4$ and $N=8$, with the factor of rule mixing $\hat V^{\lambda}=e^{-i\lambda\alpha\hat\sigma^y}$ for $\hat V=e^{-i\alpha\hat\sigma^y}$, the channel $\kappa=N/2$ carries $47\%$ of the norm of $\hat W_{\rm res}$ under rule mixing and $8\%$ under gate rotation.

\section{Local charges}
\label{app:charges}

Throughout this appendix the gate is $\hat V_{\rm free}(\alpha)=\cos\alpha\,\hat\sigma^z+\sin\alpha\,\hat\sigma^x$, with $c_\alpha=\cos\alpha$, $s_\alpha=\sin\alpha$ and $t_\alpha=\tan\alpha$. The results hold for every $\alpha$ that is not a multiple of $\pi/2$, and the Hadamard gate is $\alpha=\pi/4$. By the rotation of Sec.~\ref{sec:model:goldilocks}, the results also hold for the gates $\hat V_{\rm free}(\alpha,\beta,-)$ of Ref.~\cite{hillberry_integrability_2024}. The family $\hat V_{\rm free}(\alpha,\beta,+)$ of that reference, the gates of Eq.~(\ref{eq:Vgate}) with $\varphi=0$, $\upsilon=2\alpha$ and $\gamma=-\beta$, gives the unperturbed step $\hat Z_e\hat U_0\hat Z_e$, with $\hat Z_e=\prod_{j\ {\rm even}}\hat\sigma^z_j$. Conjugation by $\hat Z_e$ maps local charges to local charges of the same range, so the results of this appendix also hold for this family.

\subsection{Single-particle map}
\label{app:charges:map}

Each site carries two Majorana operators, $\hat\gamma_{2j}=\big(\prod_{j'<j}\hat\sigma^y_{j'}\big)\hat\sigma^z_j$ and $\hat\gamma_{2j+1}=\big(\prod_{j'<j}\hat\sigma^y_{j'}\big)\hat\sigma^x_j$, and every quadratic operator is a sum of products $i\hat\gamma_a\hat\gamma_b$. One Floquet step maps every such product that avoids the end of the Jordan--Wigner string to $i\sum_{a'b'}O_{aa'}O_{bb'}\,\hat\gamma_{a'}\hat\gamma_{b'}$, with $O$ real and orthogonal. On the two-site unit cell, with cell quasimomentum $K=2k$, the map does not mix the two sites of a cell,
\begin{equation}
\begin{gathered}
F(K)=B(K)\oplus B(-K)^{T},\\
B(K)=\begin{pmatrix}-c_\alpha^2-s_\alpha^2e^{-iK} & -c_\alpha s_\alpha(1-e^{-iK})\\ c_\alpha s_\alpha(1-e^{iK}) & -c_\alpha^2-s_\alpha^2e^{iK}\end{pmatrix},
\end{gathered}
\label{eq:bloch}
\end{equation}
where $B(K)$ acts on the two Majorana operators of the even site and $B(-K)^T$ on those of the odd site. Each block has unit determinant and trace $2\cos\varepsilon$, with $\varepsilon$ from Eq.~(\ref{eq:dispersion}), so every eigenphase $\pm\varepsilon$ of $F(K)$ is twice degenerate. Each doublet contains one mode of each sublattice, or equivalently the modes $k$ and $k+\pi$ of Sec.~\ref{sec:model:charges}. At $K=0$ both blocks equal $-1$, so all four modes of the cell have quasienergy $\pi$.

We obtained Eq.~(\ref{eq:bloch}) by evolving each product $i\hat\gamma_a\hat\gamma_b$ through one Floquet step, $\hat U_0^\dagger\, i\hat\gamma_a\hat\gamma_b\,\hat U_0$. On an open chain of eight sites the step is a product of six gates, each containing $c_\alpha$ and $s_\alpha$ only to the first power, and the evolved product contains the step twice. Its coefficients in the products $i\hat\gamma_{a'}\hat\gamma_{b'}$ are therefore sums of $\cos(m\alpha)$ and $\sin(m\alpha)$ with integers $0\le m\le12$, which have $25$ free coefficients. For a bulk cell they agree with Eq.~(\ref{eq:bloch}) at $40$ angles, so they agree at every $\alpha$.

\subsection{Conservation condition and generators}
\label{app:charges:gens}

A two-site-periodic quadratic operator $\sum_{ab}A_{ab}\hat\gamma_a\hat\gamma_b$, with $A_{(J,\mu),(J',\nu)}=(A_{J'-J})_{\mu\nu}$ for cells $J,J'$, has the Bloch matrix $M(K)=\sum_\Delta A_\Delta\,e^{iK\Delta}$, which is anti-Hermitian. The operator is conserved when $[M(K),F(K)]=0$ for every $K$. At each $K\neq0$ the two doublets of $F(K)$ have different eigenphases, so a matrix that commutes with $F(K)$ does not mix them. The anti-Hermitian matrices that commute with $F(K)$ therefore consist of an arbitrary anti-Hermitian $2\times2$ block on each doublet, eight real parameters in all.

At general $\alpha$ the eight generators of Table~\ref{tab:towers} are those of Ref.~\cite{hillberry_integrability_2024}, with hats omitted as in the table,
\begin{equation}
\begin{gathered}
\hat Q_1=[zz],\quad \hat Q_2=t_\alpha[xx]+[xz]+[zx],\\
\hat\jmath_2=[xyz]-[zyx],\quad \hat Q_4=[y]+[zyz]+t_\alpha[xyz],\\
\hat Q_9=[[\hat Q_2-t_\alpha\hat Q_1]],\quad \hat Q_{10}=[[\hat\jmath_2]],\\
\hat Q_{11}=[[\hat Q_4]],\quad \hat Q_{12}=[[\hat Q_5]],
\end{gathered}
\label{eq:gens-alpha}
\end{equation}
with $\hat Q_5=[xx]+[zyyz]$. Each Bloch matrix $M_g(K)$ commutes with $F(K)$ identically in $K$ and $\alpha$. With the overlaps $G_{gg'}(K)=\mathrm{tr}\,M_g^\dagger M_{g'}$ of the eight matrices,
\begin{equation}
\det G(K)=\frac{(1-\cos K)^2(1+\cos K)^4\sin^8\varepsilon(K)}{4c_\alpha^8s_\alpha^8},
\label{eq:gram}
\end{equation}
which has no zero for $0<K<\pi$. At every such $K$ the eight matrices are therefore linearly independent, and every anti-Hermitian matrix that commutes with $F(K)$ is a real combination of them.

\subsection{Towers and their count}
\label{app:charges:towers}

If $M(K)$ commutes with $F(K)$, so does $2\cos K\,M(K)$. We call this map $S$,
\begin{equation}
M(K)\;\xrightarrow{\;S\;}\;2\cos K\,M(K).
\label{eq:S-map}
\end{equation}
In real space $S$ replaces each product $\hat\gamma_a\hat\gamma_b$, with $\hat\gamma_b$ in the cell $\Delta$ cells to the right of $\hat\gamma_a$, by the sum of the two products with $\hat\gamma_b$ moved to $\Delta+1$ and to $\Delta-1$ cells. The map $S$ does not depend on $\alpha$, and each tower of Table~\ref{tab:towers} is generated from its first member by $S$. The members on up to five sites obey
\begin{equation}
\begin{gathered}
\hat Q_5=S\hat Q_1,\quad \hat\jmath_4=S\hat\jmath_2,\quad \hat Q_{15}=S\hat Q_{10},\\
\hat Q_7=-S\hat Q_4-\hat Q_4,\quad \hat Q_{14}=-S\hat Q_{11}-\hat Q_{11},\\
\hat Q_6=S\hat Q_2+\hat Q_2-t_\alpha(\hat Q_5+\hat Q_1),\\
\hat Q_{13}=S\hat Q_9-\hat Q_9+\hat Q_2-t_\alpha\hat Q_1,
\end{gathered}
\label{eq:tower-relations}
\end{equation}
with $\hat Q_5$ to $\hat Q_8$ and $\hat Q_{13}$ as in Ref.~\cite{hillberry_integrability_2024}, $\hat Q_{14}=[[\hat Q_7]]$ and $\hat Q_{15}=[[\hat Q_8]]$.

Three generators start on two sites, four on three and one on four, and $S$ lengthens every member by two sites. The members on at most $r$ sites therefore number $3,7,11,15,\ldots=4r-5$ for $r\ge2$. They are linearly independent. Applying $S$ to a generator $g$ $s$ times gives the Bloch matrix $(2\cos K)^s M_g(K)$, so a linear relation among the members reads $\sum_g p_g(\cos K)\,M_g(K)=0$ with real polynomials $p_g$. By Eq.~(\ref{eq:gram}) every $p_g(\cos K)$ vanishes for $0<K<\pi$, so every $p_g$ vanishes identically.

The towers contain every local quadratic charge. With $w=\cos K$, multiplying a local quadratic charge by a real polynomial in $w$ gives another one, and the towers are the combinations of the eight generators with such polynomial coefficients. At generic $K$ the local charges and the towers both have eight independent Bloch matrices, so a polynomial multiple $p(w)\hat Y$ of any local charge $\hat Y$ lies in the towers. Take $p$ of lowest degree and $w_0$ one of its zeros. If $p$ is not constant, dividing $p$ by $w-w_0$ and subtracting tower members leaves a local charge $\hat X$ with Bloch matrix $\sum_g c_g M_g(K)/(w-w_0)$, with constant $c_g$ not all zero. This Bloch matrix is a finite Fourier series in $K$ only if the $M_g$ are linearly dependent at $w_0$, so $w_0$ is a zero of $\det G$. The zeros of $\det G$ lie at $w_0=1$, $-1$ and $-1-2/t_\alpha^2$, the last from the zero of $\sin^2\varepsilon$ outside the Brillouin zone. At each of them an exact computation in $t_\alpha$ shows that no nonzero constant combination of the $M_g$ is divisible by $w-w_0$, for any real $t_\alpha\neq0$. Hence $p$ is constant, and every local quadratic charge lies in the towers.

Several towers have closed forms at every $\alpha$. With $(y)^{2s}$ a string of $2s$ consecutive $\hat\sigma^y$, the current tower is Eq.~(\ref{eq:jd-spin}) with $d=2,4,6,\ldots$, the tower of $\hat Q_{10}$ is $[[\hat\jmath_d]]$ with even $d$, the tower of $\hat Q_1$ is Eq.~(\ref{eq:Q1-tower}), and the tower of $\hat Q_{12}$ is $[[x(y)^{2s}x]]+[[z(y)^{2s+2}z]]$ with $s=0,1,2,\ldots$. With $s=1,2,\ldots$, the tower of $\hat Q_2$ is
\begin{equation}
\begin{split}
&t_\alpha[x(y)^{2s}x]+[x(y)^{2s}z]+[z(y)^{2s}x]\\
&+t_\alpha[z(y)^{2s-2}z]-[x(y)^{2s-2}z]-[z(y)^{2s-2}x].
\end{split}
\label{eq:Q2-tower}
\end{equation}
The towers of $\hat Q_4$, $\hat Q_9$ and $\hat Q_{11}$ follow from Eq.~(\ref{eq:tower-relations}) by repeated application of $S$. The quasienergy tower has Bloch matrix $[F(K)-F(K)^\dagger]/2=i\sin\varepsilon\,(P_+-P_-)$, where $P_\pm$ projects onto the doublet with eigenphase $\pm\varepsilon$. Its first member is proportional to $(s_\alpha^2/2)\,\hat\jmath_2-c_\alpha s_\alpha\hat Q_4-s_\alpha^2\hat Q_{10}+2c_\alpha s_\alpha\hat Q_{11}$, which for the Hadamard gate is $\hat\jmath_2/4-\hat Q_4/2-\hat Q_{10}/2+\hat Q_{11}$.

An odd current has opposite weights on the two modes of each doublet, so it is not conserved (Sec.~\ref{sec:model:currents}).

\subsection{Finite rings}
\label{app:charges:rings}

\begin{table}[t]
\caption{\label{tab:superint-exact}Number of conserved quadratic charges on a ring of $N$ sites, in the sector of odd fermion parity.}
\begin{ruledtabular}
\begin{tabular}{lcccc}
Circuit & \multicolumn{2}{c}{All charges} & \multicolumn{2}{c}{Two-site periodic}\\
$N/2$ & even & odd & even & odd\\
\hline
Generic free fermions & $N$ & $N$ & $N$ & $N$\\
Kicked Ising chain & $2N-2$ & $2N-2$ & $N+2$ & $N$\\
Goldilocks circuits & $4N-6$ & $4N-2$ & $2N+2$ & $2N+2$\\
\end{tabular}
\end{ruledtabular}
\end{table}

Table~\ref{tab:superint-exact} gives the number of conserved quadratic charges on a ring of $N$ sites in the sector of odd fermion parity, whose quasimomenta are integer multiples of $2\pi/N$, both in all and for the two-site-periodic charges. Every two-site-periodic quadratic charge is a sum of local ones, so the last two columns count the local charges that a ring of $N$ sites holds. On a ring the cell quasimomenta are $K=4\pi m/N$ in the sector of odd fermion parity and $K=4\pi(m+1/2)/N$ in the even sector. A quadratic charge that is not two-site periodic couples $K$ with $-K$, which have equal quasienergies, and none of these charges is local. The counts of Table~\ref{tab:superint-exact} follow from the multiplicities of the eigenphases of $F(K)$. A pair $\pm K$ with $0<K<\pi$ gives eight two-site-periodic charges and sixteen in all. At $K=0$ all four modes have quasienergy $\pi$, which gives six charges in both counts, and $K=\pi$ gives four in both. The point $K=0$ lies on the grid of the odd sector only, which gives the two extra local charges of that sector. The point $K=\pi$ lies on the grid of the odd sector when $N/2$ is even and on that of the even sector otherwise, so the total number of quadratic charges depends on whether $N/2$ is even or odd. In the even sector the Goldilocks circuits have $2N$ two-site-periodic charges, and $4N$ or $4N-4$ in all. Since $\cos\varepsilon$ is a monotonic function of $\cos K$, no other quasimomenta share an eigenphase, and these counts hold at every $\alpha$. In the kicked Ising chain the two extra two-site-periodic charges pair $k=\pi/2$ with $k=-\pi/2$, which differ by $\pi$.

\subsection{Search for non-quadratic charges}
\label{app:charges:search}

We impose $\hat U_0\hat Q\hat U_0^\dagger=\hat Q$ on a general linear combination of all two-site-periodic sums of Pauli strings on at most five or six sites. Within one parity sector a Pauli string on $r$ consecutive sites equals, up to sign, its product with $\hat{\mathcal P}$, which acts on at least the other $N-r$ sites. Strings on up to $r$ sites therefore stay distinct for $N\ge2r$, apart from the strings of $\hat\sigma^y$ alone at $N=2r$. On the smallest such rings, $N=10$ for five sites and $N=12$ for six, the circuit conserves $15$ and $19$ such operators at $\alpha=\pi/4$, $0.7$ and $1.2$, the numbers of local quadratic charges, so every conserved operator in these spaces is quadratic. For the Hadamard gate the same holds for six sites on $N=14$. A local charge on seven or more sites that is not quadratic is not excluded.

\section{Island rule}
\label{app:islandproof}
\label{app:sublattice}

We prove that $\hat\jmath_d$ has an exact island index when $N'=N/g$, with $g=\gcd(d,N)$, is a power of an odd prime, and that no index of this form exists otherwise. The proof uses only the free-fermion form of the currents and invariance under two-site translation, so it holds for every perturbation with that symmetry. We write $d'=d/g$, which has no factor in common with $N'$.

\subsection{Mode values and translation}
\label{app:isl-values}
\label{app:isl-lock}

In the sector of odd fermion parity the modes have $k=2\pi\nu/N$ with integer $\nu$, and in the even sector $k=2\pi(\nu+\tfrac12)/N$. On the integer grid the value $-4\sin(kd)=-4\sin(2\pi\nu d'/N')$ of a mode depends only on its class
\begin{equation}
\rho\equiv\nu d' \pmod{N'},\qquad s_\rho=\sin(2\pi \rho/N'),
\label{eq:classes}
\end{equation}
and each class contains $g$ modes. With $n_\rho$ the number of occupied modes in class $\rho$, a Fock state has eigenvalue $q=-4\sum_\rho n_\rho s_\rho$ and label sum $R=\sum_\rho n_\rho \rho$ modulo $N'$. The Fock state is an eigenstate of $\hat\tau$ with eigenvalue $e^{-2\pi iM/N}$, where $M$ is the sum of the occupied $\nu$, and summing Eq.~(\ref{eq:classes}) over the occupied modes gives
\begin{equation}
R\equiv d'M \pmod{N'} .
\label{eq:lock}
\end{equation}

\subsection{Eigenvalue fixes the label sum modulo \texorpdfstring{$p$}{p}}
\label{app:isl-rigid}

Let $N'=p^b$ with $p$ an odd prime. Take two Fock states with equal eigenvalues and occupations $n_\rho$ and $n'_\rho$, and set $\Delta n_\rho=n_\rho-n'_\rho$ and $\zeta=e^{2\pi i/N'}$. Then
\begin{equation}
0=\sum_\rho \Delta n_\rho s_\rho=\frac{1}{2i}\sum_{\rho=0}^{N'-1}a_\rho\zeta^\rho,\quad a_\rho=\Delta n_\rho-\Delta n_{N'-\rho},
\end{equation}
so integer weights $a_\rho$ on the $N'$ points $\zeta^\rho$ of the unit circle add up to zero. For $N'$ a power of the prime $p$ this happens only when the weights are a sum of regular $p$-gons, each with equal weight on the $p$ points $\zeta^{h+jN'/p}$, $j=0,\ldots,p-1$. The reason is that the minimal polynomial of $\zeta$ over the integers is the cyclotomic polynomial $\Phi_{p^b}(x)=\Phi_p(x^{p^{b-1}})=C(x)=1+x^{N'/p}+\cdots+x^{(p-1)N'/p}$~\cite{lam_leung_2000}. The polynomial $A(x)=\sum_\rho a_\rho x^\rho$ also vanishes at $\zeta$, and $\deg A<N'$, so $A(x)=\sum_h B_h x^h C(x)$ with integers $B_h$ and $0\le h<N'/p$, one $p$-gon for each term. The $p$-gon with offset $h$ has label sum $ph+N'(p-1)/2$, so
\begin{equation}
\sum_\rho a_\rho\,\rho=\sum_h B_h\big[ph+\tfrac12N'(p-1)\big],
\end{equation}
a multiple of $p$. Since $\sum_\rho a_\rho \rho\equiv2\sum_\rho \Delta n_\rho \rho$ modulo $N'$ and $p$ is odd, the two label sums agree modulo $p$. The label sum modulo $p$ is therefore a function of the eigenvalue, the island index $\Phi_d$ of Eq.~(\ref{eq:checksum}).

No finer index exists, and no index exists for other $N'$. For a prime factor $\ell$ of $N'$, occupy one mode in each of the classes $\rho_0+jN'/\ell$, $j=0,\ldots,\ell-1$, the corners of a regular $\ell$-gon. Their values sum to zero, so the eigenvalue is zero, while the label sum is $\ell \rho_0+N'(\ell-1)/2$ and changes by $\ell$ when $\rho_0$ changes by one. A prime factor $\ell\neq p$ therefore rules out an index modulo $p$, and $\ell=p$ with $b\ge2$ rules out an index modulo $p^2$. For $\ell=2$ we add the mode $k=0$, of value and label zero, to keep the number of occupied modes odd, and choose $\rho_0$ so that neither class is zero. For $N'$ a power of two no index modulo $2$ exists either (App.~\ref{app:isl-grids}).

\subsection{Two grids}
\label{app:isl-grids}

On the half-integer grid mode $\nu$ has the value $-4\sin(\pi u/N')$, with $u=(2\nu+1)d'$. For odd $N'$ this equals $-4s_\rho$ with
\begin{equation}
\rho\equiv\begin{cases}(2\nu+1)\,d'/2, & d'\ \text{even},\\ -\big[(2\nu+1)d'+N'\big]/2, & d'\ \text{odd},\end{cases}
\label{eq:bplus}
\end{equation}
modulo $N'$, because for odd $d'$ the shift $u\to u+N'$ makes $u$ even and reverses the sign of the sine. This reversal is the fold. Summing over the occupied modes, whose number $N_f$ is even, gives $R\equiv\pm d'(M+N_f/2)$, with the upper sign for even $d'$ and $M$ the sum of the occupied $\nu$, while $\hat\tau$ has eigenvalue $e^{-2\pi i(M+N_f/2)/N}$. For even $N'$ the two grids sample the sine at odd and at even multiples of $\pi/N'$ and share no nonzero value. For $N'=2^b$, two states of eigenvalue zero carry different eigenvalues of $\hat\tau^{\,d'N/2}$, a power of $\hat\tau^2$. One fermion at $k=0$ gives $1$. One fermion in a mode with odd $\nu d'$ for $b=1$, or two fermions of the half-integer grid with $k'd=kd+\pi$ modulo $2\pi$ for $b\ge2$, give $-1$. The current $\hat\jmath_{N-d}=\hat{\mathcal P}\hat\jmath_d$ has the same $N'$, and $N'-d'$ differs from $d'$ in parity, so exactly one of the two folds.

\subsection{Index operator and islands}
\label{app:isl-operator}

Let $h=d'N/p$, which is even because $N$ is even and $p$ odd, and $\omega=e^{2\pi i/p}$. Equation~(\ref{eq:lock}) gives $\hat\tau^{\,h}=\omega^{-\Phi_d}$ on the integer grid, and App.~\ref{app:isl-grids} gives $\hat\tau^{\,h}=\omega^{\mp\Phi_d}$ on the half-integer grid. The argument of App.~\ref{app:isl-rigid} applies to class occupations from both grids, so $\Phi_d$ is a single function of the eigenvalue, and
\begin{equation}
\begin{gathered}
\hat\tau^{\,h}=\omega^{-\Phi_d(\hat\jmath_d)}\qquad(d'\ \text{even}),\\
\tfrac12\big(\hat\tau^{\,h}+\hat\tau^{-h}\big)=\cos\!\big[2\pi\Phi_d(\hat\jmath_d)/p\big]\qquad(d'\ \text{odd}),
\end{gathered}
\label{eq:p1-id}
\end{equation}
of which Eq.~(\ref{eq:j4-identity}) is the case $N=12$, $d=4$. A check with spin operators confirms Eq.~(\ref{eq:p1-id}) for all twelve currents that satisfy the rule at every ring from $N=10$ to $14$.

The circuit commutes with $\hat\tau^{\,h}$, so it commutes with the right-hand side $\chi(\hat\jmath_d)$ of Eq.~(\ref{eq:p1-id}), and $[\chi(q')-\chi(q)]\,\hat\Pi_{q'}\hat U(\lambda)\hat\Pi_q=0$. The transition matrix therefore vanishes between eigenvalues with different values of $\chi$, at every order in $\lambda$ and after every number of steps. The spectrum splits into $p$ blocks for even $d'$ and into $(p+1)/2$ for odd $d'$, where the fold identifies $\Phi_d$ with $-\Phi_d$, and each block is nonempty by Eq.~(\ref{eq:island-dims}). These numbers bound the number of islands from below. They are exact in every transition matrix we computed, up to $N=18$, but we have no proof that each block is a single island. A perturbation that conserves fermion parity never connects the two grids and gives $p$ blocks for every $d'$.

\subsection{Island dimensions and counts}
\label{app:isl-counts}

The projector onto $\Phi_d=c$ is $\hat P_c=\frac1p\sum_{s=0}^{p-1}\omega^{cs}\hat\tau^{\,hs}$, and the block $\Phi_d=c$ has dimension $D_c={\rm Tr}\,\hat P_c$. With ${\rm Tr}\,\hat\tau^{\,u}=2^{\gcd(u,N)}$, the number of computational strings invariant under a shift by $u$ sites, and $\gcd(sh,N)=N/p$ for $s$ not a multiple of $p$,
\begin{equation}
\begin{gathered}
D_0=\frac{2^N+(p-1)\,2^{N/p}}{p},\\
D_{c\neq0}=\frac{2^N-2^{N/p}}{p},
\end{gathered}
\label{eq:island-dims}
\end{equation}
and a folded block $\pm c$ has dimension $2D_{c\neq0}$. At $N=12$ these are $1376$ and $1360$, and at $N=10$ they are $208$ and $204$. Diagonalizing the currents in the momentum sectors of $\hat\tau^2$ gives the same dimensions, with two islands of $1376$ and $2720$ for $\hat\jmath_4$ and three of $1376$, $1360$ and $1360$ for $\hat\jmath_8$ at $N=12$, and five islands for $\hat\jmath_4$ and $\hat\jmath_8$ and three for $\hat\jmath_2$ and $\hat\jmath_6$ at $N=10$. For $\hat\jmath_2$ at $N=12$, with $N'=6$, the spectra of the six momentum sectors overlap, so no function of the quasimomentum labels its eigenvalues. Table~\ref{tab:island-counts} lists $N'$ and the number of index values for every current at even $N$ from $8$ to $20$. At $N=18$, $N'=9$ and the index exists only modulo $3$, so $\hat\jmath_4$ has three index values and $\hat\jmath_2$ two.

\begin{table}[t]
\centering
\caption{Island structure across ring sizes for the conserved
currents $\hat\jmath_d$. Each entry gives $N' = N/\gcd(d,N)$, followed in
parentheses by the number of index values, $p$ for even $d'$ and $(p+1)/2$ for odd $d'$, a lower bound on the number of islands, or a dash when $N'$ is not an odd prime power and no index exists. Long dashes mark currents
not defined at that size, where $d\ge N$.
Boldface entries are confirmed by computed transition matrices, which give exactly this number of islands, or a single component for a dash.}
\label{tab:island-counts}
\begin{tabular}{lccccccc}
\hline
\hline
$N$ & $8$ & $10$ & $12$ & $14$ & $16$ & $18$ & $20$ \\
\hline
$\hat\jmath_2$    & \textbf{4\,(--)} & \textbf{5\,(3)} & \textbf{6\,(--)} & \textbf{7\,(4)} & \textbf{8\,(--)} & \textbf{9\,(2)} & 10\,(--) \\
$\hat\jmath_4$    & \textbf{2\,(--)} & \textbf{5\,(5)} & \textbf{3\,(2)} & \textbf{7\,(7)} & \textbf{4\,(--)} & \textbf{9\,(3)} & 5\,(3) \\
$\hat\jmath_6$    & \textbf{4\,(--)} & \textbf{5\,(3)} & \textbf{2\,(--)} & \textbf{7\,(4)} & \textbf{8\,(--)} & \textbf{3\,(2)} & 10\,(--) \\
$\hat\jmath_8$    & ---     & \textbf{5\,(5)} & \textbf{3\,(3)} & \textbf{7\,(7)} & \textbf{2\,(--)} & \textbf{9\,(3)} & 5\,(5) \\
$\hat\jmath_{10}$ & ---     & ---             & \textbf{6\,(--)} & \textbf{7\,(4)} & \textbf{8\,(--)} & \textbf{9\,(2)} & 2\,(--) \\
$\hat\jmath_{12}$ & ---     & ---             & ---     & \textbf{7\,(7)} & \textbf{4\,(--)} & \textbf{3\,(3)} & 5\,(3) \\
\hline
\hline
\end{tabular}
\end{table}

\begin{table}[t]
\caption{\label{tab:gate-islands}Number of islands of the even currents at $N=12$ under the three perturbations of Sec.~\ref{sec:diagnostics:islands}.}
\begin{ruledtabular}
\begin{tabular}{lccc}
Current & Rule mixing & Shift of $\gamma$ & Global phase $\varphi$\\
\hline
$\hat\jmath_2$ & 1 & 1 & 1\\
$\hat\jmath_4$ & 2 & 2 & 3\\
$\hat\jmath_6$ & 1 & 1 & 2\\
$\hat\jmath_8$ & 3 & 3 & 3\\
\end{tabular}
\end{ruledtabular}
\end{table}

\subsection{Islands across the towers}
\label{app:tower-islands}
The charges of the maximal commuting set of Table~\ref{tab:towers} are diagonal in one common quasiparticle basis. In each parity sector their many-body eigenvalues are sums of single-mode weights, and the quasimomentum of a state is the sum of the mode quasimomenta, which gives the island counts of Table~\ref{tab:tower-islands} up to $N=24$. These counts equal those of the full transition matrices in every case with $N\le18$ where both were computed. For the Hadamard gate the single-mode weight of $\hat Q_4$ is $w_{Q_4}(K)=4\sin\varepsilon(K)+w_{\jmath_2}(K)/2$, with $\sin\varepsilon=\tfrac12\sqrt{(1-\cos K)(3+\cos K)}$, and $w_{Q_7}=-(2\cos K+1)\,w_{Q_4}$. Whether islands form in the tower of $\hat Q_4$ therefore depends on algebraic relations among these square roots at the momenta of the ring. Up to $N=24$, for the Hadamard gate, $\hat Q_4$ forms islands at $N=6$, $8$, $10$, $16$, $18$ and $22$, and $\hat Q_7$ at the same sizes except $N=6$. At $\alpha=0.7$ the counts of $\hat Q_4$ and $\hat Q_7$ agree with these for $N\le12$. At $N\ge16$ some distinct eigenvalues of these charges differ by less than $10^{-4}$, down to about $10^{-9}$ at $N=24$, so we compute their counts with $40$-digit arithmetic. The quasienergy tower and the towers of $\hat Q_{10}$ and $\hat Q_{11}$ form no islands at any $N$ from $6$ to $22$, and the towers of $\hat Q_1$, $\hat Q_2$, $\hat Q_9$ and $\hat Q_{12}$ form none from $N=6$ to $12$.

\begin{table}[t]
\caption{\label{tab:tower-islands}Number of islands under rule mixing for members of the towers, from the free-fermion spectra. The rows of $\hat Q_4$ and $\hat Q_7$ are for the Hadamard gate, and the rows of the currents hold for every gate of Eq.~(\ref{eq:Vfree}). A count of $1$ means a single connected component, and a long dash a current not defined at that size.}
\begin{ruledtabular}
\begin{tabular}{lcccccccccc}
$N$ & 6 & 8 & 10 & 12 & 14 & 16 & 18 & 20 & 22 & 24\\
\hline
$\hat\jmath_2$ & 2 & 1 & 3 & 1 & 4 & 1 & 2 & 1 & 6 & 1\\
$\hat\jmath_4$ & 3 & 1 & 5 & 2 & 7 & 1 & 3 & 3 & 11 & 1\\
$\hat\jmath_6$ & --- & 1 & 3 & 1 & 4 & 1 & 2 & 1 & 6 & 1\\
$\hat Q_4$ & 3 & 2 & 5 & 1 & 1 & 2 & 3 & 1 & 11 & 1\\
$\hat Q_7$ & 1 & 3 & 5 & 1 & 1 & 3 & 3 & 1 & 11 & 1\\
\end{tabular}
\end{ruledtabular}
\end{table}
\section{Perturbative charge moments}
\label{app:variance-derivation}

We derive, to second order in the perturbation strength $\lambda$, the
deformation of the first two moments of a conserved charge on one
of its eigenstates. Both moments are weighted sums over the
distribution of the first-order amplitudes across the spectrum of the charge.
The last subsection shows that on the N\'eel state the first-order amplitude carries no current weight, so the current variance starts at fourth order.

\subsection{Deformed charge to second order}

Let $\hat U_0$ be the integrable Floquet step and $\hat Q$ a conserved charge,
$[\hat Q,\hat U_0]=0$, with spectral decomposition
\begin{equation}
  \hat Q=\sum_q q\,\hat\Pi_q,\qquad
  \hat\Pi_q\hat\Pi_{q'}=\delta_{qq'}\hat\Pi_q,\qquad
  \sum_q\hat\Pi_q=\hat I,
  \label{eq:spectral}
\end{equation}
where $q$ runs over the distinct eigenvalues and $\hat\Pi_q$ projects onto the
(generally degenerate) eigenspace of $q$. We write a Hilbert-space eigenbasis as
$\{\lvert q,\mu\rangle\}$ with $\hat Q\lvert q,\mu\rangle=q\lvert q,\mu\rangle$
and $\mu$ a degeneracy label.

The perturbed step to first order is
$\hat U(\lambda)=(\hat I-i\lambda\hat W_{\mathrm{eff}}+\mathcal O(\lambda^2))\hat U_0$
with $\hat W_{\mathrm{eff}}=\hat W_{\mathrm{eff}}^\dagger$. The Heisenberg
deformation of $\hat Q$ after $n$ steps,
$\hat Q(n;\lambda)\equiv\hat U(\lambda)^{-n}\hat Q\,\hat U(\lambda)^{n}$, is
generated by the accumulated operator $\hat{\mathcal W}_n$ of Eq.~(\ref{eq:accumulated-main}), which is Hermitian. Collecting the single- and double-commutator terms (the
$\sum_s$ and $2\sum_{r<s}$ contributions combine into one nested commutator of
$\hat{\mathcal W}_n$), and keeping only terms whose expectation on an eigenstate of $\hat Q$ is nonzero,
\begin{equation}
  \hat Q(n;\lambda)=\hat Q+i\lambda\,[\hat{\mathcal W}_n,\hat Q]
  -\tfrac{\lambda^2}{2}\,[\hat{\mathcal W}_n,[\hat{\mathcal W}_n,\hat Q]]+\mathcal O(\lambda^3).
  \label{eq:Qdeform}
\end{equation}
As an operator identity Eq.~(\ref{eq:Qdeform}) omits an $\mathcal O(\lambda^2)$ term $i[\hat Z_n,\hat Q]$, with $\hat Z_n$ Hermitian, from the time ordering of the $n$ steps and from the second-order part of $\hat U(\lambda)$. Its expectation vanishes on every eigenstate of $\hat Q$, so the moments below are exact at second order; in a random model the operator residual is $\mathcal O(\lambda^2)$ while the eigenstate residuals of $\hat Q$ and $\hat Q^2$ are $\mathcal O(\lambda^3)$. For the rest of this section we write $\hat W\equiv\hat{\mathcal W}_n$ and keep $n$
implicit.

We use one property repeatedly. Because $\hat U_0$ commutes with $\hat Q$, it is
block diagonal in the eigenbasis \eqref{eq:spectral}, so conjugation by
$\hat U_0^{s}$ in Eq.~(\ref{eq:accumulated-main}) maps the eigenspace of $q$ to itself.
Consequently $\hat W(s)$ has a nonzero block between charge eigenspaces
$q$ and $q'$ if and only if $\hat W_{\mathrm{eff}}$ does. In the accumulated
sum $\hat{\mathcal W}_n$, contributions from different steps can cancel. Its nonzero
charge-sector blocks are therefore a subset of those of $\hat W_{\mathrm{eff}}$,
but the subset can depend on $n$.

\subsection{Moments on a charge eigenstate}

Let $\lvert\psi_0\rangle$ be a normalized eigenstate of $\hat Q$ with eigenvalue
$q_0$, $\hat Q\lvert\psi_0\rangle=q_0\lvert\psi_0\rangle$. Define the
\emph{first-order amplitudes}
\begin{equation}
  W_{q\mu}\;\equiv\;\langle q,\mu\rvert\,\hat W\,\lvert\psi_0\rangle,
  \label{eq:kickamp}
\end{equation}
the first-order amplitudes for the perturbation to transfer $\lvert\psi_0\rangle$
into the eigenstate $\lvert q,\mu\rangle$. Two elementary matrix elements follow
from $\hat Q\lvert\psi_0\rangle=q_0\lvert\psi_0\rangle$ and
$\langle q,\mu\rvert\hat Q=q\langle q,\mu\rvert$:
\begin{align}
  \langle q,\mu\rvert[\hat W,\hat Q]\lvert\psi_0\rangle
  &=(q_0-q)\,W_{q\mu},
  \label{eq:me1}\\
  \langle\psi_0\rvert[\hat W,\hat Q]\lvert q,\mu\rangle
  &=(q-q_0)\,W_{q\mu}^{*}.
  \label{eq:me2}
\end{align}

\paragraph{First-order term vanishes.}
Acting $\hat Q$ to the left and right,
\begin{equation}
  \langle\psi_0\rvert[\hat W,\hat Q]\lvert\psi_0\rangle
  =(q_0-q_0)\,\langle\psi_0\rvert\hat W\lvert\psi_0\rangle=0.
  \label{eq:firstordervanish}
\end{equation}
The linear-in-$\lambda$ term of \eqref{eq:Qdeform} therefore has zero
expectation on \emph{any} charge eigenstate, independent of the form of
$\hat W$.

\paragraph{Double commutator.}
Insert a resolution of the identity $\sum_{q\mu}\lvert q,\mu\rangle\langle q,\mu\rvert$
and use \eqref{eq:me1}--\eqref{eq:me2}:
\begin{align}
  \langle\psi_0\rvert[\hat W,[\hat W,\hat Q]]\lvert\psi_0\rangle
  =\sum_{q\mu}\Big(
     \langle\psi_0\rvert\hat W\lvert q\mu\rangle\,
     \langle q\mu\rvert[\hat W,\hat Q]\lvert\psi_0\rangle
   \notag\\
  \hspace{2.2em}
    -\langle\psi_0\rvert[\hat W,\hat Q]\lvert q\mu\rangle\,
     \langle q\mu\rvert\hat W\lvert\psi_0\rangle\Big)
   \notag\\
  =2\sum_{q\mu}(q_0-q)\,|W_{q\mu}|^2 .
  \label{eq:doublecomm}
\end{align}

\paragraph{First moment.}
Combining \eqref{eq:Qdeform}, \eqref{eq:firstordervanish} and
\eqref{eq:doublecomm},
\begin{equation}
\begin{split}
  \Delta\langle\hat Q\rangle &\equiv\langle\psi_0\rvert\hat Q(\lambda)\lvert\psi_0\rangle-q_0 \\
  &=\lambda^2\sum_{q\mu}(q-q_0)\,|W_{q\mu}|^2+\mathcal O(\lambda^3).
\end{split}
\label{eq:firstmoment}
\end{equation}

\paragraph{Second moment.}
We need $\langle\hat Q(\lambda)^2\rangle$ to $\mathcal O(\lambda^2)$. Squaring
\eqref{eq:Qdeform},
\begin{align}
  \hat Q(\lambda)^2
  &=\hat Q^2+i\lambda\{\hat Q,[\hat W,\hat Q]\}
   -\tfrac{\lambda^2}{2}\{\hat Q,[\hat W,[\hat W,\hat Q]]\}
   \notag\\
  &\quad-\lambda^2\,[\hat W,\hat Q]^2+\mathcal O(\lambda^3),
  \label{eq:Qsq}
\end{align}
with $\{\cdot,\cdot\}$ the anticommutator. Taking the expectation on
$\lvert\psi_0\rangle$ term by term: the $\mathcal O(\lambda)$ anticommutator gives
$2q_0\langle[\hat W,\hat Q]\rangle=0$ by \eqref{eq:firstordervanish}; the first
$\mathcal O(\lambda^2)$ anticommutator gives
$-2\lambda^2 q_0\sum_{q\mu}(q_0-q)|W_{q\mu}|^2$ by \eqref{eq:doublecomm}; and the
last term, using $[\hat W,\hat Q]\lvert\psi_0\rangle=(q_0-\hat Q)\hat W\lvert\psi_0\rangle$
and inserting the eigenbasis,
\begin{align}
  \langle\psi_0\rvert[\hat W,\hat Q]^2\lvert\psi_0\rangle
  &=\sum_{q\mu}(q-q_0)W_{q\mu}^{*}\,(q_0-q)W_{q\mu}\notag\\
  &=-\sum_{q\mu}(q-q_0)^2|W_{q\mu}|^2 .
  \label{eq:commsq}
\end{align}
Collecting,
\begin{align}
  \langle\hat Q(\lambda)^2\rangle
  =q_0^2+2\lambda^2 q_0\!\sum_{q\mu}(q-q_0)|W_{q\mu}|^2\nonumber\\
  +\lambda^2\!\sum_{q\mu}(q-q_0)^2|W_{q\mu}|^2+\mathcal O(\lambda^3).
  \label{eq:Qsqexp}
\end{align}
Squaring the first moment \eqref{eq:firstmoment},
$\langle\hat Q(\lambda)\rangle^2=q_0^2+2\lambda^2 q_0\sum_{q\mu}(q-q_0)|W_{q\mu}|^2+\mathcal O(\lambda^3)$,
the linear-in-$q_0$ pieces cancel and
\begin{align}
  \Delta\mathrm{Var}(\hat Q)\equiv\mathrm{Var}(\hat Q)(\lambda)\nonumber\\
  =\lambda^2\sum_{q\mu}(q-q_0)^2\,|W_{q\mu}|^2+\mathcal O(\lambda^3).
  \label{eq:variance}
\end{align}

We define the distribution of the first-order amplitudes over shifts $\Delta$ of the eigenvalue,
\begin{equation}
  P_Q(\Delta)\;\equiv\!\!\sum_{q\mu:\,q-q_0=\Delta}\!\!|W_{q\mu}|^2
  =\langle\psi_0\rvert\,\hat W\,\hat\Pi_{q_0+\Delta}\,\hat W\,\lvert\psi_0\rangle\;\ge 0,
  \label{eq:Pdef}
\end{equation}
the first-order probability that the perturbation displaces $\lvert\psi_0\rangle$
by $\Delta$ in the spectrum of $\hat Q$. Its total weight,
\begin{equation}
  \mathcal W\equiv\sum_\Delta P_Q(\Delta)
  =\langle\psi_0\rvert\hat W^2\lvert\psi_0\rangle=\lVert\hat W\lvert\psi_0\rangle\rVert^2,
  \label{eq:totalweight}
\end{equation}
is independent of which charge $\hat Q$ is analyzed. It depends only on
the perturbation generator $\hat W$ and the initial state $\lvert\psi_0\rangle$, not on
the spectral labels $q$. In terms of $P_Q$,
\begin{align}
  \Delta\langle\hat Q\rangle&=\lambda^2\sum_\Delta \Delta\,P_Q(\Delta)
   =\lambda^2\,\mathcal W\,\langle\Delta\rangle_Q,
  \label{eq:moment1P}\\
  \Delta\mathrm{Var}(\hat Q)&=\lambda^2\sum_\Delta \Delta^2\,P_Q(\Delta)
   =\lambda^2\,\mathcal W\,\langle\Delta^2\rangle_Q,
  \label{eq:moment2P}
\end{align}
with $\langle\Delta^k\rangle_Q\equiv\mathcal W^{-1}\sum_\Delta\Delta^kP_Q(\Delta)$.
The mean deformation is the first moment of this distribution; the variance deformation
is its second moment. Since $\mathcal W$ is common to all charges, the charges differ at second order only through the shape of $P_Q(\Delta)$. Its asymmetry fixes $\Delta\langle\hat Q\rangle$, and the spread of its support fixes
$\Delta\mathrm{Var}(\hat Q)$.

The charge transition matrix of Sec.~\ref{sec:mechanism:islands} is the
$\lvert\psi_0\rangle$-averaged counterpart of $P_Q$. With
$\hat U(\lambda)=(\hat I-i\lambda\hat W_{\mathrm{eff}})\hat U_0$
and $q'\neq q_0$, the block $\hat\Pi_{q'}\hat U_0\hat\Pi_{q_0}$ vanishes, so
\begin{equation}
  \mathcal T_{q'q_0}(\lambda)=\lambda^2\,\lVert\hat\Pi_{q'}\hat W_{\mathrm{eff}}\hat U_0\hat\Pi_{q_0}\rVert_F^2/d_{q_0}+\mathcal O(\lambda^3).
  \label{eq:Tlead}
\end{equation}
The off-diagonal transition matrix and the amplitude distribution share their support
in the spectrum and their leading $\lambda^2$ scaling.

\subsection{Current weight of the first-order amplitude on the N\'eel state}
\label{sec:tiers}

For a current, Eq.~(\ref{eq:variance}) gives $\Delta\mathrm{Var}(\hat\jmath_d)=\lambda^2\lVert\hat\jmath_d\hat{\mathcal W}_n\lvert\Psi_{\mathrm{N\acute eel}}\rangle\rVert^2$, since $q_0=0$. The N\'eel state is stationary under $\hat U_0$ and the currents commute with $\hat U_0$, so $\hat\jmath_d\hat{\mathcal W}_n\lvert\Psi_{\mathrm{N\acute eel}}\rangle=\sum_{s=1}^n(\hat U_0^\dagger)^s\hat\jmath_d\hat W_{\rm eff}\lvert\Psi_{\mathrm{N\acute eel}}\rangle$, so it suffices to show that the first-order amplitude of a single step carries no current weight. The density-like charges carry weight of order one in it. The even-sublattice generators vanish on the N\'eel state, since no even site has two neighbors in $|0\rangle$, and $\hat A_o$ maps it to a multiple of itself plus a multiple of $\sum_{j\ {\rm odd}}\hat\sigma^x_j\lvert\Psi_{\mathrm{N\acute eel}}\rangle$. The term $\hat U_0^o\hat A_e\hat U_0^{o\dagger}$ of Eq.~(\ref{eq:Weff-explicit}) annihilates the N\'eel state, because $\hat U_0^o$ fixes it, so $\hat W_{\rm eff}\lvert\Psi_{\mathrm{N\acute eel}}\rangle=i(\hat A_o)\lvert\Psi_{\mathrm{N\acute eel}}\rangle$. Every even-range current annihilates the flip sum. Fix a run of $d$ sites $a,\ldots,a+d-1$. Among the strings of Eq.~(\ref{eq:jd-spin}), only $\hat\sigma^x_a(\hat\sigma^y)^{d-1}\hat\sigma^z_{a+d}$ and $\hat\sigma^z_{a-1}(\hat\sigma^y)^{d-1}\hat\sigma^x_{a+d-1}$ flip exactly the sites of this run. On a computational basis state their amplitudes differ only through the factors at the two ends of the run, so they cancel when the bonds $(a-1,a)$ and $(a+d-1,a+d)$ are both domain walls or both not, and add to magnitude $2$ otherwise. On the N\'eel state every bond is a domain wall, so every current annihilates it. In $\hat\sigma^x_j\lvert\Psi_{\mathrm{N\acute eel}}\rangle$ with $j$ odd, only the two bonds next to $j$ are not domain walls. On runs away from $j$ the two strings cancel by the rule above. The current maps this state to N\'eel states with one run of $d+1$ or $d-1$ sites flipped, and each such run arises from exactly two odd sites $j$, one at each end of the run. For even $d$ the two amplitudes are equal and opposite, because the sites strictly between the end factors form runs of the same even length $d-2$ in the alternating N\'eel pattern and contribute the same sign. The uniform sum over odd $j$ contains both members of every pair, so $\hat\jmath_d\sum_{j\ {\rm odd}}\hat\sigma^x_j\lvert\Psi_{\mathrm{N\acute eel}}\rangle=0$ for every even $d$. For odd $d$ the two members lie on different sublattices, and the sum does not vanish. The second-order variance of every even current therefore vanishes on this state, and the leading term is $\mathcal O(\lambda^4)$. Its growth in $n$ is set by how the resonant part of the generator acts at second order and is reported in Sec.~\ref{sec:diagnostics:variance}.

To obtain this contribution, expand the evolved state through second order
in the homogeneous rule-mixing strength. The state after a single
perturbed step is a product of identical rotated odd-site spins and
unchanged even-site spins. Every even
current annihilates this state for all $\lambda$, by the same pairwise
cancellation used above. Terms in which both perturbative factors act
within the same Floquet step therefore do not contribute to
$\hat\jmath_d|\psi_n\rangle$. The remaining terms involve two
applications of $\hat W_{\rm eff}$ in distinct steps, separated by
unperturbed evolution:
\begin{equation}
\begin{split}
\hat\jmath_d|\psi_n\rangle
={}&-\lambda^2\sum_{n\ge s>t\ge1}
\hat U_0^{n-s}\hat\jmath_d\hat W_{\rm eff}
\hat U_0^{s-t}\hat W_{\rm eff}
|\Psi_{\mathrm{N\acute eel}}\rangle\\
&+\mathcal O(\lambda^3).
\end{split}
\label{eq:app-neel-second-order}
\end{equation}
The current-changing amplitude is therefore of order $\lambda^2$ at
fixed $n$, and its variance is of order $\lambda^4$.

The terms in which both applications connect states within the
quasienergy-zero eigenspace of $\hat U_0$ contribute coherently for all
$n(n-1)/2$ pairs of steps. Since
$\hat\jmath_d\hat W_{\rm res}|\Psi_{\mathrm{N\acute eel}}\rangle=0$,
their amplitude is proportional to
$\binom{n}{2}[\hat\jmath_d,\hat W_{\rm res}]
\hat W_{\rm res}|\Psi_{\mathrm{N\acute eel}}\rangle$.
At fixed finite $N$, the other terms in
Eq.~\eqref{eq:app-neel-second-order} grow at most linearly with $n$.
Consequently, for large $n$ within the perturbative regime,
\begin{equation}
\begin{split}
\operatorname{Var}_{\psi_n}(\hat\jmath_d)
={}&\lambda^4\left[
\frac{n^4}{4}\left\|
[\hat\jmath_d,\hat W_{\rm res}]
\hat W_{\rm res}|\Psi_{\mathrm{N\acute eel}}\rangle
\right\|^2+\mathcal O(n^3)\right]\\
&+\mathcal O(\lambda^6),
\end{split}
\label{eq:app-neel-resonant-growth}
\end{equation}
where the expansion in $\lambda$ is taken first at fixed $n$ and the
secular scaling applies while $\lambda n\ll1$. The odd powers of
$\lambda$ in the variance vanish by complex conjugation symmetry.
If the current vanishes throughout the degenerate quasienergy block
containing the N\'eel state, the $n^4$ term is absent. The remaining
second-order amplitudes grow at most as $n$, giving a variance of order $\lambda^4n^2$ for $n\ll\lambda^{-1/2}$. At later times higher-order secular terms can dominate, such as the $t^6$ growth of Sec.~\ref{sec:diagnostics:variance}.

With site-dependent weights the two terms of each canceling pair are weighted differently.

For general even $d$, the cancellation can be written explicitly. Let
$|\Psi_{\mathrm{N\acute eel}}^{[a,b]}\rangle$ denote the N\'eel state with
sites $a,\ldots,b$ flipped (indices understood modulo $N$). Then
\begin{equation}
\begin{split}
\hat\jmath_d\sum_{j\ {\rm odd}}w_j\hat\sigma^x_j
|\Psi_{\mathrm{N\acute eel}}\rangle
={}&2i^{d-1}(-1)^{d/2}
\sum_{j\ {\rm odd}}(w_j-w_{j+d})\\
&\times\left(
|\Psi_{\mathrm{N\acute eel}}^{[j,j+d]}\rangle
+|\Psi_{\mathrm{N\acute eel}}^{[j+1,j+d-1]}\rangle
\right).
\end{split}
\label{eq:app-neel-flip-sum}
\end{equation}
For a site-dependent $T_1$ rule-mixing strength $\lambda r_j$, write
$w_j=Br_j$, where $B=-(\pi/2)\sin\alpha$ is the single-flip amplitude of
Eq.~\eqref{eq:neel-first-order-state}. The variance after one step is
\begin{equation}
\operatorname{Var}_{\psi_1}(\hat\jmath_d)
=8\lambda^2\sum_{j\ {\rm odd}}|w_j-w_{j+d}|^2
+\mathcal O(\lambda^4).
\label{eq:app-neel-site-dependent}
\end{equation}
Thus the second-order contribution vanishes when $w_j=w_{j+d}$ on the
odd sublattice; the uniform rule-mixing perturbation satisfies this
condition for every even $d$.

\section{First-order ratios and plateaus by sector}
\label{app:sectors}
Every first-order quantity in Sec.~\ref{sec:mechanism} is computed inside a
fixed $\hat\tau^2$ momentum sector $m$. At $N=12$ the six sectors have between $670$ and $700$ states each.
We collect here the sector resolution behind the statements in the main text. The generator $\hat W_{\rm eff}$ is obtained by a central finite difference in $\lambda$, and quasienergies closer than $10^{-8}$ form one degenerate block for the resonant projection and closer than $10^{-9}$ for the plateaus.

\subsection{First-order ratios}
No charge is proportional to the identity on a degenerate block of $\hat U_0$. The deviation from proportionality, maximized over blocks, is $1.00$ for $\hat Q_1$, $\hat Q_5$, $\hat\jmath_2$ and $\hat\jmath_6$ and falls to $0.816$ only for $\hat\jmath_4$ in $m=1$ and $m=5$. Table~\ref{tab:ratios} gives the first-order ratio of Eq.~\eqref{eq:first-order-ratio} for the even currents in the sectors $m=0$ and $m=1$. In $m=1$ the ratio vanishes on the rings with $N$ a multiple of $4$ and is nonzero on the others. At $N=12$ the resonant part of the generator commutes with fermion parity to $10^{-11}$ in $m=1$, $3$ and $5$, and has a parity-odd part of relative weight $0.27$ in $m=0$ and $0.07$ in $m=2$ and $4$. The half step $\hat U_{1/2}$ of Sec.~\ref{sec:model:perturbations} commutes with $\hat U_0$, with $\hat W_{\rm res}$ and with every current, but the currents are not constant on its joint eigenspaces with $\hat U_0$, so it does not account for the zeros either.

\begin{table}[t]
\caption{\label{tab:ratios}First-order ratio $\mathcal R_{Q,m}$ of Eq.~\eqref{eq:first-order-ratio} for the even currents under rule mixing, in the momentum sectors $m=0$ and $m=1$. Entries shown as $0$ are below $2\times10^{-13}$. A dash marks a current that is not computed on that ring or whose first-order change vanishes entirely.}
\begin{ruledtabular}
\begin{tabular}{ccccc}
$N$ & $m$ & $\hat\jmath_2$ & $\hat\jmath_4$ & $\hat\jmath_6$\\
\hline
8 & 0 & 0.21 & -- & --\\
8 & 1 & 0 & 0 & --\\
10 & 0 & 0 & 0 & 0\\
10 & 1 & 0.13 & 0.076 & 0.098\\
12 & 0 & 0.099 & 0 & 0.14\\
12 & 1 & 0 & 0 & 0\\
14 & 0 & 0.019 & 0.018 & 0.012\\
14 & 1 & 0.061 & 0.032 & 0.063\\
16 & 0 & 0.050 & 0.025 & 0.058\\
16 & 1 & 0 & 0 & 0\\
\end{tabular}
\end{ruledtabular}
\end{table}

\subsection{Rates by part of the perturbation}\label{app:Eparts}

We split the generator of rule mixing, Eq.~\eqref{eq:Weff-explicit}, into three parts.
Every term of $\hat W_{\mathrm{eff}}$ acts on at most five consecutive sites,
so its free-fermion part $\hat W_{\mathrm{free}}$ is its Hilbert--Schmidt
projection onto the two-site-periodic bilinear Pauli strings on up to five
sites, $\hat\sigma^{y}$ and $\hat\sigma^{a}(\hat\sigma^{y})^{r-2}\hat\sigma^{b}$
on $r\le 5$ consecutive sites with $a,b\in\{x,z\}$. The parity-odd part is
$\hat W_{\mathrm{odd}}=(\hat W_{\mathrm{eff}}-\hat{\mathcal P}\hat W_{\mathrm{eff}}\hat{\mathcal P})/2$,
and the interacting even part
$\hat W_{\mathrm{int}}=\hat W_{\mathrm{eff}}-\hat W_{\mathrm{free}}-\hat W_{\mathrm{odd}}$
is the rest. We restrict each part to the degenerate blocks of $\hat U_0$ in
every momentum sector, with quasienergies closer than $10^{-8}$ in one block,
and evaluate the rates of Eq.~\eqref{eq:resonant-part-rate} with $\hat W_{\rm res}$ replaced by the restricted part $\hat W$. To leading order in $\lambda$ and for
$1\ll n\ll 1/(\lambda\Gamma_Q)$, the infinite-temperature autocorrelator of
Eq.~\eqref{eq:autocorr-def}, taken over the full Hilbert space, then falls as
$C(n)/C(0)\approx 1-(\lambda n\Gamma_Q)^2/2$, so first-order motion changes
$\hat Q$ by order one after about $1/(\lambda\Gamma_Q)$ steps.

Table~\ref{tab:parts} gives the rates from $N=8$ to 16. The entries shown
as zero lie below $3\times10^{-11}$, for two different reasons. In the
free-fermion rows they vanish exactly. The resonant part of an operator is
its average over the unperturbed dynamics, as in Eq.~\eqref{eq:W_linear},
\begin{equation}
\hat X_{\mathrm{res}}=\lim_{n\to\infty}\frac{1}{n}\sum_{s=1}^{n}
\bigl(\hat U_0^{\dagger}\bigr)^{s}\hat X\,\hat U_0^{s},
\label{eq:timeavg}
\end{equation}
and within each fermion-parity sector $\hat U_0$ maps bilinears to bilinears
(App.~\ref{app:charges:map}), so the resonant part of a bilinear is a bilinear that
commutes with $\hat U_0$, a quadratic charge. A quadratic charge acts within
the doublets, on each of which an even current is a multiple of the identity
(Sec.~\ref{sec:model:currents}), so the two commute. In the interacting rows the
zeros are numerical. We find them at three gates, at the Hadamard gate on rings from $N=8$ to 16 and at $\alpha=0.7$ and $1.2$ on rings of $N=8$ and 10. The free-fermion rates of $\hat Q_1$ and $\hat Q_5$
agree to four digits on all five rings, at 1.430 and 1.500 for the Hadamard gate and 1.332 and 1.382 at $\alpha=0.7$. Every parity-odd rate in the table falls by a quarter to a third for every two sites. The interacting even rate of $\hat Q_5$ falls as $N^{-1/2}$. The product $\Gamma\sqrt{N/8}$ equals $0.419$ for the Hadamard gate on every ring from $N=8$ to 16. The current $\hat\jmath_6$ also moves only through the parity-odd part. At $N=8$ it equals $-\hat\jmath_2$ in the sector of odd fermion parity and $\hat\jmath_2$ in the even sector, since $\sin 6k=\mp\sin 2k$ on the integer and half-integer momentum grids of that ring. From $N=10$ to 16 its rate falls from 0.41 to 0.15.

\begin{table}[tb]
\caption{\label{tab:parts}First-order rates $\Gamma_Q$ of Eq.~\eqref{eq:resonant-part-rate} under rule mixing, with
$\hat W$ the resonant part of the free-fermion, interacting even or
parity-odd part of $\hat W_{\mathrm{eff}}$, or the whole of
$\hat W_{\mathrm{res}}$ (App.~\ref{app:Eparts}). Entries shown as 0 are below
$3\times10^{-11}$; those in the free-fermion rows vanish exactly.}
\begin{ruledtabular}
\begin{tabular}{lccccc}
Part of $\hat W_{\mathrm{res}}$ & $N$ & $\hat Q_1$ & $\hat Q_5$
 & $\hat\jmath_2$ & $\hat\jmath_4$ \\
\hline
Free-fermion     & 8  & 1.43 & 1.50 & 0    & 0    \\
                 & 10 & 1.43 & 1.50 & 0    & 0    \\
                 & 12 & 1.43 & 1.50 & 0    & 0    \\
                 & 14 & 1.43 & 1.50 & 0 & 0 \\
                 & 16 & 1.43 & 1.50 & 0 & 0 \\[3pt]
Interacting even & 8  & 0    & 0.42 & 0    & 0    \\
                 & 10 & 0    & 0.37 & 0    & 0    \\
                 & 12 & 0    & 0.34 & 0    & 0    \\
                 & 14 & 0 & 0.32 & 0 & 0 \\
                 & 16 & 0 & 0.30 & 0 & 0 \\[3pt]
Parity-odd       & 8  & 0.61 & 0.64 & 0.30 & 0.43 \\
                 & 10 & 0.41 & 0.42 & 0.22 & 0.32 \\
                 & 12 & 0.28 & 0.28 & 0.15 & 0.23 \\
                 & 14 & 0.18 & 0.18 & 0.11 & 0.16 \\
                 & 16 & 0.12 & 0.12 & 0.073 & 0.11 \\[3pt]
Whole            & 8  & 1.55 & 1.68 & 0.30 & 0.43 \\
                 & 10 & 1.49 & 1.60 & 0.22 & 0.32 \\
                 & 12 & 1.46 & 1.56 & 0.15 & 0.23 \\
                 & 14 & 1.44 & 1.54 & 0.11 & 0.16 \\
                 & 16 & 1.43 & 1.53 & 0.073 & 0.11 \\
\end{tabular}
\end{ruledtabular}
\end{table}

\subsection{Momentum channels}
The generator $\hat W_{\mathrm{eff}}$ has weight only at $\kappa=0$ and
$\kappa=N/2$. At $N=12$, $\|\hat W_{\kappa=0}\|_F=364.5$ and
$\|\hat W_{\kappa=6}\|_F=111.5$, with every other channel zero and a
reconstruction residual of $5.3\times10^{-13}$; at $N=10$,
$\|\hat W_{\kappa=0}\|_F=156.6$ and $\|\hat W_{\kappa=5}\|_F=50.9$ with
residual $7.6\times10^{-14}$, every other channel zero.
Appendix~\ref{app:Weff} proves that the channel $\kappa=N/2$ has no resonant
part, and the following numbers check the proof. The ratio
$\|\hat W_{\mathrm{res}}(\kappa=N/2)\|_F/\|\hat W_{\kappa=N/2}\|_F$ is below
$2\times10^{-15}$ at $N=8$ and 10 in every sector, along both axes, when
$\hat W_{\mathrm{eff}}$ is built exactly from the layer product. For rule
mixing a finite-difference generator with step $10^{-4}$ gives
$1$--$2\times10^{-8}$, its truncation error, and at $N=12$ a
finite-difference generator with step $10^{-6}$ gives a ratio below
$3\times10^{-12}$ over the full space.

\subsection{Generic perturbations}
We draw random Hermitian perturbations at $N=12$ that commute with $\hat\tau^2$, ten of support three and five of support two. Over the support-three perturbations the first-order ratio of $\hat\jmath_4$ ($N'=3$) lies between $0.002$ and $0.071$ in the sectors $m=0$, $1$, $3$, $5$ (median $0.014$--$0.021$) and between $0.105$ and $0.121$ in $m=2$ and $4$; for the five support-two perturbations it is exactly zero in $m=0$, $1$, $3$, $5$. For $\hat\jmath_2$ ($N'=6$) and $\hat\jmath_6$ ($N'=2$) it lies between $0.14$ and $0.38$ in every sector. On the N\'eel state the current weight $\lVert\hat\jmath_d\hat W_{\rm res}\lvert\Psi_{\rm N\acute eel}\rangle\rVert^2$ of three support-three perturbations lies between $5$ and $185$ for $\hat\jmath_2$ and $\hat\jmath_6$ and below $10^{-23}$ for $\hat\jmath_4$ (Sec.~\ref{sec:perturbation:moments}). At $N=12$ the quasienergies of $\hat U_0$ take $61$, $75$, $73$, $57$, $73$ and $75$ distinct values in the six sectors, and all but at most eight states of each sector lie in degenerate blocks, the largest with $144$ states in $m=0$. Summed over the six sectors, the full-space ratio $\lVert[\hat W_{\rm res},\hat Q]\rVert_F/\lVert[\hat W_{\rm eff},\hat Q]\rVert_F$ is $0.655$ for $\hat Q_1$, $0.567$ for $\hat Q_5$, $0.068$ for $\hat\jmath_2$, $0.072$ for $\hat\jmath_4$ and $0.080$ for $\hat\jmath_6$.

\begin{table}[tbp]
\caption{Infinite-time plateau of $C(n)/C(0)$ at $N=12$ under rule mixing, resolved by momentum sector $m$. FULL is the average over the full Hilbert space.}
\label{tab:plateaus}
\begin{ruledtabular}
\begin{tabular}{llccccc}
$\lambda$ & sector & $\hat Q_1$ & $\hat Q_5$ & $\hat\jmath_2$ & $\hat\jmath_4$ & $\hat\jmath_6$\\
\hline
$10^{-3}$ & $m=0$  & 0.687 & 0.543 & 0.012 & 0.000 & 0.000\\
          & $m=1$  & 0.714 & 0.564 & 0.991 & 0.976 & 0.997\\
          & $m=2$  & 0.710 & 0.535 & 0.943 & 0.908 & 0.918\\
          & $m=3$  & 0.713 & 0.552 & 0.994 & 0.999 & 0.953\\
          & $m=4$  & 0.710 & 0.535 & 0.943 & 0.908 & 0.918\\
          & $m=5$  & 0.714 & 0.564 & 0.991 & 0.976 & 0.997\\
          & FULL   & 0.708 & 0.549 & 0.809 & 0.816 & 0.854\\
\hline
$10^{-2}$ & $m=0$  & 0.678 & 0.535 & 0.000 & 0.000 & 0.000\\
          & FULL   & 0.687 & 0.531 & 0.768 & 0.775 & 0.809\\
\hline
$10^{-1}$ & $m=0$  & 0.461 & 0.410 & 0.000 & 0.000 & 0.000\\
          & FULL   & 0.367 & 0.336 & 0.377 & 0.301 & 0.294\\
\end{tabular}
\end{ruledtabular}
\end{table}

\subsection{Plateaus}
Table~\ref{tab:plateaus} gives the infinite-time plateau
of $C(n)/C(0)$ at $N=12$, sector by sector. The density-like charges take nearly the same value in every sector. The current plateaus are at most $0.012$ in $m=0$, where reflection symmetry leaves only the matrix elements between degenerate states of opposite reflection parity (Sec.~\ref{sec:diagnostics:autocorr}). The full-space value mixes sectors of different symmetry. At $\lambda=0.1$ the full-space plateaus of the density-like charges and of the currents all lie between $0.29$ and $0.38$.

\section{Reading the island index}
\label{app:index-circuit}

The island index is a function of $\hat\tau^{N/p}$, so a device can read it without measuring a current. For $p=3$ we give a circuit without ancilla qubits and one with them, and we compare the index with the full quasimomentum.

Translation by $N/p$ sites moves qubit $j$ to $j+N/p$. It factorizes as $\hat\tau^{N/p}=\prod_{j=0}^{N/p-1}\hat\xi_j$, where $\hat\xi_j$ shifts the $p$ qubits $j$, $j+N/p$, $\ldots$, $j+(p-1)N/p$ cyclically. Since $\hat\xi_j^{\,p}=\hat I$, its eigenvalues are $e^{-2\pi i x_j/p}$ with $x_j\in\{0,\ldots,p-1\}$. The eigenvalue of $\hat\tau^{N/p}$ is $e^{-2\pi i\nu_{\rm tot}/p}$, so $\nu_{\rm tot}\equiv\sum_jx_j\pmod p$. This sum fixes the island of every current whose rule holds with the prime $p$ (App.~\ref{app:isl-operator}).

For $p=3$ let $a$, $b$ and $c$ be the qubits $j$, $j+N/3$ and $j+2N/3$, let ${\rm CX}_{ab}$ be the CNOT gate with control $a$ and target $b$, and let $\hat R^{a}_{y}$ and $\hat R^{a}_{z}$ be the rotations of Eq.~(\ref{eq:Vgate}) on qubit $a$, and likewise for $b$ and $c$. With $\theta_0=\arctan(1/\sqrt2)$, the circuit
\begin{equation}
\begin{aligned}
&\hat R^{b}_{y}(\theta_0)\,{\rm CX}_{ab}\,
 \hat R^{b}_{z}(\tfrac{\pi}{2})\,\hat R^{b}_{y}(-\tfrac{\pi}{4})\,
 \hat R^{c}_{y}(\pi-\theta_0)\\
&\times{\rm CX}_{bc}\,\hat R^{a}_{y}(\tfrac{\pi}{2})\,
 \hat R^{c}_{y}(\tfrac{\pi}{2})\,\hat R^{c}_{z}(-\tfrac{\pi}{4})\\
&\times{\rm CX}_{ac}\,
 \hat R^{a}_{z}(\tfrac{\pi}{2})\,\hat R^{a}_{y}(\tfrac{\pi}{2})\,
 \hat R^{b}_{z}(\tfrac{\pi}{2})\,\hat R^{b}_{y}(\tfrac{\pi}{2})\,
 \hat R^{b}_{z}(\tfrac{\pi}{2})\\
&\times{\rm CX}_{ab}\,
 \hat R^{b}_{z}(\tfrac{\pi}{2})\,\hat R^{c}_{z}(\tfrac{\pi}{2}),
\end{aligned}
\label{eq:index-circuit}
\end{equation}
whose rightmost factor acts first, makes $\hat\xi_j$ diagonal in the computational basis. Qubits $b$ and $c$ then give $x_j$, which is $0$ when they differ, $1$ when both are in $|1\rangle$ and $2$ when both are in $|0\rangle$. The outcome of qubit $a$ is not needed. All cycles can be read in parallel, so a ring of $N$ qubits takes $4N/3$ CNOT gates in four layers. The circuit does not use the fermion parity. With ancilla qubits the $N$ qubits stay available for a second measurement. An ancilla register with three states $x=0,1,2$ starts in their equal superposition and controls a translation by $xN/3$ sites. A Fourier transform on the register then returns $\nu_{\rm tot}$ modulo $3$. The cyclic shift of three qubits by one place is a product of two SWAP gates, and the shift by two places is the same product in reverse order. Each cycle therefore takes three controlled SWAP gates, $N$ in total. The full quasimomentum costs more and rejects more errors. On twelve qubits it also needs $\nu_{\rm tot}$ modulo $2$, which a further ancilla reads through a controlled translation by six sites. This adds six controlled SWAP gates to the twelve of the index. A bit flip on the N\'eel state is rejected with probability $1-1/p$ by the index and $1-2/N$ by the full quasimomentum. In a ten-step run from the N\'eel state on twelve qubits, with the Hadamard gate and $\lambda=0.1$, one Pauli error is rejected with probability $0.49$ by the index and $0.61$ by the full quasimomentum, averaged over the site, the type and the step of the error. On rings with $N=2p$ the two checks coincide.


\bibliographystyle{apsrev4-2}
\bibliography{paper1_final}

\end{document}